%% file: main.tex
\documentclass{article}
\usepackage{arxiv}
\input{preamble_arxiv}
\renewcommand{\shorttitle}{Matched-budget benchmark of airfoil parameterizations}
\hypersetup{pdftitle={A matched-budget benchmark of airfoil parameterizations with XFOIL verification and a database-lookup baseline},pdfauthor={Shaoliang Yang and Jun Wang},
  pdfkeywords={Airfoil shape optimization, geometric parameterization, surrogate modelling, XFOIL replay, benchmark, thickness constraints}}

\title{A matched-budget benchmark of airfoil parameterizations with XFOIL verification and a database-lookup baseline}
\author{%
Shaoliang Yang\\
Department of Mechanical Engineering\\
Santa Clara University\\
500 El Camino Real, Santa Clara, CA 95053, USA
\And
Jun Wang\thanks{Corresponding author. Email: \href{mailto:jwang22@scu.edu}{jwang22@scu.edu}.}\\
Department of Mechanical Engineering\\
Santa Clara University\\
500 El Camino Real, Santa Clara, CA 95053, USA
}
\date{November 2026}

\begin{document}
\raggedbottom
\maketitle
\begin{abstract}
Can airfoil shape optimization improve on database lookup at the same evaluation budget? We compare seven classical and data-derived parameterizations at equal numbers of design variables and 700 candidate evaluations per run, using two optimizers. Search and lookup both score candidates with the NeuralFoil neural-network surrogate. We check returned designs in the XFOIL panel-method solver, a step called replay. The cleaned lookup ranks 700 training airfoils after setting negative thickness to zero. It selects the highest-scoring design predicted to satisfy the constraints, or the highest-scoring design overall if none is predicted to satisfy them. On the 16 prespecified tasks, verification used retries from nearby angles or lift conditions. None of the seven primary parameterizations was shown to beat cleaned lookup, and five scored below it after adjustment for multiple comparisons. Non-uniform rational B-splines and the hull blend, a convex blend of database shapes, had the highest means among the seven. The hull blend's score difference from the rational B-spline remained uncertain, and equivalence within 0.10 score units was not established. On earlier exploratory tasks, requiring positive thickness at every sampled station between the leading and trailing edges reduced failed replays for linear shape modes. On the prespecified tasks, linear modes with this check matched the hull blend's average score within the tolerance fixed beforehand when retries were used. Benchmarks should report a database-lookup baseline, the replay procedure and failed replays. The scope is two-dimensional incompressible analysis with one database.
\end{abstract}
\keywords{Airfoil shape optimization, geometric parameterization, surrogate modelling, XFOIL replay, benchmark, thickness constraints}

\input{body}

\begingroup\small
\setlength{\bibsep}{0pt}\setlength{\parskip}{0pt}\linespread{0.95}\selectfont
\bibliographystyle{unsrtnat}
\bibliography{references}
\endgroup

\FloatBarrier
\clearpage
\appendix
\raggedbottom
\setcounter{section}{0}\setcounter{table}{0}\setcounter{figure}{0}\setcounter{equation}{0}
\renewcommand{\theequation}{S\arabic{equation}}
\renewcommand{\theHsection}{supp.\arabic{section}}
\renewcommand{\theHtable}{supp.\arabic{table}}
\renewcommand{\theHfigure}{supp.\arabic{figure}}
\renewcommand{\theHequation}{supp.\arabic{equation}}
\phantomsection\addcontentsline{toc}{section}{Supplementary material}
\begin{center}{\Large\bfseries Supplementary material}\end{center}
\input{supp_start}
\input{supp_body}

\end{document}

%% file: preamble_arxiv.tex
\usepackage[T1]{fontenc}
\usepackage[utf8]{inputenc}
\usepackage[british]{babel}
\usepackage{microtype}
\usepackage{amsmath,amssymb,booktabs,tabularx,array}
\usepackage{graphicx}
\usepackage[font=small,labelfont=bf]{caption}
\usepackage[numbers,sort&compress]{natbib}
\usepackage[dvipsnames]{xcolor}
\definecolor{navy}{HTML}{234866}
\usepackage{placeins,longtable,lscape,listings,etoolbox,float,rotating}
\apptocmd{\landscape}{\pdfpageattr{/Rotate 90}}{}{}
\AfterEndEnvironment{landscape}{\pdfpageattr{}}
\usepackage[colorlinks=true,linkcolor=navy,citecolor=navy,urlcolor=navy]{hyperref}
\usepackage{xurl}
\usepackage{doi}
\newsavebox{\tablebox}
\newcommand{\resulttable}[1]{%
  \sbox{\tablebox}{\input{tables/#1.tex}}%
  \ifdim\wd\tablebox>\linewidth
    \resizebox{\linewidth}{!}{\usebox{\tablebox}}%
  \else
    \usebox{\tablebox}%
  \fi}
\newcommand{\tabnote}[1]{\par\smallskip\begin{minipage}{\linewidth}\footnotesize #1\end{minipage}}
\extrafloats{200}

\newsavebox{\sitabbox}
\newlength{\sinotewidth}
\newcommand{\sinote}[2][\footnotesize]{\par\vspace{3pt}%
  \setlength{\sinotewidth}{\wd\sitabbox}%
  \ifdim\sinotewidth<0.75\linewidth\setlength{\sinotewidth}{0.75\linewidth}\fi
  \ifdim\sinotewidth>\linewidth\setlength{\sinotewidth}{\linewidth}\fi
  \begin{minipage}{\sinotewidth}#1#2\end{minipage}\par}
\newsavebox{\sinotebox}
\newcommand{\sinoteprep}[3][\footnotesize]{%
  \setlength{\sinotewidth}{#2}%
  \ifdim\sinotewidth<0.75\linewidth\setlength{\sinotewidth}{0.75\linewidth}\fi
  \ifdim\sinotewidth>\linewidth\setlength{\sinotewidth}{\linewidth}\fi
  \sbox{\sinotebox}{\begin{minipage}{\sinotewidth}#1#3\end{minipage}}}
\newcommand{\sinotereserve}{\noalign{\vskip\dimexpr\ht\sinotebox+\dp\sinotebox+10pt\relax}}
\newcommand{\sinotelong}{\par\vspace{3pt}{\centering\usebox{\sinotebox}\par}\addvspace{\bigskipamount}}
\newcommand{\sihead}[2][c]{\begin{tabular}[b]{@{}#1@{}}#2\end{tabular}}
\makeatletter
\newdimen\si@ltroom
\def\si@ltpage{-1}
\def\si@splitc#1\global\@colroom\@colht#2\si@end{\def\LT@start{#1\global\si@ltroom\@colroom
  \xdef\si@ltpage{\the\c@page}\global\@colroom\@colht#2}}
\expandafter\si@splitc\LT@start\si@end
\def\si@splitd#1\global\@mparbottom\z@#2\si@end{\def\endlongtable{#1\global\@mparbottom\z@
  \ifnum\c@page=\si@ltpage\relax\global\@colroom\si@ltroom\fi#2}}
\expandafter\si@splitd\endlongtable\si@end
\def\si@split#1\penalty\z@#2\si@end{\def\si@endlongtable{#1\penalty\@M#2}}
\expandafter\si@split\endlongtable\si@end
\newcommand{\silongkeep}{\let\endlongtable\si@endlongtable\setlength{\LTpost}{0pt}}
\makeatother

\newcommand{\supporttable}[3]{%
  \begin{table}[htbp]\centering\small\setlength{\tabcolsep}{4pt}%
  \caption{#2}\input{tables/#1.tex}%
  \if\relax\detokenize{#3}\relax\else\tabnote{#3}\fi%
  \end{table}}

\ifdefined\citep
  \newcommand{\suppref}[2]{\ref{#1}}
  \newcommand{\mainref}[2]{\ref{#1}}
\else
  \newcommand{\mainref}[2]{#2}
\fi

%% file: body.tex
\section{Introduction}

In airfoil shape optimization, a parameterization maps a vector of design variables to upper and lower surface coordinates. It controls which shapes the optimizer can reach and how far a step in the design variables moves the surface. A compact representation can make search easier and constrain which shapes the optimizer reaches \citep{masters2017,godfrey2025}. A representation that fits a database accurately may still admit geometries for which a search surrogate gives favourable predictions. We verify eligible returned designs by re-analysing them in the XFOIL panel-method solver (replay) \citep{drela1989}. Flow-solver analysis of a candidate design can fail to converge \citep{he2019}.

\citet{chen2020} reported faster optimization with a B\'ezier generative adversarial network in their airfoil experiments. We give each parameterization the same nominal number of variables and the same evaluation budget. An endpoint from the search surrogate alone cannot distinguish a design improvement from a change in where its predictions are reliable. \citet{fazliani2026} used matched budgets and post-search solver replay to compare optimizers across aerodynamic tasks. This benchmark asks whether searching a shape parameterization returns better XFOIL-verified designs than database lookup at the same candidate budget. A secondary question is how the comparison between parameterizations changes with the optimizer.

\begin{figure}[!htbp]
\centering
\includegraphics[width=\linewidth]{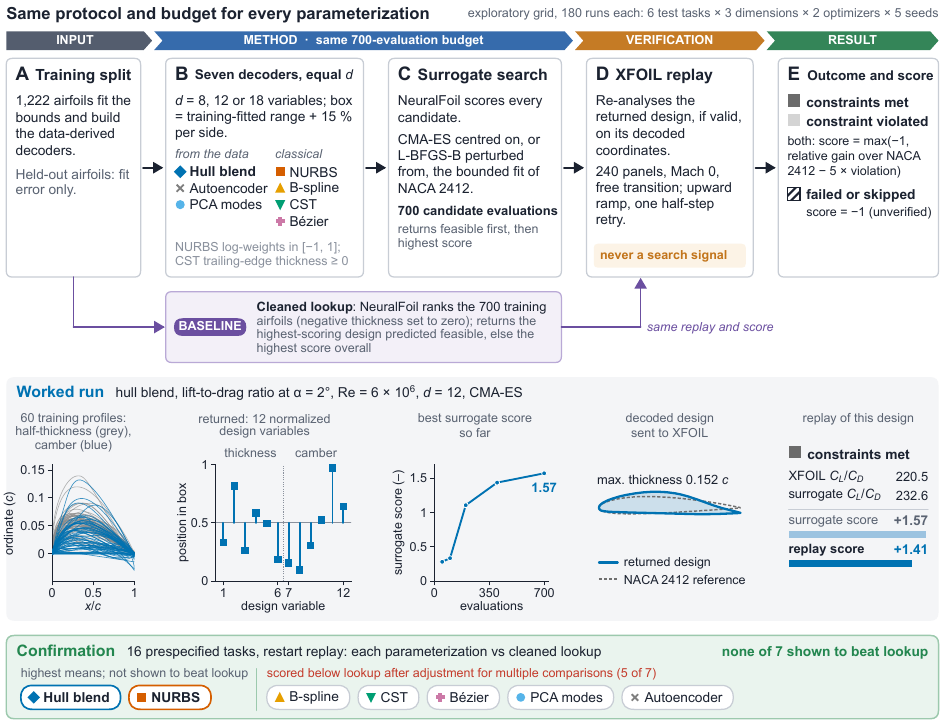}
\caption{The ribbon traces input, method, verification and result for the six-task exploratory grid (180 runs per parameterization). Search and cleaned lookup share XFOIL replay and scoring. The worked hull-blend lift-to-drag run uses CMA-ES at $\alpha=2^\circ$, $Re=6\times10^6$ and $d=12$, giving replay score 1.41 and surrogate score 1.57. The bottom band summarizes restart confirmation on 16 prespecified tasks: none of seven parameterizations was shown to beat lookup. Hull blend and NURBS had the highest means among seven parameterizations, and five scored below lookup after adjustment for multiple comparisons. CST denotes class--shape transformation, NURBS denotes non-uniform rational B-splines and PCA denotes principal component analysis. CMA-ES denotes covariance matrix adaptation evolution strategy and L-BFGS-B denotes limited-memory Broyden--Fletcher--Goldfarb--Shanno with bounds.}
\label{fig:workflow}
\end{figure}

We compare seven representations: class--shape transformation (CST), B\'ezier curves, B-splines, non-uniform rational B-splines (NURBS), principal-component modes, a plain autoencoder and a hull blend. The last is a convex, entropy-regularized morph of database thickness and camber fields of the Design-by-Morphing type \citep{sheikh2023,lee2026}, defined here as one benchmark entrant. It is not offered as a method or an improvement on Design-by-Morphing, which was not run. The benchmark crosses representations with nominal dimension and optimizer. Eligible returned designs are replayed in XFOIL, recording convergence, constraints and score. Runs without an eligible design count as failed replays. A smaller comparison adds PARSEC \citep{sobieczky1999}, Hicks--Henne \citep{hicks1978} and a B\'ezier-GAN re-implementation trained on the same geometry split. PARSEC describes an airfoil through geometric features such as leading-edge radius and surface crests. Its 12-variable variant uses separate leading-edge radii for the two surfaces. We compare these additional entrants at a single dimension to limit the size of the comparison. Figure~\ref{fig:workflow} traces the benchmark from the training library through search and XFOIL verification. The scope is two-dimensional, incompressible airfoil analysis with one database, NeuralFoil search and XFOIL verification.

Representation capacity and returned-design reliability have different costs: a low ordinate-fit error does not assure usable replay. Matching nominal dimension and evaluation budget still leaves accessible shape directions and usable regions of the search boxes unequal. For designers who choose a parameterization before an optimization study, the comparison shows whether continuous search at a fixed candidate budget returns better verified airfoils than selecting the best database section, and how often a returned shape cannot be verified at all.

\begin{samepage}
At a matched budget, how do seven parameterizations compare after XFOIL verification? Does continuous search improve on lookup in the same database? How much does requiring positive thickness across the chord change the reliability of the returned designs?
\end{samepage}

\section{Related work}

\citet{samareh2001} surveys shape parameterizations for multidisciplinary optimization using efficiency, effectiveness, implementation and analytical-sensitivity criteria. \citet{sripawadkul2010} compare airfoil shape parameterization techniques for early design optimization, while \citet{castonguay2007} examine the effect of shape parameterization on aerodynamic shape optimization. A benchmark by \citet{godfrey2025} crosses class--shape and singular-value representations with global and gradient-based optimization and reports an interplay between parameterization and optimizer success.

Airfoil parameterizations allocate freedom differently even at the same nominal dimension. \citet{masters2017} compared geometric recovery and design-space coverage for seven families over a range of variable counts. Such geometric comparisons complement an optimization benchmark that also measures solver outcomes. Hicks--Henne bump functions \citep{hicks1978} deform a reference surface locally, while PARSEC \citep{sobieczky1999} uses parameters tied to geometric features. The class--shape transformation (CST) multiplies a shape function by a class function that captures the overall leading- and trailing-edge behaviour \citep{kulfan2008}. In a polynomial B\'ezier or B-spline representation, control-point ordinates move each surface. A non-uniform rational B-spline (NURBS) also allows control points to be reweighted. Modal methods derive the design directions from a database. \citet{poole2015} constructed efficient variables from airfoil deformation modes, and \citet{li2019} derived separate camber and thickness modes from a large airfoil library. Our plain principal component analysis (PCA) control models both surfaces together. The linear ablation of the hull blend uses separate thickness and camber modes.

Learned representations can constrain shape variation through training. B\'ezier-GAN combines a learned latent space with a B\'ezier curve generator \citep{chen2020}. Separable shape tensors use database geometry to construct an analytic design space that decouples affine transformations from shape deformations \citep{grey2023}. We use an unconstrained multilayer autoencoder as a neural reference and a deterministic hull blend as a database-derived representation with a thickness guarantee. The review by \citet{li2022} distinguishes compact geometric design spaces, aerodynamic surrogates and optimization architectures, each of which can affect an outcome. \citet{wang2023} combine variational encoding and adversarial generation with latent-space optimization. \citet{kang2025} separate thickness and camber generation and use a physics loss to improve feasibility and interpretability. \citet{masood2026} investigate geometric operators and loss scaling in hybrid variational autoencoders. Our additional B\'ezier-GAN comparison covers a re-implementation at one dimension. The other published generators are outside the evaluated set.

The closest geometric precedents are Design-by-Morphing \citep{sheikh2023} and AirDbM \citep{lee2026}. The former searches morphing weights over a library of airfoils and permits extrapolation. AirDbM selects 12 baseline airfoils to reduce the dimension of that search. Our blend keeps the entire training set and uses requested mode scores to determine convex weights. Entropy regularization gives a single smooth solution for each request, following the broader use of positive entropy-based weights in geometric approximation \citep{arroyo2006}. The comparison here concerns the behaviour of this decoder under matched evaluation counts.

Surrogate-based optimization is reviewed by \citet{forrester2009}. \citet{keane2020} use surrogate models for robust design search. \citet{chong2023} compare surrogate-driven and solver-in-the-loop airfoil optimization. Starting-design sensitivity and flow-solver convergence are addressed by \citet{he2019}, while \citet{beiranvand2017} review fair algorithm comparison and reporting. 

\section{Benchmark protocol}

The 16 prespecified tasks provide the confirmatory comparisons (Section~\ref{sec:confirmation}), including the comparison of the more extensively developed hull blend with NURBS. The other task sets are exploratory, with their roles given in Section~\ref{sec:geometry}.

\subsection{Geometry and tasks}\label{sec:geometry}\hyperdef{main}{sec:geometry}{}

The airfoil coordinates come from the authors' earlier triple-parametric autoencoder release \citep{yang2025}, whose licence is recorded as MIT in the benchmark documentation. We use its published split of 1,222 training and 306 held-out curves, each with 192 coordinate pairs. The hull blend and cleaned lookup set negative half-thickness to zero, while the plain controls and autoencoder use the uncleaned coordinates.

We normalize the chord to one and interpolate the upper and lower ordinates, $y_u$ and $y_l$, onto 81 common cosine-spaced stations. We use one database so that lookup and the training fits that set the bases and bounds draw on the same training split. The held-out split is used only for ordinate-fit diagnostics. The dataset release's provenance records are incomplete. Supplementary Sections~\suppref{sec:addedcontrols}{S14} and \suppref{sec:decoderdetails}{S20} give the geometry diagnostics and specify which provenance information is missing. The optimization-task split is distinct from this geometry split. The two development tasks in Table~\ref{tab:taskdefs} support screening and exploratory step selection, and the six test tasks provide a common grid for the primary parameterizations and diagnostic controls. Four added tasks provide a separate exploratory comparison (supplementary Section~\suppref{sec:addedtasks}{S10}).

NACA 2412 supplies a common basis for scoring and fitting the search starts. The reference section has a 0.002-chord trailing-edge opening (supplementary Section~\suppref{sec:implementation}{S11}). The lift-to-drag and fixed-lift drag tasks adapt objective families from the ShapeBench airfoil environment \citep{fazliani2026}. The endurance and three-angle tasks are ours. They use the lift, drag and pitching-moment coefficients $C_L$, $C_D$ and $C_M$, angle of attack $\alpha$ and Reynolds number $Re$. Lift-to-drag tasks maximize $L/D=C_L/C_D$ at one angle or average it over three angles. The endurance task maximizes $C_L^{3/2}/C_D$. The fixed-lift tasks minimize $C_D$, implemented by maximizing $-C_D$ at the requested $C_L$. Each task has a minimum peak thickness $t_{\min}$ and a local thickness floor equal to one-quarter of the symmetric NACA thickness distribution with peak thickness $t_{\min}$, evaluated at the interior stations $0.02<x<0.98$. Three test tasks and one development task also constrain $C_M$. For the three-angle task the lowest $C_M$ enters the constraint.

\begin{table}[!htb]
\centering\small\setlength{\tabcolsep}{5pt}
\caption{Development and test tasks. $Re$ is Reynolds number, $t_{\min}$ is minimum peak thickness as a fraction of chord and $C_{M,\min}$ is the lower bound on the pitching-moment coefficient. A dash indicates no moment bound. $\alpha$ denotes angle of attack, $L/D$ the lift-to-drag ratio, $C_L$ the lift coefficient and $C_D$ the drag coefficient. Start feasibility is assessed on the unfitted NACA 2412 with XFOIL protocol replay and the task constraint tolerances. Its in-box fit is representation-dependent. The final drag task requires a thicker start than NACA 2412.}
\label{tab:taskdefs}\hyperdef{main}{tab:taskdefs}{}
\begin{tabular}{@{}p{2.2cm}p{5.8cm}lrrp{1.4cm}@{}}
\toprule
Split & Objective and operating point & $Re$ & $t_{\min}$ & $C_{M,\min}$ & \shortstack{Start\\feasible} \\
\midrule
Development & Max.\ $L/D$ at $\alpha=4^\circ$ & $1.0\times10^6$ & 0.12 & $-0.100$ & Yes \\
 & Min.\ $C_D$ at $C_L=0.7$ & $3.0\times10^6$ & 0.12 & -- & Yes \\
\addlinespace
Test & Max.\ $L/D$ at $\alpha=2^\circ$ & $6.0\times10^6$ & 0.12 & $-0.080$ & Yes \\
 & Max.\ $L/D$ at $\alpha=6^\circ$ & $5.0\times10^5$ & 0.10 & $-0.133$ & Yes \\
 & Max.\ mean $L/D$ at $\alpha=2^\circ,5^\circ,8^\circ$ & $1.0\times10^6$ & 0.12 & $-0.120$ & Yes \\
 & Max.\ $C_L^{3/2}/C_D$ at $\alpha=5^\circ$ & $2.0\times10^5$ & 0.10 & -- & Yes \\
 & Min.\ $C_D$ at $C_L=0.5$ & $6.0\times10^6$ & 0.12 & -- & Yes \\
 & Min.\ $C_D$ at $C_L=1.0$ & $1.0\times10^6$ & 0.14 & -- & No \\
\bottomrule
\end{tabular}
\end{table}

\subsection{Bounds, starting geometry and search}
\label{sec:bounds}\hyperdef{main}{sec:bounds}{}

A parameterization's decoder maps design variables to surface coordinates. Each entrant is one specified configuration of that map or one database-selection baseline. The seven primary parameterizations cover classical curve and surface-shape families, data-derived modal and autoencoder controls and one convex database blend. The benchmark fixes three nominal dimensions in advance to compare representations at each design-variable count. A shared budget of 700 candidate evaluations gives each optimizer and lookup the same number of opportunities to score a design.

Database lookup scores a uniform random sample of 700 of the 1,222 training airfoils, drawn without replacement and redrawn for each seed, on the NeuralFoil search surrogate (Section~\ref{sec:replay}). It returns the highest-scoring design predicted to meet the constraints, or the highest-scoring design if none is predicted to meet them. The same XFOIL replay and scoring rules apply. Cleaned lookup first clips negative half-thickness to zero.

Each decoder takes $d\in\{8,12,18\}$ design variables. For variables fitted or encoded from training shapes, we expand their observed range by 15\% of its span at each end. The NURBS log-weights have a fixed interval $[-1,1]$ and the CST trailing-edge thickness has a non-negative lower bound. Thus the nominal dimension and the general bounds rule are shared, with decoder-specific boxes. Optimizers operate in coordinates rescaled to the unit box. The reference start is the in-box fit of NACA 2412 in each parameterization. Table~\ref{tab:taskdefs} records the reference geometry's feasibility. Fitting changes the start shape by a representation-dependent amount.

The ranked unit is a decoder configuration: decoder, box rule, start fit, data cleaning and trailing-edge treatment. B\'ezier and B-spline fix trailing-edge thickness at 0.002 chord, CST leaves it free and non-negative, and the hull blend and lookup clip negative thickness to zero. The 15\% box expansion was not varied. The primary conventional boxes carry no shape-regularity constraint. The exploratory control in Section~\ref{sec:lookup-results} adds training-extreme and tighter bounds on geometric descriptors.

Within the 700-candidate budget, the covariance matrix adaptation evolution strategy (CMA-ES) \citep{hansen2001} centres its initial distribution at the reference fit with a unit-box step of 0.15 and populations of 10, 11 and 12 at $d=8,12,18$, respectively, and bounded limited-memory quasi-Newton search (L-BFGS-B) \citep{byrd1995} uses a finite-difference step of $10^{-3}$. L-BFGS-B starts from the fit with Gaussian perturbations of standard deviation 0.02, clipped to the box. Subsequent starts perturb the incumbent by a standard deviation of 0.10. The incumbent is the best candidate evaluated so far, with candidates predicted to meet the constraints ranked first and surrogate score used to order candidates within each group. The run returns the incumbent at the end of the budget. L-BFGS-B estimates each gradient by perturbing the normalized design variables and evaluating the resulting candidates through the same decoder and scoring procedure. This gives every decoder the same gradient calculation and counts the perturbations against the same budget as other candidates. Supplementary Section~\suppref{sec:optimizer-solution}{S11.2} gives the iteration limits and the candidate cost of finite differences. Analytic surrogate gradients and budgets scaled with $d$ were not tested.

The six test tasks, three dimensions, two optimizers and five seeds give 180 runs per parameterization, each with 700 candidate evaluations. A matched cell fixes the task, dimension, optimizer and seed. The development grid comprises 12 screening cells with one seed. The test plan fixed separate thickness and camber weights for the hull blend before screening. The supplement gives the screening results for this blend, joint weights, linear modes, the conventional controls and the autoencoder. Decoder ablations and safeguarded controls use the six test tasks for diagnosis.

An exploratory language-model arm uses Claude Opus 5.5 and GPT-6.1-Sol to propose candidates at $d=12$ for CST, NURBS and the hull blend. It covers the two single-angle lift-to-drag test tasks and two seeds, with 200 candidate evaluations per run (supplementary Section~\suppref{sec:llmsi}{S6} and Table~\suppref{tab:llmcalls}{S26}).

\subsection{Surrogate search and XFOIL replay}
\label{sec:replay}

To verify a returned design in XFOIL, protocol replay uses an upward ramp and retries missing points at half the step, while restart replay adds fresh sessions that approach any still-missing point from neighbouring operating points. Both procedures use the same decoded coordinates, so the comparison tests how verification depends on the path to the operating point. The optimizer receives neither the replay score nor the replay status.

XFOIL 6.99 \citep{drela1989} uses 240 panels, Mach zero, free transition, amplification threshold $N_{\rm crit}=9$ and a 200-iteration limit per point. Each session has a 45 s wall-clock limit. The upward ramp starts at $\alpha=0^\circ$ for angle-specified tasks or $C_L=0.2$ for fixed-lift tasks, with steps of $1^\circ$ or 0.1 in lift coefficient, respectively. For fixed-lift tasks the protocol accepts a point with $|C_L-C_{L,\mathrm{target}}|<0.005$ (released code, Data availability). Supplementary Section~\suppref{sec:replaysettings}{S8} gives the restart offsets.

A \emph{usable replay} passes the geometry check and returns the task's required operating-point results with positive drag and a finite objective. A usable solution can still violate a constraint. A design that was invalid in search is ineligible for XFOIL replay, and its run counts as a failed replay. A multi-angle task requires a result at every requested angle because its objective depends on the full set of points. Verification therefore depends on both the returned shape and the operating points at which it must be evaluated.

Search uses the large NeuralFoil model \citep{sharpe2025}. The search does not use NeuralFoil's confidence output. NeuralFoil fits the coordinates to a CST representation with eight weights per surface and two shared geometric terms before estimating aerodynamic coefficients. For fixed-lift tasks, we sample angles from $-4^\circ$ to $14^\circ$ at $1^\circ$ intervals and linearly interpolate drag and moment at the first upward crossing of the requested lift. Each proposed design consumes one budget slot. The geometry check can reject it before a NeuralFoil call, and a scored design can require several operating points.

NeuralFoil is informed by XFOIL data \citep{sharpe2025}, so replay assesses direct solver behaviour on decoded coordinates within a related low-fidelity modelling framework. Three-dimensional wings, transonic flow, measurements and a Reynolds-averaged Navier--Stokes spot check are outside the scope.

\subsection{Scores and diagnostics}

For either solver, let $J$ be the objective written as a maximization and $J_0$ its value on NACA 2412 evaluated by that solver. For a usable solution the raw score is
\begin{equation}
 S_{\mathrm{raw}}=\frac{J-J_0}{|J_0|}-5(v_t+v_m).
 \label{eq:score}
\end{equation}
Here $v_t$ is the fractional shortfall in peak thickness plus the largest fractional shortfall relative to the local thickness floor, clipped to one for the local term. The moment term $v_m$ is the fractional shortfall below the moment bound, or zero when that bound is absent. A usable solution is marked feasible when $v_t$ and $v_m$ are each at most $10^{-3}$. The geometry check rejects non-finite thickness, non-positive thickness at interior stations or a surface ordinate reaching a magnitude of 0.5 chord. The interior stations satisfy $0.02<x<0.98$, leaving thickness from $x=0.98$ to the trailing edge unchecked. The full-chord positivity check extends this check to all stations strictly between the leading and trailing edges (Section~\ref{sec:shape-controls}). It was post hoc in the exploratory stage and prespecified for confirmation. The search uses the raw score and assigns $-10$ to unusable evaluations.

The primary outcome, the XFOIL replay score, is $\max(-1,S_{\rm raw})$ for a usable XFOIL solution and $-1$ for a failed replay. The penalty and floor apply to all usable solutions, including those within the feasibility tolerance. The \emph{valid rate} counts runs with a usable and feasible XFOIL result, whereas the \emph{replay failure rate} counts runs without a usable result, including cases with no valid design to replay. The \emph{replay score among converged replays} averages floored scores only where a usable solution was obtained. The \emph{surrogate score} is the incumbent's NeuralFoil score, floored at $-1$ for aggregation. The \emph{fidelity gap} is the mean absolute difference between raw surrogate and XFOIL scores over usable replays. The \emph{fit error} is the mean root-mean-square ordinate error of the best-found in-box fits to held-out shapes. NURBS, the hull blend and the autoencoder use the first 60 held-out shapes as a convenience cohort for fit error. The autoencoder uses the first of its five builds at each dimension. The other conventional controls use all 306. The comparison on the common 60-shape cohort is in supplementary Table~\suppref{tab:acfit}{S57}.

\subsection{Matched comparisons and uncertainty}\label{sec:uncertainty}\hyperdef{main}{sec:uncertainty}{}

For each confirmation task, we average replay-score differences between entrants matched on dimension, optimizer and seed where those factors apply, and give the tasks equal weight. We prespecified nine contrasts. K1 is hull blend minus NURBS. K2--K8 subtract the cleaned lookup score from the score of each of the seven primary parameterizations. K9 is hull blend minus linear modes with the full-chord positivity check, called checked linear modes. We resample the task differences for percentile bootstrap intervals \citep{davison1997} and use exact two-sided sign-flip tests \citep{good2005}, with Holm adjustment \citep{holm1979} across these nine contrasts.

The prespecified tests and equivalence assessments on the confirmation set support the main claims. All secondary analyses are descriptive.

The six-task exploratory analysis reports 95\% paired task-bootstrap intervals from 10,000 draws. For its headline contrasts we describe a difference as resolved only when the task-bootstrap and post hoc $t$ intervals both exclude zero. This descriptive rule carries no prespecified error rate. The sign-flip test assumes symmetry of task differences about zero under the null. With six tasks, its smallest two-sided $p$ is $2/64=0.03125$, and the smallest Holm-adjusted value across the five conventional controls (NURBS, B-spline, CST, B\'ezier and PCA modes) is 0.15625, above 0.05. The four added tasks are analysed separately, with post hoc pooling across ten tasks at $d=12,18$ reported in the supplement.

Usable-only comparisons pair designs where both yielded a usable solution. Supplementary Section~\suppref{sec:readingtables}{S1} describes the Wilcoxon signed-rank \citep{wilcoxon1945} and exact McNemar \citep{mcnemar1947} tests used in the secondary analyses.

\subsection{Prespecified confirmation set}
\label{sec:confirmation}\hyperdef{main}{sec:confirmation}{}

The plan for the 16 confirmation tasks fixed the entrants, operating conditions, search settings, replay procedures and contrasts before evaluation. The comparison comprises 3,920 runs with restart replay primary, protocol replay secondary and both procedures applied to the same returned designs. Supplementary Section~\suppref{sec:confsupp}{S19} gives the design and per-entrant counts, and Table~\suppref{tab:conftaskdiffs}{S92} gives the task differences. The plan is available with the code (Data availability).

For K1 and K9, the two equivalence comparisons, the 90\% interval must lie wholly inside the prespecified margin of $\pm0.10$ score units. These assessments use unadjusted intervals and are separate from the nine zero-difference tests. Protocol results and splits by optimizer and dimension are descriptive. A contrast remains unresolved if the Holm-adjusted test leaves the difference uncertain and, where planned, the equivalence criterion is unmet.

The only departure from the plan was to omit descriptive pooling with the ten exploratory tasks because the four added tasks lack $d=8$ and autoencoder results (supplementary Section~\suppref{sec:confsupp}{S19}).

\section{Airfoil parameterizations}

\subsection{Conventional controls and autoencoder}

For CST, the upper and lower surfaces each use $(d-2)/2$ Bernstein weights, with one shared leading-edge term and one trailing-edge thickness variable. The B\'ezier and clamped uniform cubic B-spline decoders use $d/2$ free control ordinates per surface with fixed control abscissae. Both fix the leading-edge ordinates and use a trailing-edge thickness of 0.002 chord. For cubic NURBS, let $k=d/2$. Each surface has $k-\lfloor k/3\rfloor$ free ordinates and $\lfloor k/3\rfloor$ variable log-base-two weights on selected interior control points, with other weights fixed at one. The log-weight bounds correspond to weights between 0.5 and 2. At equal $d$ the NURBS decoder consequently has fewer free control ordinates than the B-spline. The PCA control adds the first $d$ principal modes of the concatenated surface ordinates to their training mean.

The autoencoder maps the 162 ordinates to $d$ latent coordinates through layers of width 128 and 64, with a mirrored decoder and hyperbolic-tangent hidden activations. Training centres each ordinate, scales by the overall training standard deviation and minimizes mean squared reconstruction error with 1,500 full-batch Adam updates \citep{kingma2015} at learning rate 0.002. Its latent box is obtained from the encoded training shapes. The autoencoder is rebuilt by seed and dimension. The conventional bases and the hull blend are deterministic, so the seed changes only their search trajectories.

\subsection{Maximum-entropy hull blend}

The hull blend mixes half-thickness $h=(y_u-y_l)/2$ and camber $m=(y_u+y_l)/2$. We clip negative training half-thickness to zero, retain separate principal modes, rank them by pooled variance and keep at least two per field. At $d=8,12,18$, thickness and camber counts are $4+4$, $6+6$ and $9+9$. Scores are whitened by their training standard deviations.

For one field, let $F_i$ be training field $i$, $T_i$ its whitened scores and $z_b$ the request. The regularization weight $\varepsilon$ balances the mismatch in mode scores against the preference for higher entropy in the weights. With $n=1{,}222$ and simplex $\Delta_n=\{w_i\geq0,\ \sum_iw_i=1\}$, the decoder is
\begin{equation}
 w^\star=\arg\min_{w\in\Delta_n}
 \left\{\frac{\|\sum_iw_iT_i-z_b\|^2}{2\varepsilon}
 +\sum_iw_i\log(nw_i)\right\},
 \qquad F(z_b)=\sum_iw_i^\star F_i.
 \label{eq:decoder}
\end{equation}
Separate weights give $y_u=m+h$ and $y_l=m-h$. Non-negative weights on clipped half-thickness fields guarantee non-negative thickness by construction at the stations. Task thickness floors and usable aerodynamic solutions still require checking. We select $\varepsilon$ per block by reconstruction on every fifth training shape, fitting features on the remainder, over seven values between $10^{-3}$ and 1. Both blocks select $10^{-3}$ at each dimension, the smallest grid value, so the optimum was not bracketed. The deployed library uses all training shapes. Supplementary Sections~\suppref{sec:convex-weights}{S20.2} and \suppref{sec:optimizer-solution}{S11.2} give the dual objective, numerical solution and fitting details.

\subsection{Full-chord and diagnostic controls}\label{sec:shape-controls}

The full-chord positivity check rejects a design during search if $y_u-y_l\leq0$ at any station strictly between the leading and trailing edges. Linear modes use separate thickness and camber bases, while ordinary PCA modes use a joint surface basis. Their exploratory checks, a PCA basis built on clipped data, stationwise training-envelope safeguards and hull-blend ablations use the six test tasks. The same linear-modes check is prespecified for confirmation. Supplementary Section~\suppref{sec:decoderdetails}{S20} retains the factorial definitions, joint weights, regularization variants, stationwise clipping controls and other post hoc controls. Further exploratory experiments add the check to five entrants, repeat lookup and checked linear modes on the four added tasks, and sample the search boxes (supplementary Section~\suppref{sec:additionalchecks}{S16}).

\section{Results}
\label{sec:results}

\subsection{Confirmatory and exploratory evidence}

\begin{figure}[!htbp]
\centering
\includegraphics[width=\linewidth]{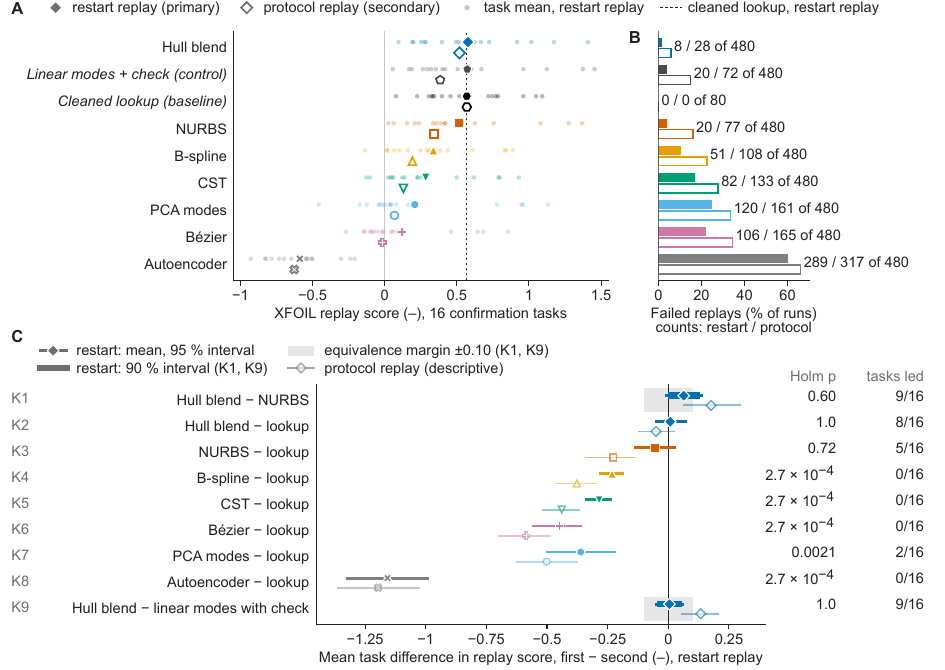}
\caption{The 16 prespecified confirmation tasks, comprising 3,920 runs. Each primary parameterization and the linear modes with the full-chord positivity check have 480 runs apiece. Cleaned lookup has 80. CST denotes class--shape transformation, NURBS denotes non-uniform rational B-splines and PCA denotes principal component analysis. (A) Mean scores of nine entrants, with filled markers for restart replay (primary) and open markers for protocol replay (secondary). Faint points are restart task means. (B) Failed replays as a share of runs, with counts. (C) The nine prespecified contrasts, 95\% task-bootstrap intervals, Holm-adjusted $p$ values and tasks led under restart. Thick bars show the 90\% intervals and grey bands the $\pm0.10$ margin for K1 and K9. Faint open estimates and intervals show protocol replay descriptively. Tests are exact two-sided sign-flip tests on 16 task differences \citep{good2005}, with Holm adjustment \citep{holm1979}. Intervals use 10,000 task-bootstrap draws. No confirmation value is pooled with the ten exploratory tasks.}
\label{fig:confirmation}
\end{figure}

Under the primary restart replay, five of the seven primary parameterizations scored below cleaned lookup after adjustment for the nine prespecified comparisons (Figure~\ref{fig:confirmation}). Table~\ref{tab:summary} summarizes the exploratory lookup, full-chord and lookup-start comparisons, and Table~\ref{tab:confcontrasts} gives the prespecified contrasts.

\input{tables/tab_headline_summary}
\FloatBarrier

\subsection{Comparison of the seven parameterizations}

Under restart replay, the hull blend, checked linear modes and cleaned lookup have the three highest means, followed by NURBS, B-spline, CST, PCA modes, B\'ezier and the autoencoder (Table~\ref{tab:confentrants}). Under protocol replay, cleaned lookup moves to first, ahead of the hull blend and checked linear modes, and the order of the seven primary parameterizations stays the same. Supplementary Section~\suppref{sec:confsupp}{S19} gives the descriptive splits by optimizer and dimension, and supplementary Section~\suppref{sec:budgetcontrols}{S17} gives the exploratory step-size comparison.

The hull blend--NURBS contrast is the only prespecified comparison between two primary parameterizations. The hull blend averaged $+0.063$ relative to NURBS under restart, with a 95\% task-bootstrap interval of $[-0.013,+0.144]$ and Holm $p=0.60$ (Table~\ref{tab:confcontrasts}). Its 90\% interval also extends beyond the equivalence margin. The order of the means can therefore describe this grid while leaving the difference between these two entrants unresolved. The hull blend also received more development than NURBS, including screening on the development tasks, training-based regularization selection and clipping of negative input half-thickness (supplementary Section~\suppref{sec:ablations}{S5}). The contrast therefore applies to the configurations tested and cannot separate the decoder from the effects of that development.

\begingroup
\makeatletter
\setlength{\@fptop}{0pt}
\setlength{\@fpsep}{18pt}
\setlength{\@fpbot}{0pt plus 1fil}
\makeatother
\input{tables/tab_conf_contrasts}
\input{tables/tab_conf_entrants}
\FloatBarrier
\endgroup

\begin{figure}[!htbp]
\centering
\includegraphics[width=0.94\linewidth]{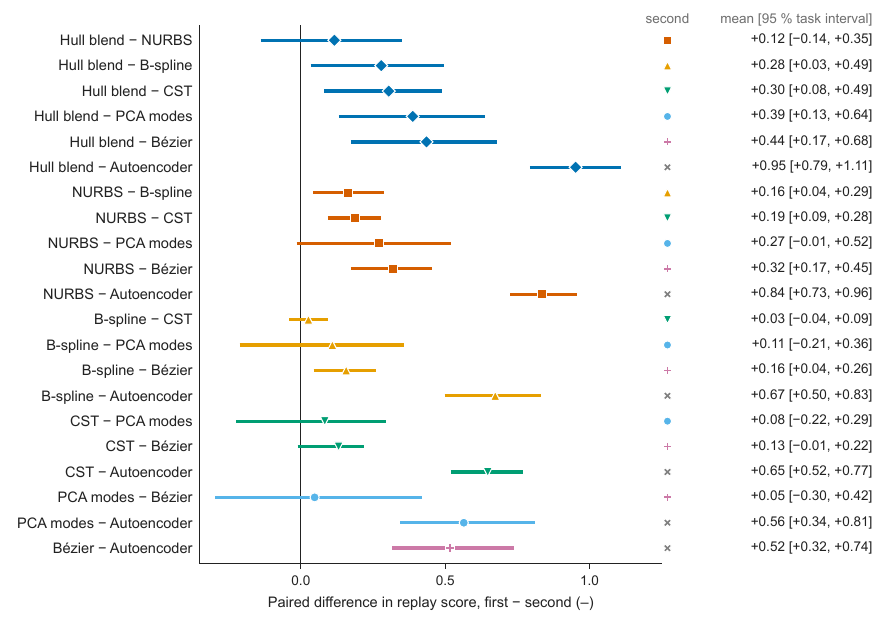}
\caption{All-pairs protocol-replay score differences for the seven primary parameterizations on the six exploratory test tasks. Filled markers show the means of six paired task means, with each first-named entrant retaining its own marker. Right-hand markers identify the second-named entrant. Horizontal bars are 95\% task-bootstrap intervals \citep{davison1997}. Positive values favour the first-named entrant. Failed replays enter at $-1$. Intervals use 10,000 task-bootstrap draws. These comparisons are exploratory and unadjusted. CST denotes class--shape transformation, NURBS denotes non-uniform rational B-splines and PCA denotes principal component analysis.}
\label{fig:allpairs}\hyperdef{main}{fig:allpairs}{}
\end{figure}

The exploratory six-task all-pairs view gives the same seven-entrant order under protocol replay (Figure~\ref{fig:allpairs}). With restart, B\'ezier and PCA exchange places. Their task-level contrasts show the uncertainty around this descriptive ordering. For example, NURBS minus B-spline is $+0.162$ under protocol replay, with a bootstrap interval of $[0.043,0.288]$ and a $t$ interval of $[-0.015,0.340]$. At matched free ordinates, the CMA-ES difference is $+0.008$ with $[-0.246,0.273]$ under protocol replay. Different dimensions prevent isolation of rational weights (supplementary Sections~\suppref{sec:allpairs}{S7}, \suppref{sec:addedcontrols}{S14} and \suppref{sec:warmstart}{S15}).

Restarting XFOIL from neighbouring points removes most failed replays of the two leading parameterizations on the exploratory tasks. Hull-blend failures fall from 24 to four and NURBS failures from 28 to three. Their mean difference narrows from 0.116 to 0.054, with a restart interval of $[-0.084,0.200]$. Failure counts therefore depend on the replay procedure. Supplementary Sections~\suppref{sec:replaysettings}{S8} and \suppref{sec:lookupsupp}{S13} show the settings, session outcomes and the separate post hoc pooling of the exploratory tasks.

\begin{figure}[!htbp]
\centering
\includegraphics[width=0.86\linewidth]{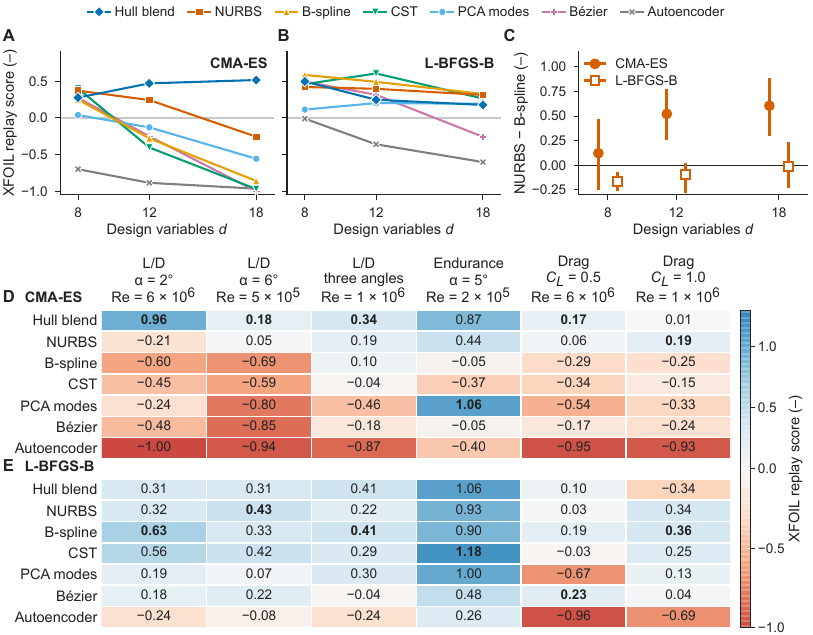}
\caption{Protocol-replay scores by optimizer, dimension and task on the six exploratory test tasks. (A) and (B) Means of 30 runs per dimension and optimizer. (C) Paired NURBS minus B-spline score at equal nominal dimension, with 95\% task-bootstrap intervals \citep{davison1997}. (D) and (E) Per-task means of 15 runs per optimizer and parameterization. Here $\alpha$ is angle of attack, $Re$ Reynolds number, $C_L$ lift coefficient, $C_D$ drag coefficient and $L/D$ the lift-to-drag ratio (Table~\ref{tab:taskdefs}). Failed replays enter at $-1$. Bold values in (D) and (E) mark the best mean in each task column. The diverging colour scale is centred at zero, the score of a design that matches the NACA 2412 objective without constraint violation. CST denotes class--shape transformation, NURBS denotes non-uniform rational B-splines and PCA denotes principal component analysis. CMA-ES denotes covariance matrix adaptation evolution strategy and L-BFGS-B denotes limited-memory Broyden--Fletcher--Goldfarb--Shanno with bounds.}
\label{fig:grid}
\end{figure}

Optimizer dependence is visible in Figure~\ref{fig:grid}: the hull blend leads under CMA-ES at $d=12,18$, while B-spline, CST and NURBS score above it under L-BFGS-B when averaged over the three dimensions. The exploratory optimizer interaction measures how much the hull blend's score difference from a comparator changes between CMA-ES and L-BFGS-B. Both the 95\% task-bootstrap and $t$ intervals for that change lie above zero for B-spline and CST. At least one interval includes zero for NURBS (supplementary Section~\suppref{sec:warmstart}{S15}).

\subsection{Database-lookup baseline}\label{sec:lookup-results}

The lookup comparison tests whether exploring a continuous design space improves on choosing among airfoils already available in the training library. Lookup spends its candidate budget on a sample of existing sections. Search uses the same budget to evaluate sections made by a decoder, including shapes the lookup cannot select. Both use the surrogate to choose a design for replay, so the comparison asks whether the ability to generate new shapes yields a better verified design under the same selection and verification rules. The lookup score is a baseline at the matched budget, and depends on which airfoils are sampled and how the surrogate ranks them.

At 700 candidate evaluations under restart replay, none of the seven primary parameterizations was shown to beat cleaned lookup. B-spline, CST, B\'ezier, PCA modes and the autoencoder scored below it after Holm adjustment across the nine prespecified contrasts (Table~\ref{tab:confcontrasts}). The hull-blend and NURBS differences remained uncertain. B-spline and CST had higher means at $d=8$ and lower means at $d=12$ and $18$, with larger deficits under CMA-ES than L-BFGS-B, but these descriptive splits cover only parts of the grid and leave the overall matched-budget result unchanged (supplementary Table~\suppref{tab:confsplit}{S94}).

\begin{figure}[!htbp]
\centering
\includegraphics[width=\linewidth]{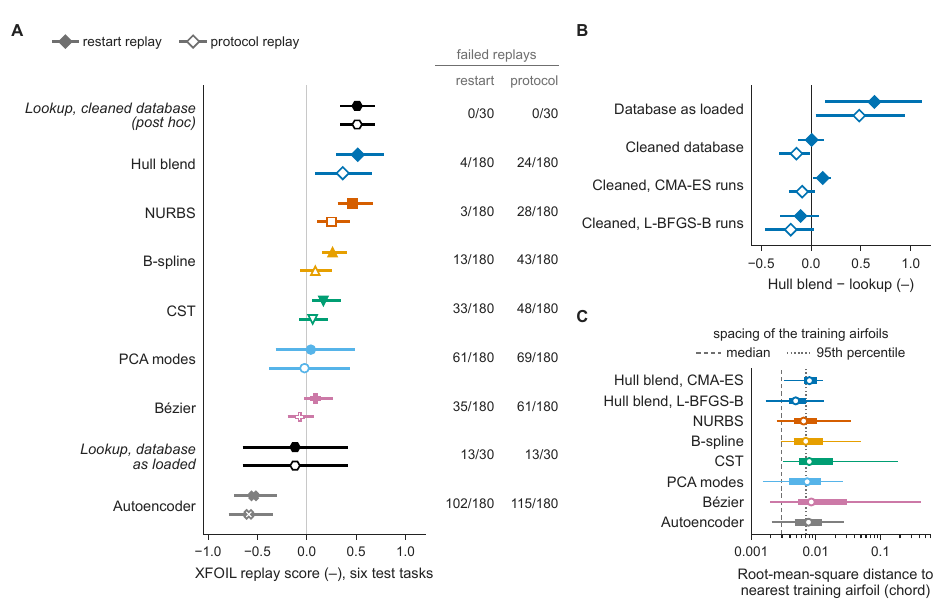}
\caption{Database lookup and distance to the training airfoils. (A) Mean replay scores and 95\% task-bootstrap intervals \citep{davison1997} for the seven primary parameterizations (180 runs each) and lookup (30 runs), under restart replay (filled) and protocol replay (open). Lookup scores 700 sampled training airfoils per task and seed. The comparison is post hoc. Cleaning clips negative thickness as the blend does. (B) Hull blend minus lookup, paired by task and seed. Optimizer rows use the cleaned lookup. (C) Root-mean-square distance over the 162 ordinates to the nearest training airfoil, in chord units, showing the range, quartiles and median. Vertical lines mark the median and 95th percentile of training nearest-neighbour spacing. Supplementary Table~\suppref{tab:detail48}{S47} summarizes these distances by optimizer and dimension. CST denotes class--shape transformation, NURBS denotes non-uniform rational B-splines and PCA denotes principal component analysis. CMA-ES denotes covariance matrix adaptation evolution strategy and L-BFGS-B denotes limited-memory Broyden--Fletcher--Goldfarb--Shanno with bounds.}
\label{fig:lookup}
\end{figure}

In the post hoc lookup comparison on the six exploratory test tasks, clipping negative database thickness eliminated lookup failures and raised the mean lookup score (Figure~\ref{fig:lookup}).

The paired differences in Figure~\ref{fig:lookup}B compare scores that incorporate aerodynamic gains, penalties and failed replays. Lower scores for the conventional decoders accompanied more failed replays. Figure~\ref{fig:lookup}C measures geometric departure from the library. A search can score above lookup while returning a design close to a training airfoil.

\begin{figure}[!htbp]
\centering
\includegraphics[width=0.88\linewidth]{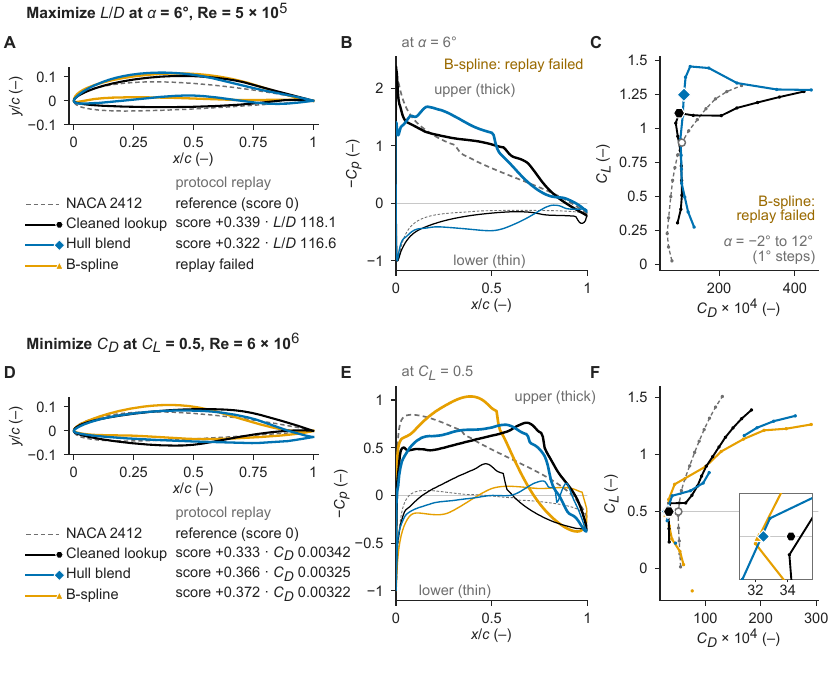}
\caption{Returned shapes, pressure distributions and drag polars for two exploratory tasks. For each task, the hull blend and B-spline examples use CMA-ES at $d=12$ and the first seed, with cleaned lookup matched on task and seed. Panels (A--C) show lift-to-drag maximization at $\alpha=6^\circ$, $Re=5\times10^5$, and (D--F) show drag minimization at $C_L=0.5$, $Re=6\times10^6$. Panels (A, D) show the returned shapes and protocol-replay scores. Panels (B, E) show pressure at the task operating point, with thick and thin curves for the upper and lower surfaces. Large markers in (C, F) show the replay operating points and the open grey circle marks the NACA 2412 reference. Separate XFOIL sweeps use the replay settings in Section~\ref{sec:replay} over $-2^\circ$ to $12^\circ$. The curves break at unconverged points, listed in supplementary Section~\suppref{sec:replaysettings}{S8}. The B-spline design on the lift-to-drag task had no usable replay, pressure curve or polar. $\alpha$ is angle of attack, $Re$ Reynolds number, $C_L$ lift coefficient, $C_D$ drag coefficient, $C_p$ pressure coefficient and $c$ chord length. CMA-ES denotes covariance matrix adaptation evolution strategy.}
\label{fig:shapescp}
\end{figure}

Figure~\ref{fig:shapescp} shows individual returned designs. On the lift-to-drag task, lookup has a leading-edge suction peak and the hull blend has a lower peak farther aft. On the fixed-lift drag task, the three designs have upper-surface suction maxima aft of the reference maximum. These examples provide no ranking evidence.

The mean for cleaned lookup also exceeded those of the hull blend and checked linear modes on the four added tasks under both replay procedures. Comparisons restricted to usable replays and alternative failure floors show sensitivity to how failures enter the score (supplementary Sections~\suppref{sec:additionalchecks}{S16} and \suppref{sec:budgetcontrols}{S17}).

Search from the lookup airfoil did not show an improvement over lookup alone across sixteen exploratory contrasts, one for each combination of four parameterizations, two optimizers and two replay procedures. The smallest Holm-adjusted $t$-test $p$ was 0.128. Within the post hoc family of four L-BFGS-B restart contrasts, B-spline scored higher than lookup by the Holm-adjusted $t$ test ($p=0.032$), with $p=0.125$ for the Holm-adjusted exact sign-flip test (Table~\ref{tab:summary} and supplementary Section~\suppref{sec:warmstart}{S15}).

In the post hoc budget sweep, the hull blend with 20,000 candidate evaluations scored $+0.189$ above lookup with 700 under restart replay, with both the task-bootstrap and $t$ intervals above zero. The intervals are unadjusted and the budgets differ. The protocol-replay difference remained uncertain.

With step sizes selected on the development tasks, the NURBS, B-spline and CST differences from lookup remained unresolved under restart replay on the six test tasks (supplementary Section~\suppref{sec:budgetcontrols}{S17}). With tighter training-derived bounds, the NURBS--lookup difference was unresolved ($+0.032$, task interval $[-0.067,+0.120]$, $t$ interval $[-0.103,+0.166]$), and equivalence within the 0.10 score-unit margin was not shown (supplementary Section~\suppref{sec:shapegeometry}{S18}).

\subsection{Full-chord positivity check}

Linear modes with the full-chord positivity check and the hull blend met the grid-averaged equivalence criterion under restart replay (with nearby-point retries). The mean hull-blend advantage was $+0.005$, with a 90\% interval of $[-0.046,+0.055]$ inside the prespecified margin of $\pm0.10$ score units. The average masks differences of $-0.101$, $-0.103$ and $+0.218$ at $d=8,12,18$, respectively. Protocol replay gives $+0.134$ (95\% interval $[0.053,0.210]$). Its interval overlaps the margin boundary (supplementary Section~\suppref{sec:confsupp}{S19}).

Requiring positive thickness along the chord reduced failed replays for linear modes under both replay procedures on the six exploratory tasks. Applying the same check to joint surface PCA modes left them below the hull blend, so these comparisons leave the effects of separate thickness and camber bases, hull membership and entropy weighting unseparated (supplementary Section~\suppref{sec:ablations}{S5}). Repairing only crossed tails recovered failed replays in some of the linear-mode designs. Uniform box samples also yielded a larger share of usable replays for the hull blend than for any other parameterization on the sampled lift-to-drag task. Many failed conventional designs, however, remained within every training-derived descriptor bound (supplementary Sections~\suppref{sec:additionalchecks}{S16}--\suppref{sec:shapegeometry}{S18}).

\subsection{Surrogate versus replay ranking}

Lookup and the optimizers both use NeuralFoil to choose which design to return. If the surrogate ranks designs favourably in a region where XFOIL gives lower scores or fails to converge, an optimizer can use its candidate budget to find designs whose apparent gains do not carry through to replay. The lookup comparison therefore depends on how well scores for the selected designs transfer to the verifier. B-splines have the highest exploratory mean surrogate score. The autoencoder ranks second on the surrogate and last on protocol replay. The surrogate and replay rankings agree more closely under L-BFGS-B than under CMA-ES, although the intervals for this difference span zero under both replay procedures (supplementary Section~\suppref{sec:additionalchecks}{S16}).

\begin{figure}[!htbp]
\centering
\includegraphics[width=0.90\linewidth]{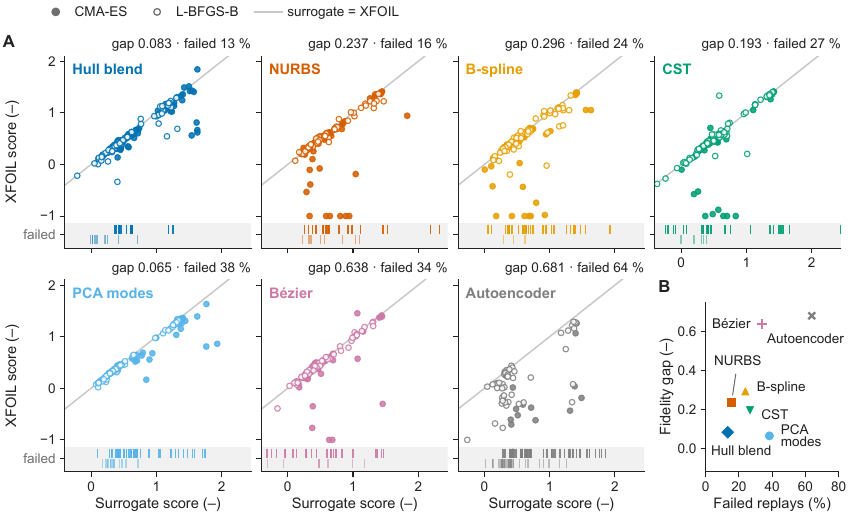}
\caption{Surrogate-to-XFOIL disagreement for returned designs. (A) The horizontal surrogate-score range is $-0.4$ to 2.45. Nine B-spline runs (4.63--9.69) and three CST runs (2.68--2.84) lie above it. Below it lie 32 B\'ezier and 16 CST runs. Each parameterization has 180 runs. Filled and open markers denote CMA-ES and L-BFGS-B. The diagonal indicates equal scores. Tick marks below the axis indicate failed replays. The XFOIL scores of usable solutions are plotted after flooring. (B) Mean absolute score gap before flooring, over usable replays, and the fraction of all runs without a usable replay. The gaps can exceed the distances visible in (A). These are six exploratory test tasks under protocol replay. NeuralFoil fits a CST representation with eight upper-surface, eight lower-surface and two shared terms for prediction. XFOIL receives the decoded coordinates. Failed replays leave designs unverified. CST denotes class--shape transformation, NURBS denotes non-uniform rational B-splines and PCA denotes principal component analysis. CMA-ES denotes covariance matrix adaptation evolution strategy and L-BFGS-B denotes limited-memory Broyden--Fletcher--Goldfarb--Shanno with bounds.}
\label{fig:gap}\hyperdef{main}{fig:gap}{}
\end{figure}

Figure~\ref{fig:gap} separates score disagreements among usable replays from cases where the solver gives no usable result.

PCA modes show that a small fidelity gap can coexist with frequent failures. The two quantities have different denominators. The gap describes how closely the solvers agree where verification succeeds, and the failure rate describes how often that comparison is possible. Neither quantity alone describes the performance of the returned designs (supplementary Sections~\suppref{sec:fidelityfit}{S4}, \suppref{sec:addedcontrols}{S14} and \suppref{sec:warmstart}{S15}).

In a post hoc analysis of returned designs, low NeuralFoil confidence distinguished failed restart replays more clearly for B-spline, CST and B\'ezier than for PCA modes and the autoencoder. A separate post hoc search on the same 16 tasks used the AeroSandbox tutorial threshold of 0.90 \citep{sharpe_nftutorial} and did not improve mean replay scores for B-spline, CST or B\'ezier. At $d=18$ under the shared CMA-ES step, 237 of 240 searches for these decoders returned no design that passed the guard (supplementary Section~\suppref{sec:confidence}{S21}).

\subsection{Additional entrants and sensitivity checks}
\begin{figure}[!htbp]
\centering
\includegraphics[width=0.94\linewidth]{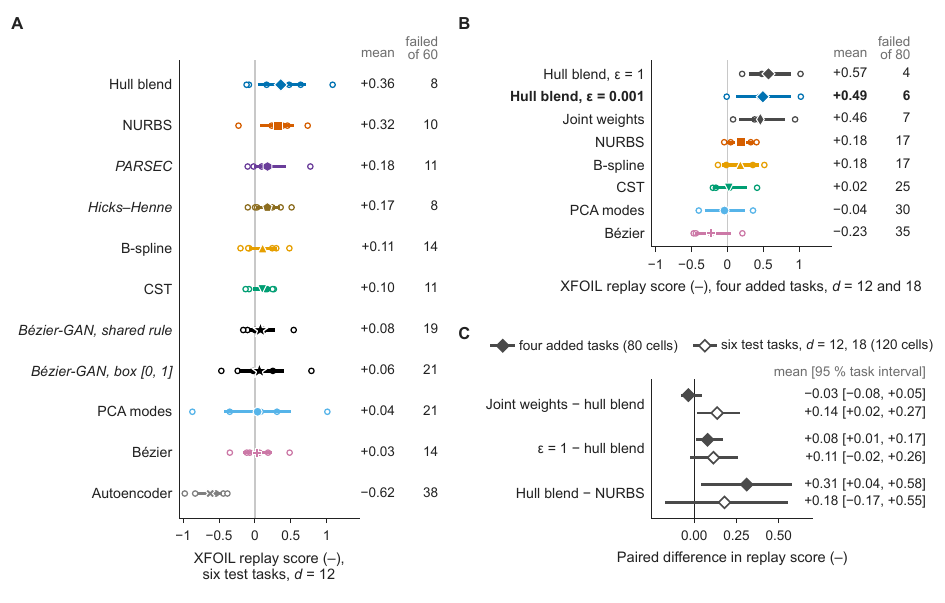}
\caption{Additional parameterizations and operating points under protocol replay in the exploratory stage. (A) The six test tasks at $d=12$, both optimizers and five seeds, giving 60 runs per entrant. Added entrants are the PARSEC variant (labelled `PARSEC'), Hicks--Henne and a B\'ezier-GAN re-implementation under two boxes, the shared training-data rule and the published $[0,1]$ box. The boxes use the same trained models and 12 latent coordinates. (B) Four added tasks at $d=12,18$, both optimizers and five seeds, giving 80 runs per entrant. (C) Paired contrasts on the four added tasks and the six-task subset at the same nominal dimensions. Filled markers show means and open circles in (A) and (B) show task means. Intervals use the task bootstrap \citep{davison1997}. Bold in (B) identifies the primary hull blend, $\varepsilon=0.001$. $\varepsilon$ is the entropy-regularization weight. CST denotes class--shape transformation, NURBS denotes non-uniform rational B-splines and PCA denotes principal component analysis. The supplement defines the four added tasks and training settings.}
\label{fig:added}
\end{figure}

On the six exploratory test tasks, most of the hull blend's replay-score gain over unchecked linear modes was recovered by constraining half-thickness alone. The half-thickness blend paired with linear camber isolates this change (supplementary Section~\suppref{sec:ablations}{S5}). The stationwise training-envelope clamp recovered part of the gain, with the remaining difference from the hull blend unresolved (supplementary Sections~\suppref{sec:ablations}{S5} and \suppref{sec:decoderdetails}{S20}). Joint weights and alternative regularization values scored above the primary hull blend on those six tasks under protocol replay, and the joint-weight advantage did not persist on the four added tasks (supplementary Sections~\suppref{sec:ablations}{S5} and \suppref{sec:addedtasks}{S10}). At other constraint-penalty weights, the same returned designs gave the same order of the seven parameterizations within each replay procedure (supplementary Section~\suppref{sec:additionalchecks}{S16}).

Both language-model optimizers gave the hull blend a higher mean replay score than NURBS and CST in the small two-task comparison at 200 candidate evaluations (supplementary Sections~\suppref{sec:llmsi}{S6} and \suppref{sec:llm-prompt}{S11.4}).

At $d=12$ under protocol replay, the PARSEC variant and Hicks--Henne scored between NURBS and B-spline, and the B\'ezier-GAN re-implementation scored above the plain autoencoder (Figure~\ref{fig:added}A and supplementary Section~\suppref{sec:additionalentrants}{S9}).

\FloatBarrier
\section{Discussion}

\subsection{Nominal dimension and accessible shapes}\label{sec:accessible}

Nominal dimension does not specify accessible geometry. Most hull-blend requests returned by CMA-ES were saturated, meaning that at least one decoded score differed from its requested value by more than 0.05 training standard deviations. This mismatch is a proxy for requests beyond the training feature hull. The decoder concentrated weight on few airfoils. This behaviour is consistent with lookup and local interpolation under the evolution strategy (supplementary Section~\suppref{sec:shapegeometry}{S18}). The unbalanced groups of returned designs leave a causal effect of saturation unresolved.

Effective rank counts singular values of the box-normalized decoder Jacobian above $10^{-6}$ of its largest singular value. At $d=18$ under CMA-ES on the exploratory test tasks, the hull blend had median effective rank 5 and the other six decoders had full rank (supplementary Table~\suppref{tab:acrankeff}{S58}). Across six decoder variants, effective rank does not order replay scores (supplementary Table~\suppref{tab:af_rank}{S78}). Full-rank linear modes with the check meet the confirmatory grid-averaged equivalence criterion under restart, so the results leave the benefit of having fewer locally active shape directions than nominal design variables unresolved.

The rank describes local changes near a returned design. A direction that changes the surface very little there may have a larger effect elsewhere in the box. The thickness tests probe a different property of the accessible shapes. Linear modes can produce a crossing near the trailing edge even when the surfaces pass the interior thickness check. Blending non-negative thickness fields limits the shapes the decoder can reach, and the full-chord check limits which shapes reach the surrogate without changing the linear decoder. Two parameterizations with the same number of variables can thus offer different local shape changes and admit different thickness profiles.

On the common held-out cohort, PCA has the lowest fit error, yet its replay reliability trails several less accurate representations (supplementary Section~\suppref{sec:addedcontrols}{S14}).

\subsection{Evaluation counts and computational cost}

Matching evaluation counts excludes training, fitting and decoding costs. Hull-blend builds took 1.9--2.9 seconds and decoding 3.9--6.6 milliseconds per design. Language-model proposals add call cost and latency. Equal counts make the allocation of candidate evaluations comparable. A proposal rejected by the geometry check spends a budget slot before any NeuralFoil call. A decoder that passes the check more often can therefore expose the optimizer to more aerodynamic scores within the same candidate budget. Candidates that reach the surrogate can also require several operating points, depending on the task. The budget measures opportunities to propose and assess a shape, while the number of completed aerodynamic analyses depends on the proposals and on the task. Elapsed time also depends on the work required to construct a candidate and on whether the optimizer proposes it locally or requests a batch from a language model.

\subsection{Interpretation and scope}\label{sec:scope}

The replay score combines aerodynamic gain, constraint penalties and a floor for very low scores or failed replays. A higher mean can reflect better usable designs, more frequent usable replays, or both. Under restart there were 8/480 failures for the hull blend, 20/480 for NURBS, 51/480 for B-spline and 82/480 for CST, against 0/80 for lookup (Table~\ref{tab:confentrants}). These counts measure reliability under the stated verification procedure and leave the aerodynamic quality of failed designs uncertain. Comparing usable scores alone conditions on a subset that can differ from one entrant to another.

Most intermediate incumbents were never replayed. The matched-budget endpoint therefore gives little evidence about when during search a design with a higher XFOIL score first became available. The intermediate surrogate scores describe progress on the quantity used by the optimizers (supplementary Section~\suppref{sec:fidelityfit}{S4}).

The lookup comparison for PCA modes and the autoencoder also reflects different treatment of the database. Both use the uncleaned coordinates, while lookup and the hull blend clip negative thickness. The cleaned-PCA control tests that choice on the exploratory tasks (supplementary Table~\suppref{tab:acthickness}{S56}). Cleaned lookup has a surrogate-to-XFOIL gap of 0.051. Its returned airfoils may be closer to the surrogate's training distribution than search-generated designs, and the benchmark leaves that contribution to the gap unresolved.

The confidence guard tests one threshold with hard rejection, a flat penalty and the shared optimizer step. The post hoc result applies to that combination. Graded constraints and constrained optimizers could behave differently.

Confirmation covers its fixed settings. Resampling whole tasks preserves dependence among runs that share the same operating conditions. The intervals quantify uncertainty in the equal-weight mean difference when tasks are resampled. They leave open how the mean differences would change with other operating conditions. The exploratory decoder ablations and the thickness, bounds and optimizer controls used the six test tasks. Checked linear modes and cleaned lookup were also evaluated on four added tasks. On a database without crossed tails, the full-chord positivity check may change little. At $N_{\rm crit}=9$ and Reynolds numbers up to $Re=6\times10^6$, free transition permits laminar-bucket drag levels that forced transition would remove. The reported lift-to-drag ratios apply to smooth sections under these transition assumptions, and forced transition could change the entrant comparisons (Section~\ref{sec:replay}).

Airfoil parameterization benchmarks should include database lookup at the matched evaluation budget and report the replay procedure and optimizer settings alongside scores and failed-replay counts. Failed replays should remain identified as unverified designs.

\section{Conclusions}

On 16 tasks fixed in advance, we compared seven decoder configurations at matched nominal dimension under two optimizers and XFOIL replay. Each search used 700 candidate evaluations. Cleaned lookup also scored 700 candidates and returned the highest-scoring airfoil predicted to be feasible, with the highest score overall as a fallback. Under restart replay, none of the seven primary parameterizations was shown to beat cleaned lookup after adjustment. Five scored below it. For conventional decoders, this deficit is accompanied by more failed replays. The descriptive differences from lookup vary by optimizer. B-spline and CST had higher means than lookup at $d=8$ and lower means at $d=12$ and $18$, with the largest deficits at $d=18$ (Section~\ref{sec:lookup-results}). Exploratory selection of step sizes on the development tasks also leaves their differences from lookup unresolved under restart replay.

In the post hoc budget sweep, the hull blend with 20,000 candidate evaluations scored $+0.189$ above cleaned lookup with 700 evaluations under restart replay. The unadjusted 95\% task-bootstrap and $t$ intervals both excluded zero (Section~\ref{sec:lookup-results}). The budgets differed, and the difference was unresolved under protocol replay.

The score difference between the convex, entropy-regularized hull blend and NURBS remained uncertain, and equivalence within 0.10 score units was not established. Applying both replay procedures to the same confirmation designs gives the same order of the seven parameterizations. The order changes with optimizer and step size in the exploratory comparisons.

On the six exploratory tasks, the full-chord positivity check reduced failed replays for linear modes. On the confirmation tasks, checked linear modes and the hull blend met the prespecified equivalence criterion for grid-averaged scores under restart replay. The differences varied by dimension and replay procedure.

The scope is one training library of 1,222 sections, with a separate held-out split for fit diagnostics, and two-dimensional incompressible analysis.

\section*{Conflicts of interest}

The authors declare that they have no known competing financial interests or personal relationships that could have appeared to influence the work reported in this paper.

\section*{Author contributions}

\textbf{Shaoliang Yang}: Methodology, Software, Formal analysis, Writing -- original draft. \textbf{Jun Wang}: Conceptualization, Funding acquisition, Supervision, Writing -- review \& editing.

\section*{Funding}

This work is supported by Santa Clara University.

\section*{Data availability}

The source airfoil dataset is described by \citet{yang2025}. The supplementary information reports the benchmark metrics and matched contrasts. The benchmark code and the run-level records are available at \url{https://github.com/nbbllxx0/airfoil-param-benchmark}.

\section*{Acknowledgments}

The authors designed the study, conducted the experiments and analysis, and wrote the manuscript, using artificial intelligence (AI) assistance at their discretion. OpenAI Codex assisted manuscript editing. Codex and Claude-based tools supported software development, experiments, and analysis. After using these tools, the authors reviewed and edited the content as needed. The authors retain full responsibility for the final content.

%% file: tables/tab_headline_summary.tex
\begin{table}[!htb]
\centering\small\setlength{\tabcolsep}{5pt}
\caption{Exploratory and post hoc headline comparisons on six tasks.}
\label{tab:summary}
\begin{tabular}{@{}>{\raggedright\arraybackslash}p{5.0cm}>{\raggedright\arraybackslash}p{4.5cm}>{\raggedright\arraybackslash}p{5.8cm}@{}}
\toprule
Contrast and replay & Estimate [interval] & Reading \\
\midrule
Hull blend $-$ lookup, protocol & $-0.146\ [-0.319,-0.011]$\newline $[-0.370,+0.078]$ ($t$) & Unresolved because the $t$ interval includes zero \\
Hull blend $-$ checked linear modes, protocol & $+0.059\ [-0.121,+0.197]$ & Unresolved \\
Lookup-start B-spline $-$ lookup\newline L-BFGS-B, $d=12$, restart & $+0.176\ [+0.019,+0.332]$ & Holm $t$-test $p=0.032$ over four post hoc contrasts. Unresolved over all sixteen. \\
\bottomrule
\end{tabular}
\tabnote{The intervals beside the first two estimates are 95\% task-bootstrap intervals. The first row also gives the 95\% $t$ interval from supplementary Table~\suppref{tab:actint}{S51}. The last row compares 1,400 candidate evaluations (700 for lookup plus 700 for search) with 700 for lookup alone. The four L-BFGS-B restart contrasts were selected post hoc. The adjusted tests use Holm's procedure \citep{holm1979}. The last row gives the Bonferroni $t$ interval for B-spline. The four intervals have individual coverage $1-0.05/4$, giving at least 95\% simultaneous coverage. For B-spline, the Holm-adjusted $t$-test value over four is 0.032 and the Holm-adjusted exact sign-flip value is 0.125. The sixteen-contrast family crosses four lookup-start parameterizations (hull blend, NURBS, B-spline and CST), two optimizers and two replay procedures. Its minimum Holm-adjusted $t$-test $p$ is 0.128 \citep{holm1979}. NURBS denotes non-uniform rational B-splines, CST denotes class--shape transformation and L-BFGS-B denotes limited-memory Broyden--Fletcher--Goldfarb--Shanno with bounds. These exploratory results carry no prespecified familywise error control.}
\end{table}

%% file: tables/tab_conf_contrasts.tex
\begin{table}[!htb]\centering\scriptsize\captionsetup{font=footnotesize}\setlength{\tabcolsep}{3pt}
\caption{Prespecified contrasts K1--K9 on the 16 confirmation tasks under the restart replay, with task-bootstrap intervals, exact sign-flip \citep{good2005} and Holm-adjusted \citep{holm1979} $p$ values, tasks led and the prespecified reading.}\label{tab:confcontrasts}\hyperdef{main}{tab:confcontrasts}{}
\begin{tabular}{l>{\raggedright\arraybackslash}p{3.0cm}rcrrr>{\raggedright\arraybackslash}p{2.25cm}}
\toprule
 & Contrast & Mean & 95\% interval & \shortstack[r]{Sign-flip\\$p$} & \shortstack[r]{Holm\\$p$} & \shortstack[r]{Tasks\\led} & Reading \\
\midrule
K1 & Hull blend $-$ NURBS & $+$0.063 & $[-0.013,+0.144]$ & 0.15 & 0.60 & 9/16 & unresolved \\
 & \quad 90\% interval &  & $[-0.002,+0.131]$ &  &  &  &  \\
K2 & Hull blend $-$ lookup & $+$0.008 & $[-0.053,+0.075]$ & 0.83 & 1.0 & 8/16 & unresolved \\
K3 & NURBS $-$ lookup & $-$0.055 & $[-0.140,+0.032]$ & 0.24 & 0.72 & 5/16 & unresolved \\
K4 & B-spline $-$ lookup & $-$0.232 & $[-0.285,-0.181]$ & $3.1\times10^{-5}$ & $2.7\times10^{-4}$ & 0/16 & lookup above \\
K5 & CST $-$ lookup & $-$0.285 & $[-0.343,-0.232]$ & $3.1\times10^{-5}$ & $2.7\times10^{-4}$ & 0/16 & lookup above \\
K6 & B\'ezier $-$ lookup & $-$0.448 & $[-0.561,-0.354]$ & $3.1\times10^{-5}$ & $2.7\times10^{-4}$ & 0/16 & lookup above \\
K7 & PCA modes $-$ lookup & $-$0.361 & $[-0.503,-0.216]$ & $4.3\times10^{-4}$ & 0.0021 & 2/16 & lookup above \\
K8 & Autoencoder $-$ lookup & $-$1.158 & $[-1.330,-0.986]$ & $3.1\times10^{-5}$ & $2.7\times10^{-4}$ & 0/16 & lookup above \\
K9 & Hull blend $-$ linear modes with check & $+$0.005 & $[-0.056,+0.064]$ & 0.89 & 1.0 & 9/16 & within margin \\
 & \quad 90\% interval &  & $[-0.046,+0.055]$ &  &  &  &  \\
\bottomrule
\end{tabular}
\tabnote{Restart replay is primary. Holm adjustment covers all nine contrasts at 0.05. The 90\% intervals assess the prespecified margin $\pm0.10$ for K1 and K9 only. K1 remains unresolved. K9 establishes equivalence of the grid-averaged score within the prespecified margin under the restart replay. CST denotes class--shape transformation, NURBS denotes non-uniform rational B-splines and PCA denotes principal component analysis.}
\end{table}

%% file: tables/tab_conf_entrants.tex
\begin{table}[!htb]\centering\footnotesize\setlength{\tabcolsep}{3pt}
\caption{Confirmation entrant outcomes under restart and protocol replay, including mean scores among converged replays.}\label{tab:confentrants}\hyperdef{main}{tab:confentrants}{}
\begin{tabular}{llrrrrrr}
\toprule
Entrant & Replay & Score & Failed & \shortstack[r]{Converged\\mean} & \shortstack[r]{Converged\\$n/N$} & \shortstack[r]{Valid\\rate} & \shortstack[r]{Surrogate\\score} \\
\midrule
Hull blend & Restart & 0.577 & 8/480 & 0.604 & 472/480 & 0.810 & 0.693 \\
 & Protocol & 0.518 & 28/480 & 0.612 & 452/480 & 0.777 & 0.693 \\
Linear modes + check & Restart & 0.573 & 20/480 & 0.641 & 460/480 & 0.858 & 0.721 \\
 & Protocol & 0.384 & 72/480 & 0.629 & 408/480 & 0.756 & 0.721 \\
Cleaned lookup & Restart & 0.569 & 0/80 & 0.569 & 80/80 & 0.975 & 0.589 \\
 & Protocol & 0.569 & 0/80 & 0.569 & 80/80 & 0.975 & 0.589 \\
NURBS & Restart & 0.514 & 20/480 & 0.580 & 460/480 & 0.806 & 0.694 \\
 & Protocol & 0.342 & 77/480 & 0.599 & 403/480 & 0.710 & 0.694 \\
B-spline & Restart & 0.337 & 51/480 & 0.496 & 429/480 & 0.742 & 0.891 \\
 & Protocol & 0.192 & 108/480 & 0.538 & 372/480 & 0.650 & 0.891 \\
CST & Restart & 0.284 & 82/480 & 0.548 & 398/480 & 0.713 & 0.546 \\
 & Protocol & 0.130 & 133/480 & 0.563 & 347/480 & 0.615 & 0.546 \\
PCA modes & Restart & 0.208 & 120/480 & 0.611 & 360/480 & 0.669 & 0.725 \\
 & Protocol & 0.067 & 161/480 & 0.606 & 319/480 & 0.592 & 0.725 \\
B\'ezier & Restart & 0.121 & 106/480 & 0.438 & 374/480 & 0.654 & 0.362 \\
 & Protocol & $-$0.017 & 165/480 & 0.498 & 315/480 & 0.556 & 0.362 \\
Autoencoder & Restart & $-$0.589 & 289/480 & 0.034 & 191/480 & 0.356 & 0.707 \\
 & Protocol & $-$0.627 & 317/480 & 0.098 & 163/480 & 0.300 & 0.707 \\
\bottomrule
\end{tabular}
\tabnote{Restart replay is primary. Failed replays retain the floor. Converged means average floored scores over different subsets of designs and provide no paired comparison. Valid rate counts usable and feasible replays. Rows follow the restart mean score. CST denotes class--shape transformation, NURBS denotes non-uniform rational B-splines and PCA denotes principal component analysis.}
\end{table}

%% file: supp_body.tex
\section{Reading the benchmark tables}
\label{sec:readingtables}

\begin{figure}[tbp]
\centering
\includegraphics[width=\linewidth]{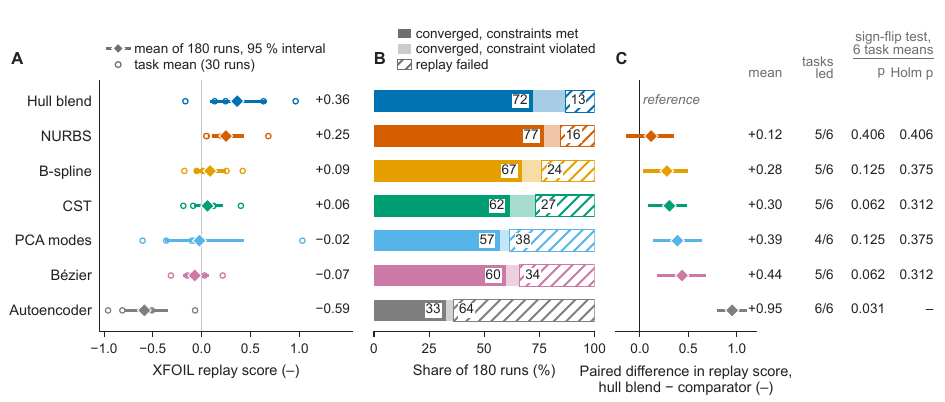}
\caption{Comparison after 700 candidate evaluations. Each parameterization has 180 matched runs from six test tasks, three nominal dimensions, two optimizers and five seeds. In (A), diamonds are means, bars are 95\% task-cluster bootstrap intervals (10,000 draws), and open circles are the six task means. Panel (B) shows feasible replays, converged replays with a constraint violation, and failed replays. The failed category includes unusable or skipped replays, which score $-1$. Panel (C) shows paired differences with task-bootstrap intervals and task-level sign-flip $p$ values, Holm-adjusted across the five controls. The autoencoder is a separate comparison. Tests over matched cells appear in Section~\ref{sec:conditionalfigures}. The hull-blend build is deterministic. Its five seeds vary the search only.}
\label{fig:main}
\end{figure}

\begingroup\small
Tables~\ref{tab:paired}, \ref{tab:detail2}, \ref{tab:detail3} give the primary exploratory scores, replay outcomes and paired contrasts.

The exploratory full grid comprises six test tasks, nominal dimensions $d=8,12,18$, covariance matrix adaptation evolution strategy (CMA-ES) and bounded limited-memory quasi-Newton search (L-BFGS-B), and five seeds. Each run with CMA-ES or L-BFGS-B uses 700 candidate evaluations. XFOIL replays eligible returned designs. Runs without one count as failed replays. Protocol replay uses an upward operating-point ramp with a half-step retry. Restart replay adds fresh sessions from neighbouring operating points when the protocol replay fails. The separate confirmation set uses restart as primary (Section~\ref{sec:confsupp}). Each of the seven parameterizations has 180 runs. CST denotes class--shape transformation, NURBS denotes non-uniform rational B-spline and PCA denotes principal component analysis. The hull blend is a convex mixture of training-airfoil thickness and camber fields. A tilted field uses entropy-regularized exponential weights, as defined in Section~\ref{sec:decoderdetails}. The flow solver is XFOIL\ifdefined\citep\ \citep{drela1989}\else\ (\href{https://doi.org/10.1007/978-3-642-84010-4_1}{Drela, 1989})\fi, and the search surrogate is NeuralFoil\ifdefined\citep\ \citep{sharpe2025}\else\ (\href{https://doi.org/10.48550/arXiv.2503.16323}{Sharpe and Hansman, 2025})\fi. The Reynolds number is $Re$. The lift-to-drag ratio is $L/D=C_L/C_D$, where $C_L$ and $C_D$ are the lift and drag coefficients. The angle of attack is $\alpha$.

The replay score is the XFOIL objective gain relative to NACA 2412 minus five times the fractional constraint violations, floored at $-1$. Failed replays enter at $-1$. Valid rate is the fraction with a usable and feasible XFOIL solution. Replay failure rate is the fraction without a usable replay, including invalid designs. Replay score among converged replays is the mean of the floored scores over usable solutions. Surrogate score is the mean floored NeuralFoil score of the returned designs. Fidelity gap is the mean absolute difference between the surrogate and XFOIL scores before flooring, over usable replays. Fit root-mean-square error (RMSE) is an ordinate error expressed relative to the chord length $c$.

Task intervals use a percentile bootstrap with 10,000 draws of the six tasks, preserving all cells in each drawn task. Where cell intervals appear, their bootstrap resamples individual matched cells. Primary score comparisons use exact sign-flip tests of task means. The two-sided Wilcoxon signed-rank tests treat matched cells within a task as independent. Paired failure counts use exact McNemar tests for binary outcomes. Reported $p$ values are unadjusted unless Holm correction is specified. The statistical methods are cited in Sections~\mainref{sec:uncertainty}{3.5} and \mainref{sec:confirmation}{3.6} of the main text.

Figure~\ref{fig:main} shows the exploratory comparison.

\par\endgroup

\begin{table}[htbp]
\centering
\scriptsize\captionsetup{font=scriptsize}\setlength{\tabcolsep}{4pt}%
\caption{Paired comparison of the hull blend with each control and the autoencoder under protocol and restart replay.}\label{tab:paired}
\sbox{\sitabbox}{\begin{tabular}{llrrrr}
\toprule
Comparator & Replay & Mean difference & 95\% task interval & Task $p$ & Holm $p$ \\
\midrule
NURBS & Protocol & $+0.116$ & $[-0.139,+0.349]$ & $0.406$ & $0.406$ \\
 & Restart & $+0.054$ & $[-0.084,+0.200]$ & $0.5625$ & $0.5625$ \\
B-spline & Protocol & $+0.278$ & $[+0.034,+0.495]$ & $0.125$ & $0.375$ \\
 & Restart & $+0.255$ & $[+0.104,+0.406]$ & $0.0625$ & $0.156$ \\
CST & Protocol & $+0.305$ & $[+0.080,+0.489]$ & $0.0625$ & $0.3125$ \\
 & Restart & $+0.349$ & $[+0.198,+0.487]$ & $0.031$ & $0.156$ \\
PCA modes & Protocol & $+0.387$ & $[+0.131,+0.639]$ & $0.125$ & $0.375$ \\
 & Restart & $+0.476$ & $[+0.239,+0.709]$ & $0.031$ & $0.156$ \\
B\'ezier & Protocol & $+0.435$ & $[+0.173,+0.678]$ & $0.0625$ & $0.3125$ \\
 & Restart & $+0.428$ & $[+0.278,+0.578]$ & $0.031$ & $0.156$ \\
Autoencoder & Protocol & $+0.952$ & $[+0.793,+1.109]$ & $0.031$ & -- \\
 & Restart & $+1.055$ & $[+0.939,+1.167]$ & $0.031$ & -- \\
\bottomrule
\end{tabular}}%
\usebox{\sitabbox}
\sinote[\scriptsize]{Differences are hull blend minus comparator. The 95\% intervals resample tasks. Task-level $p$ values use the exact sign-flip test on six task means. Holm adjustment covers the five conventional comparisons. The autoencoder is separate. Each first row uses the protocol replay; the following row uses restart on the same returned designs. The smallest two-sided task $p$ is 0.03125 and the smallest Holm-adjusted value is 0.15625, so the $p$ values are descriptive. Section~\ref{sec:addedcontrols} gives the $t$ intervals. Tests over matched cells appear in Section~\ref{sec:conditionalfigures}.}
\end{table}

\begin{sidewaystable}
\input{si_tables/full_grid_metrics_for_the_seven_parameterisations}
\par\vspace{18pt}
\input{si_tables/conditional_cell_level_comparisons_of_the_hull_blend_with_each_comparator}
\end{sidewaystable}

\section{Development screen and decoder checks}
\label{sec:developmentscreen}

Tables~\ref{tab:detail4}, \ref{tab:detail5}, \ref{tab:detail6} give the development screen, paired comparisons and decoder build checks.

The hull blend with separate thickness and camber weights was specified before the screen. The two development tasks use the three dimensions, both classical optimizers and one seed. These tasks were excluded from the six-task benchmark. For the hull-blend build checks, a request is counted as saturated when any decoded score differs from its requested score by more than 0.05 training standard deviations. This criterion measures mismatch and is used as a proxy for requests beyond the hull.

\input{si_tables/development_screen_metrics_on_12_cells_per_row}
\input{si_tables/matched_differences_between_the_hull_blend_and_conventional_controls_on_the_development_tasks}
\input{si_tables/hull_blend_build_decoding_and_geometry_checks}

\section{Full-grid breakdowns}
\label{sec:fullgrid}

Tables~\ref{tab:detail7} and~\ref{tab:detail8} break down the exploratory metrics by task, dimension and optimizer. Table~\ref{tab:detail9} summarizes their spread across five seeds. Tables~\ref{tab:detail10}, \ref{tab:detail11}, \ref{tab:detail12}, \ref{tab:detail13} and~\ref{tab:detail14} give further breakdowns and paired differences.

\begingroup
\renewcommand{\arraystretch}{0.91}
\input{si_tables/six_run_metrics_by_dimension_test_task_and_optimiser_for_the_hull_blend_nurbs_b_spline_and_cst}
\endgroup
\input{si_tables/six_run_metrics_by_dimension_test_task_and_optimiser_for_pca_modes_b_ezier_and_the_autoencoder}
\input{si_tables/six_run_metrics_by_seed_each_seed_spans_six_tasks_three_dimensions_and_two_optimisers}

\input{si_tables/per_task_replay_scores_and_replay_outcomes}
\input{si_tables/mean_replay_score_and_replay_failure_rate_by_dimension_and_optimiser}
\input{si_tables/paired_score_differences_by_optimiser_and_by_dimension}
\input{si_tables/paired_score_differences_by_dimension_and_optimiser}
\input{si_tables/nurbs_minus_b_spline_at_equal_nominal_dimension}

\section{Fidelity, intermediate incumbents and fit}
\label{sec:fidelityfit}

Tables~\ref{tab:detail15}, \ref{tab:detail16}, \ref{tab:fitdiagnostics}, \ref{tab:detail17} give surrogate fidelity, surrogate scores of intermediate incumbents (the best candidates at earlier evaluation counts), fit errors and returned-design diagnostics.

\input{si_tables/disagreement_between_surrogate_and_xfoil_scores_on_usable_replays}
\input{si_tables/incumbent_surrogate_score_at_each_recorded_evaluation_count}
\input{si_tables/best_found_fit_errors_for_primary_parameterisations_and_decoder_variants}
\input{si_tables/geometry_and_fidelity_diagnostics_on_returned_designs}

\section{Decoder ablations}
\label{sec:ablations}

Tables~\ref{tab:detail18}, \ref{tab:detail19}, \ref{tab:detail20}, \ref{tab:detail21}, \ref{tab:detail22} give the decoder variants, their contrasts and returned geometry. The primary hull blend used development screening, training-based regularization selection and input thickness clipping. Eight variants provide diagnostic comparisons on the test tasks. Each plain control has one primary configuration.

\input{si_tables/full_grid_metrics_for_the_preselected_decoder_and_its_eight_variants}
\input{si_tables/paired_contrasts_for_the_factorial_ablation_envelope_clamp_joint_hull_and_regularisation_sensitivity}
\input{si_tables/fractions_of_the_full_blend_s_change_from_linear_modes_recovered_by_each_variant}
\input{si_tables/half_thickness_diagnostics_for_returned_designs}

\input{si_tables/each_decoder_variant_paired_with_each_plain_control}

\subsection*{Decoder outcome diagnostics}

\begin{figure}[tbp]
\centering
\includegraphics[width=\linewidth]{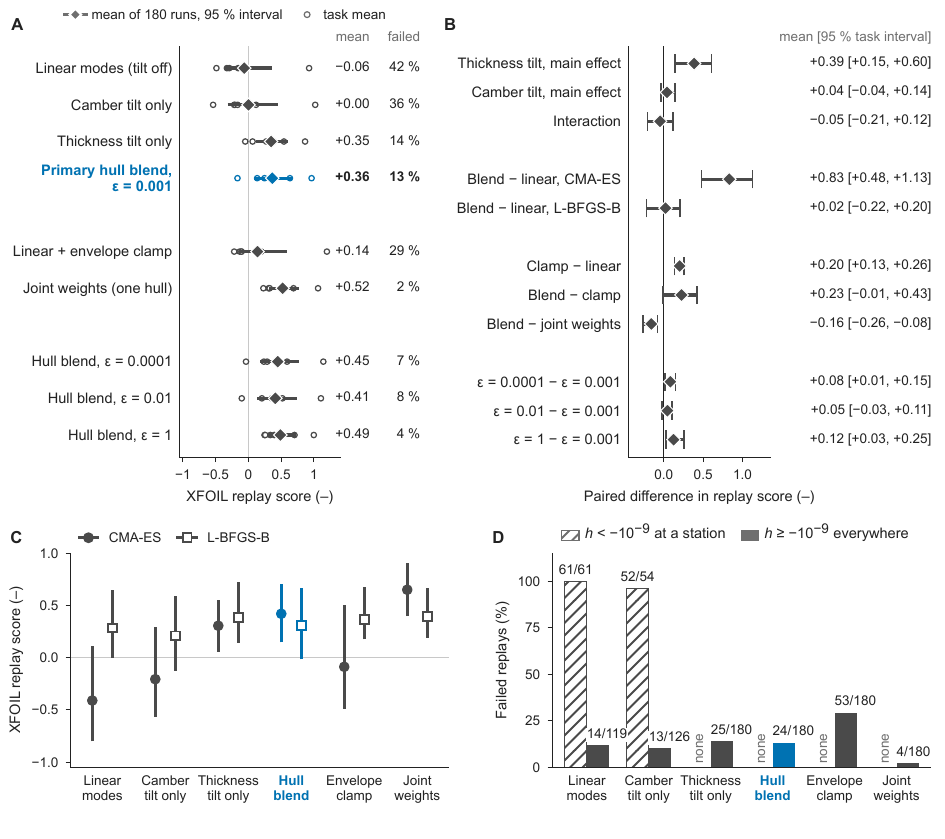}
\caption{Exploratory decoder variants under protocol replay on 180 cells from six test tasks. (A) Scores and failed replays. (B) Paired differences with 95\% task-bootstrap intervals. (C) Means by optimizer. (D) Failure shares grouped by negative half-thickness, with $h=(y_u-y_l)/2$ in chord units. Intervals use 10,000 task resamples. Thickness and camber tilts use entropy-regularized weights. The other field settings use linear modes. Joint weights and alternative settings of the entropy-regularization weight $\varepsilon$ are diagnostic comparisons.}
\label{fig:ablation}
\end{figure}

Replacing the linear half-thickness field with the tilted field increased the mean replay score from $-0.062$ to 0.347 and reduced failed replays (Section~\ref{sec:training-thickness}). The full blend reached 0.365 with 24 failures. Thickness tilt alone thus recovered 96\% of the full gain in mean score and 98\% of the reduction in failures (Figure~\ref{fig:ablation}). With restart these shares are 92\% (95\% task interval $[71,112]$\%) and 93\% ($[78,106]$\%), compared with protocol intervals of $[75,125]$\% and $[80,121]$\%. The thickness contribution persists under both procedures. Averaged across both camber settings, the thickness main effect was 0.386 (95\% task interval $[0.145,0.605]$). The estimated camber effect was 0.041 (95\% task interval $[-0.038,0.141]$) and the interaction was $-0.047$ ($[-0.207,0.118]$). These intervals leave room for a camber effect.

The full blend gained 0.832 over the linear variant under CMA-ES, compared with 0.021 under L-BFGS-B. The blend scored 0.060 lower on average across the 92 pairs where both replays converged. Negative half-thickness accompanied many failures in the linear variant. At the tail stations before the trailing-edge point ($0.98\leq x<1$), all 60 returned designs with half-thickness below $-10^{-9}$ failed. Counting all 81 stations, 61 designs crossed that threshold, all of which failed, compared with 14 failures among the other 119. No linear-variant design had non-positive half-thickness at the inner stations checked by the protocol. These counts associate endpoint geometry with replay failure on returned designs. They do not isolate the cause of an individual XFOIL failure.

Linear modes with the post hoc full-chord positivity check scored 0.305. The hull blend minus this control was $+0.059$ ($[-0.121,0.197]$). The reduction in failed replays approached that for thickness tilt alone (Section~\ref{sec:training-thickness}). Under restart, the check reduces failures from 63 to six; the hull blend minus PCA modes with the check is $+0.214$ $[0.146,0.282]$. In this database, extending the positivity check beyond the protocol stations reduced failed replays for linear modes. The hull blend guarantees non-negative thickness by construction. The contributions of hull membership and entropy weighting are unresolved, and the separate thickness and camber basis is a second candidate ingredient. Under protocol replay, PCA modes with the check scored 0.151 with 41 failed replays. The hull blend minus this control was $+0.213$ ($[0.092,0.347]$). Without the check, PCA modes built on clipped data scored $-0.131$ with 78 failed replays. Section~\ref{sec:training-thickness} gives the counts and locations of negative half-thickness in the training shapes.

Clipping the linear fields to the training envelope raised the score to 0.139, recovering 47\% of the full blend's gain over linear modes. The blend-minus-clamp difference was 0.225 with a task interval of $[-0.006,0.425]$. The joint-weight variant achieved 0.523 with four failures, exceeding the primary hull blend by 0.158 (95\% task interval $[0.080,0.263]$). Its $t$ interval was $[0.025,0.291]$. The joint variant remained a diagnostic comparison, including on the four added tasks. Each of the three alternative regularization settings also scored above the primary setting, by 0.047 to 0.124. The highest of these means was 0.489 at $\varepsilon=1$. Under the protocol replay, the task intervals for each setting minus NURBS included zero except at $\varepsilon=1$, where the difference was 0.240 with $[0.097,0.425]$. Its protocol $t$ interval was $[0.002,0.478]$. With restart, the interval for $\varepsilon=1$ included zero, with a difference of 0.081 and $[-0.021,0.227]$. Reconstruction-based selection had chosen the weakest of the four settings by observed replay score.

\section{Language-model comparison at 200 candidate evaluations}
\label{sec:llmsi}\hyperdef{supp}{sec:llmsi}{}

Tables~\ref{tab:detail23}, \ref{tab:detail24}, \ref{tab:llmcalls} give the language-model and classical outcomes, individual runs and language-model settings.

This arm uses the two single-angle lift-to-drag test tasks, $d=12$, two seeds and three parameterizations (CST, NURBS and the hull blend). Each run starts with 20 candidate evaluations, one at the reference fit and 19 from Gaussian perturbations. Claude Opus 5.5 or GPT-6.1-Sol then proposes batches of normalized design vectors. The models were accessed through their vendors' command-line clients, Claude Code and OpenAI Codex, respectively. The prompt gives the task, constraint and score definitions, the parameterization and the 12 best evaluated designs with their scores and feasibility. For comparison, both classical optimizers are run with a 200-candidate budget and their incumbents are replayed in XFOIL. Each optimizer has 12 runs, with four runs per parameterization across two tasks and two seeds, so a single replay can affect the mean. The classical comparison also gives the surrogate scores of the best candidates after 50, 100 and 200 evaluations.

The two tasks maximize $L/D$ at $\alpha=2^\circ$ ($Re=6\times10^6$) and $\alpha=6^\circ$ ($Re=5\times10^5$). All four optimizers use $d=12$, the same two seeds and the same three representations.

Each run evaluated the proposals of nine queries of 20 candidates (108 queries per model). Every query returned the requested design vectors, so no fallback perturbation was needed.

\begin{figure}[H]
\centering
\includegraphics[width=0.7\linewidth]{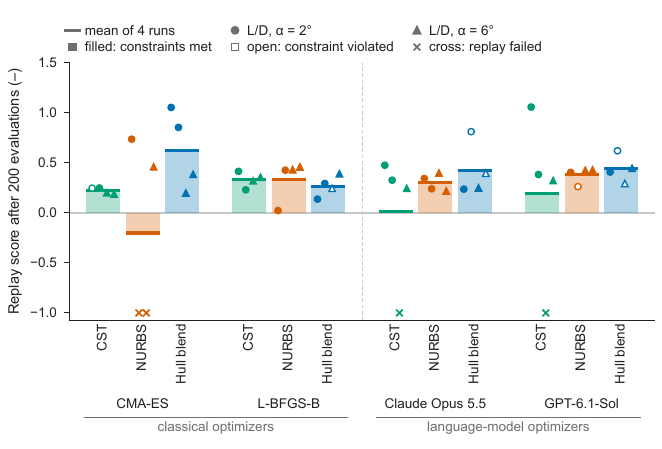}
\caption{Replay scores after 200 candidate evaluations for CST, NURBS and the hull blend. Each bar averages four runs at $d=12$ on the two single-angle lift-to-drag tasks and two seeds. Circles and triangles identify the tasks. Filled markers indicate feasible converged replays, open markers converged constraint violations, and crosses at $-1$ failed replays. Classical bars use the incumbents after 200 candidate evaluations, replayed in XFOIL. Each language-model run uses nine batches of 20 proposals after 20 initial candidate evaluations.}
\label{fig:llm}
\end{figure}

Figure~\ref{fig:llm} shows the replay outcomes of these runs.

\begingroup
\renewcommand{\arraystretch}{0.9}
\input{si_tables/all_metrics_in_the_200_evaluation_comparison}
\input{si_tables/replay_scores_for_the_individual_200_evaluation_runs}
\input{si_tables/language_model_call_accounting_and_reconciliation}

\endgroup

\input{si_sections/all_pairs}

\input{si_sections/lookup_replay_sensitivity}

\input{si_sections/sensitivity_controls}

\input{si_sections/lookup_start_contrasts}
\input{si_sections/exploratory_controls}

\input{si_sections/budget_failure_handling}

\input{si_sections/shape_constraints}

\input{si_sections/confirmation}
\input{si_sections/decoder_details}

\input{si_sections/surrogate_confidence}

%% file: si_tables/hull_blend_build_decoding_and_geometry_checks.tex
\begin{table}[htbp]
\centering
\footnotesize\setlength{\tabcolsep}{3pt}%
\caption{Hull-blend build, decoding and geometry checks.}\label{tab:detail6}
\sbox{\sitabbox}{\begin{tabular}{rcrrrrrrrr}
\toprule
\sihead{$d$} & \sihead{Modes\\(thick. +\\camber)} & \sihead{$\varepsilon$\\(thick. /\\camber)} & \sihead{Build\\(s)} & \sihead{Decode\\(ms)} & \sihead{Box\\requests\\saturated} & \sihead{Gaussian\\requests\\saturated} & \sihead{Smallest\\inner\\half-thickness\\($10^{-3}c$)} & \sihead{Box\\samples with\\crossing\\surfaces} & \sihead{Fit RMSE\\of NACA\\2412\\($10^{-3}c$)} \\
\midrule
8 & 4 + 4 & 0.001 / 0.001 & $1.9$ & $3.9$ & $0.996$ & $0.182$ & $0.46$ & $0.00$ & $0.30$ \\
12 & 6 + 6 & 0.001 / 0.001 & $2.4$ & $5.2$ & $1.000$ & $0.432$ & $0.62$ & $0.00$ & $0.18$ \\
18 & 9 + 9 & 0.001 / 0.001 & $2.9$ & $6.6$ & $1.000$ & $0.780$ & $0.54$ & $0.00$ & $0.08$ \\
\bottomrule
\end{tabular}}%
\usebox{\sitabbox}
\sinote[\footnotesize]{The table uses the mismatch proxy for the box and Gaussian requests. Gaussian requests use independent standard normal coordinates clipped to the search box before decoding. The smallest inner half-thickness is measured over the sampled box requests at $0.02<x<0.98$.}
\end{table}

%% file: si_tables/half_thickness_diagnostics_for_returned_designs.tex
\begin{table}[htbp]
\centering
\footnotesize\setlength{\tabcolsep}{3pt}%
\caption{Half-thickness diagnostics for returned designs.}\label{tab:detail21}
\sbox{\sitabbox}{\begin{tabular}{lrrrrr}
\toprule
Variant & Failed & Inner stations, & Tail stations, & Tail stations, & Any station, \\
 & replays & $h\le0$ & $h<-10^{-9}$ & $h\le0$ & $h<-10^{-9}$ \\
\midrule
Linear modes (tilt off) & 75 & 0 & 60 (60) & 60 (60) & 61 (61) \\
Camber tilt only & 65 & 0 & 51 (51) & 51 (51) & 54 (52) \\
Thickness tilt only & 25 & 0 & 0 & 1 (0) & 0 \\
Hull blend, $\varepsilon=10^{-3}$ & 24 & 0 & 0 & 1 (0) & 0 \\
Linear modes + envelope clamp & 53 & 0 & 0 & 56 (41) & 0 \\
Joint weights (one hull) & 4 & 0 & 0 & 0 & 0 \\
Hull blend, $\varepsilon=10^{-4}$ & 12 & 0 & 0 & 1 (0) & 0 \\
Hull blend, $\varepsilon=10^{-2}$ & 15 & 0 & 0 & 0 & 0 \\
Hull blend, $\varepsilon=1$ & 8 & 0 & 0 & 0 & 0 \\
\bottomrule
\end{tabular}}%
\usebox{\sitabbox}
\sinote[\footnotesize]{Here $h$ is half-thickness in chord units. Counts in parentheses are failed replays among the designs satisfying the column condition. Inner stations satisfy $0.02<x<0.98$. Tail stations satisfy $0.98\leq x<1$. The last column also checks stations at the leading edge.}
\end{table}

%% file: si_tables/language_model_call_accounting_and_reconciliation.tex
\begin{table}[htbp]
\centering
\small\setlength{\tabcolsep}{3pt}%
\caption{Settings of the language-model optimizers.}\label{tab:llmcalls}\hyperdef{supp}{tab:llmcalls}{}
\sbox{\sitabbox}{\begin{tabular}{lrr}
\toprule
 & Claude Opus 5.5 & GPT-6.1-Sol \\
\midrule
Effort & High & High \\
Queries contributing evaluated proposals per run & 9 & 9 \\
Proposals per query & 20 & 20 \\
Candidate budget per run & 200 & 200 \\
\bottomrule
\end{tabular}}%
\usebox{\sitabbox}
\end{table}

%% file: si_sections/all_pairs.tex
\section{All-pairs task-level comparisons}
\label{sec:allpairs}

Table~\ref{tab:detail29} gives all exploratory pairwise task contrasts.

All pairwise contrasts use the same six task means, averaging dimensions, optimizers and seeds within each task. The intervals use the paired task bootstrap. The exact sign-flip tests enumerate all sign assignments to these means. The exploratory hull-blend comparisons apply Holm correction across the five controls. The confirmation set uses its separate nine-contrast family. Figure~\mainref{fig:allpairs}{3} of the main text is exploratory, with unadjusted task-level tests in the accompanying table. Six tasks supply 462 distinct unordered bootstrap samples, with unequal probabilities under sampling with replacement. The 10,000 draws retain all cells in each sampled task. Small-sample $t$ intervals use five degrees of freedom. Their widths can exceed those of the percentile intervals. Section~\ref{sec:addedcontrols} also reports differences detectable with 80\% power. Averaging by seed still leaves several observations per task. Subgroups, ablations and ranks are descriptive.

\input{si_tables/all_pairs_replay_score_contrasts_on_six_task_means_exact_sign_flip_tests_are_unadjusted_across_this_exploratory_set_failed_repla}

\section{Replay settings and failure outcomes}
\label{sec:replaysettings}

\begin{figure}[tbp]
\centering
\includegraphics[width=\linewidth]{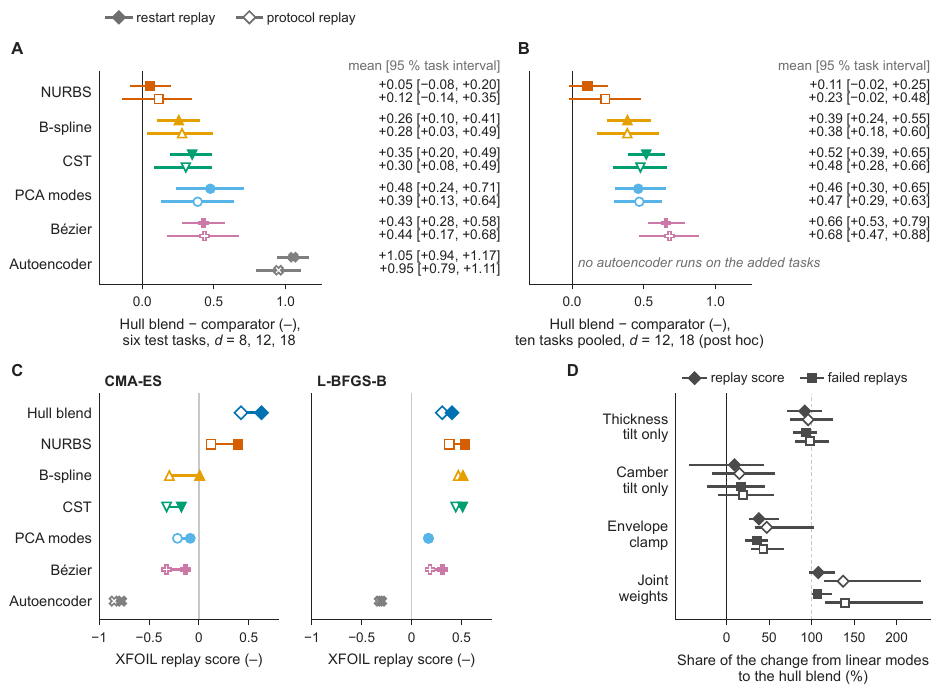}
\caption{Headline contrasts under restart replay (filled markers) and protocol replay (open markers) on the same returned designs. (A) Hull blend minus each comparator on the six test tasks, with 95\% paired task-bootstrap intervals. (B) Post hoc pooling of the six test and four added tasks at $d=12,18$, with no autoencoder. (C) Mean scores by optimizer; the hull blend remains first under CMA-ES and fourth under L-BFGS-B. (D) Shares of the full-minus-linear change in score and failed replays recovered by each variant, with task-bootstrap intervals. Restart uses returned designs and adds no search evaluations.}
\label{fig:restart}
\end{figure}

Tables~\ref{tab:detail30}, \ref{tab:detail31}, \ref{tab:detail32} and Figure~\ref{fig:restart} give the replay procedures, session outcomes and score sensitivity.

\begin{figure}[tbp]
\centering
\includegraphics[width=\linewidth]{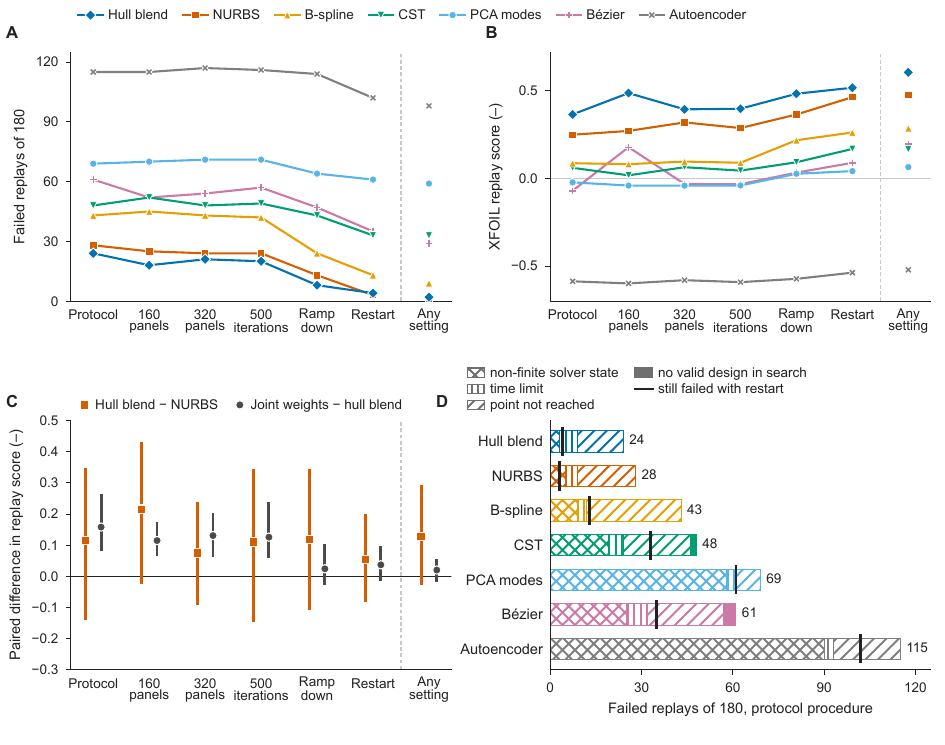}
\caption{Sensitivity to the XFOIL replay procedure. Panels (A) and (B) show failed-replay counts and mean replay scores for the returned designs. Panel (C) shows the hull-blend minus NURBS and joint-weight minus hull-blend contrasts with paired task-bootstrap intervals. Panel (D) separates failures by session outcome, with black ticks marking failures remaining after restart. Cross hatching denotes a non-finite solver state, vertical hatching a time limit, diagonal hatching a point not reached, and solid fill no valid design in search. The alternatives change one protocol setting except that the 500-iteration alternative also raises the session limit from 45 to 110 s. Scores are normalized against NACA 2412 under that setting. The derived ``Any setting'' row retains the protocol result if usable, otherwise the first usable alternative. Search is unchanged.}
\label{fig:settings}
\end{figure}

Figure~\ref{fig:settings} shows sensitivity to the replay procedure.

The replay study uses every returned design for the seven primary parameterizations and eight ablation variants. It changes no search trajectory. The protocol procedure uses 240 panels, 200 iterations and an upward ramp from zero angle or $C_L=0.2$, with one half-step retry. Alternatives use 160 panels, 320 panels, 500 iterations, a downward ramp, or a neighbouring-point restart. The 500-iteration setting also increases the session time limit from 45 to 110 seconds. Thus it changes both iteration allowance and wall-clock allowance.

The downward ramp begins three degrees above the largest requested angle, or 0.3 above the requested lift coefficient. The restart first uses the protocol procedure. A missing operating point then receives a fresh session approached from two points below it, with offsets $-0.5^\circ,-0.25^\circ$ or $-0.05,-0.025$ in lift coefficient. If needed, a fresh session approaches from the corresponding points above. The derived ``Any setting'' result retains the protocol replay when usable, otherwise the first usable alternative in the order 160 panels, 320 panels, 500 iterations, downward ramp and restart. Each setting uses its own NACA 2412 objective reference. Protocol replay is deterministic under these settings.

The session classifications distinguish a non-finite solver state, the time limit, termination without the requested point, and absence of a valid design in search. The alternative replay stops a session once XFOIL's output contains at least 20,000 occurrences of \texttt{NaN}. Early stopping and waiting for the time limit gave the same usable or failed replay classification for all 70 designs in a check covering 119 sessions. A failed replay leaves the design without a usable aerodynamic score.

For the separate polar sweeps in Figure~\mainref{fig:shapescp}{6}, XFOIL stepped from $0^\circ$ up to $12^\circ$ and down to $-2^\circ$ in $1^\circ$ increments, with a half-step pass for missing points. On the drag task, the hull-blend polar omits $-1^\circ,6^\circ,7^\circ,8^\circ$ and the B-spline polar omits $-1^\circ$ because those points did not converge. The sweeps used the protocol replay settings, including a 200-iteration limit per point.

\input{si_tables/ranking_of_the_seven_primary_entrants_under_each_replay_setting}
\input{si_tables/all_replay_settings_and_all_main_and_ablation_entrants_180_designs_per_row_score_and_converged_score_are_floored_xfoil_outcomes}
\input{si_tables/replay_procedure_contrasts_cell_level_wilcoxon_tests_are_conditional_and_unadjusted_task_intervals_preserve_pairing}

\section{Additional parameterizations at a single dimension}
\label{sec:additionalentrants}

Tables~\ref{tab:detail33}, \ref{tab:detail34}, \ref{tab:detail35}, \ref{tab:detail36}, \ref{tab:detail37} give the additional entrants, their paired contrasts and autoencoder reconstruction.

The supplementary comparison adds two geometric representations and a published generative architecture at the common dimension $d=12$. It uses the six test tasks, both classical optimizers, five seeds and the 700-candidate budget. The 12-variable variant of PARSEC\ifdefined\citep\ \citep{sobieczky1999}\else\ (\href{https://doi.org/10.1007/978-3-322-89952-1_4}{Sobieczky, 1999})\fi\ replaces the original common leading-edge radius with a separate radius for each surface. It also uses crest positions, ordinates and curvatures on the two surfaces, plus trailing-edge ordinate, thickness, direction and wedge angle. The benchmark variant's box follows the training-fit range rule, with each radius floored at $10^{-6}$ and crest positions restricted to $[0.02,0.98]$. Hicks--Henne uses NACA 2412 plus six bumps per surface, $\sin^3(\pi x^{m_i})$, with peaks at $x_i=(1-\cos(i\pi/7))/2$, $i=1,\ldots,6$. Its bounds use the training least-squares fits.

The B\'ezier-GAN re-implementation follows the published architecture, losses and settings\ifdefined\citep\ \citep{chen2020}\else\ (\href{https://doi.org/10.2514/1.J059317}{Chen et al., 2020})\fi, available at \url{https://github.com/IDEALLab/bezier-gan}. No published weights or external airfoil data enter training. It uses degree-31 B\'ezier output, 192 coordinate points, noise dimension 10, batch size 32 and 10,000 Adam steps\ifdefined\citep\ \citep{kingma2015}\else\ (\href{https://arxiv.org/abs/1412.6980}{Kingma and Ba, 2015})\fi\ with learning rate $10^{-4}$ and first-moment coefficient 0.5. The design vector contains 12 latent coordinates and the noise is fixed at zero. This dimension exceeds the original authors' tested range of two to ten. The two bounds variants use the same trained models, either the published prior support $[0,1]^{12}$ or the shared rule on the training-airfoil means encoded by the Q network, the auxiliary network that estimates latent coordinates from airfoil shapes.

One of the five trainings collapsed. After that collapse and before any aerodynamic evaluation of the GAN entrants, we set a post hoc criterion for retraining with another seed if the mean summed discriminator loss over the last ten checkpoints, logged every 100 steps, fell below 0.05. The collapsed model met this criterion and was replaced. The comparison covers a re-implementation, one database and one latent dimension. The cited variational generators and Design-by-Morphing implementations were outside this evaluated set.

\input{si_tables/additional_entrants_at_d_12_alongside_the_stored_benchmark_rows_60_runs_per_entrant}
\FloatBarrier
\input{si_tables/additional_entrant_breakdowns_at_d_12_each_row_aggregates_over_the_other_factors}
\input{si_tables/conditional_cell_level_comparisons_for_the_added_entrants_60_matched_cells_all_tests_are_exploratory_and_unadjusted_part_1_of_2}

\subsection{Autoencoder reconstruction and training}

\begin{figure}[H]
\centering
\includegraphics[width=\linewidth]{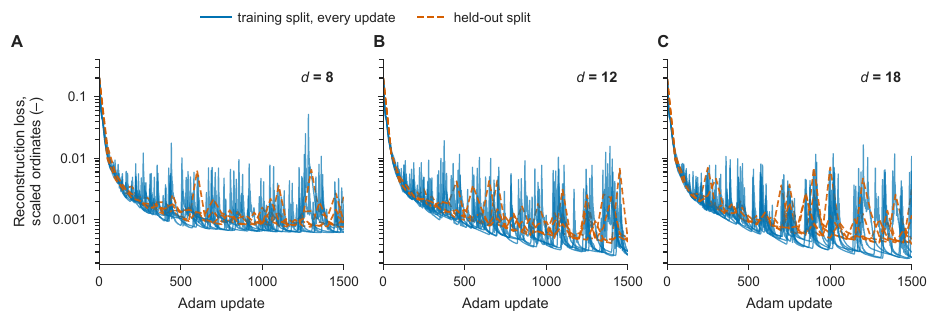}
\caption{Autoencoder reconstruction loss for every seed: (A) $d=8$, (B) $d=12$ and (C) $d=18$. Solid curves show training loss at each Adam update. Dashed curves show held-out loss every 50 updates. Colours and line styles identify the two series independently. Loss uses the scaled ordinates from training.}
\label{fig:aetrain}
\end{figure}

Autoencoder training is deterministic for a given seed and dimension. Figure~\ref{fig:aetrain} shows the training and held-out losses. Held-out losses are diagnostic and were excluded from optimization of weights or selection of the fixed training length. The reconstruction errors in the table use the encoder directly. The best-found fit-error table (Table~\ref{tab:fitdiagnostics}) uses bounded ordinate fitting and therefore measures a different operation. Training and held-out losses continued to fluctuate late in training. The curves leave loss convergence at the fixed update count uncertain.

\input{si_tables/mean_encode_decode_reconstruction_rmse_over_five_autoencoder_seeds_in_chord_units_these_are_reconstruction_errors_distinct_from}

\section{Four added tasks and decoder comparisons}
\label{sec:addedtasks}

Tables~\ref{tab:detail38}, \ref{tab:detail39}, \ref{tab:detail40} give the four added tasks, entrant outcomes and paired comparisons.

The four added tasks were fixed before any evaluation on them. They maximize $C_L/C_D$ at $3^\circ$, $Re=2\times10^6$, with minimum peak thickness 0.12 and a pitching-moment coefficient $C_M\geq-0.1$, minimize $C_D$ at $C_L=0.8$, $Re=2\times10^6$, with minimum peak thickness 0.12, maximize $C_L^{3/2}/C_D$ at $6^\circ$, $Re=4\times10^5$, with minimum peak thickness 0.10, and maximize mean $C_L/C_D$ over $1^\circ,4^\circ,7^\circ$, $Re=3\times10^6$, with minimum peak thickness 0.12 and $C_M\geq-0.12$. The local thickness rule remains the same. Each entrant uses $d=12,18$, both optimizers and five seeds, giving 80 runs. These comparisons retain the protocol replay procedure. Intervals resample four tasks, and tests over matched cells are exploratory.

\input{si_tables/four_added_tasks_d_12_18_both_optimisers_and_five_seeds_80_runs_per_entrant}
\FloatBarrier
\input{si_tables/breakdowns_on_the_four_added_tasks_each_row_aggregates_over_the_other_factors}
\input{si_tables/conditional_cell_level_comparisons_on_the_four_added_tasks_80_matched_cells_tests_are_exploratory_and_unadjusted_the_hull_blend}

\section{Implementation specifications}
\label{sec:implementation}

Tables~\ref{tab:detail26}, \ref{tab:detail41}, \ref{tab:detail42}, \ref{tab:detail43} give the design-variable bounds and safeguarded-control comparisons over matched cells.

\subsection{Coordinate layout and bounds}

The NACA 2412 reference uses the four-digit thickness polynomial with closed-trailing-edge coefficient $-0.1036$. We add and subtract half-thickness vertically about the camber line, then offset the upper and lower ordinates by $\pm0.001x$ in chord units, giving a trailing-edge thickness of 0.002 chord.

Tables~\ref{tab:detail41} and \ref{tab:detail42} give the numerical hull-blend bounds.

For CST, write $n=(d-2)/2$, $B_i^{n-1}(x)=\binom{n-1}{i}x^i(1-x)^{n-1-i}$, and let $a_{s,i}$ be the weights of surface $s\in\{u,l\}$. With shared leading-edge coefficient $a_{\rm LE}$ and trailing-edge thickness $\delta$, the decoder is
\begin{equation}
 y_s(x)=\sqrt{x}(1-x)\sum_{i=0}^{n-1}a_{s,i}B_i^{n-1}(x)
       +a_{\rm LE}x(1-x)^{n+1/2}+\sigma_s\delta x/2,
 \qquad \sigma_u=1,\quad\sigma_l=-1.
\end{equation}
For the B\'ezier control, each surface has $k=d/2$ free ordinates in control points $P_{s,i}=(x_i,y_{s,i})$, $i=0,\ldots,k+1$. Its parametric curve is
\begin{equation}
 P_s(t)=\sum_{i=0}^{k+1}\binom{k+1}{i}t^i(1-t)^{k+1-i}P_{s,i},\qquad 0\leq t\leq1.
\end{equation}
For the B-spline control, the same control-point layout uses the clamped cubic basis $N_{i,3}$ on the knot vector specified below:
\begin{equation}
 P_s(t)=\sum_{i=0}^{k+1}N_{i,3}(t)P_{s,i}.
\end{equation}
For NURBS, put $k_w=\lfloor k/3\rfloor$ and $k_y=k-k_w$. With $k_y+2$ control points, the curve is
\begin{equation}
 P_s(t)=\frac{\sum_{i=0}^{k_y+1}N_{i,3}(t)w_{s,i}P_{s,i}}
                   {\sum_{i=0}^{k_y+1}N_{i,3}(t)w_{s,i}},\qquad
 w_{s,i}=2^{\ell_{s,i}} \text{at variable-weight indices},
\end{equation}
with all other weights equal to one. The ordinates and log-weights together use $d$ variables. These spline curves are evaluated at the chord stations using the interpolation procedure below; $t$ is the curve parameter and $x$ the chord coordinate.
For PCA, let $\bar{Y}$ be the training mean of the concatenated ordinates $Y=(y_u,y_l)$ and $V_j$ its principal directions. The decoder is
\begin{equation}
 Y(z)=\bar{Y}+\sum_{j=1}^{d}z_jV_j.
\end{equation}

\begin{table}[htbp]
\centering
\caption{Design-variable blocks and bounds for every evaluated parameterization. All training ranges refer to the training split only.}\label{tab:detail26}
\sbox{\sitabbox}{\begin{tabular}{p{2.1cm}p{5.7cm}p{6.4cm}}
\toprule
Entrant & Variables & Interval \\
\midrule
CST & Upper and lower $(d-2)/2$ Bernstein weights, shared leading-edge term & Shared training-fit interval \\
 & Final trailing-edge thickness & Shared interval, lower endpoint clipped at zero \\
B\'ezier, B-spline & $k=d/2$ free ordinates on each surface & Shared training-fit interval \\
NURBS & $k-\lfloor k/3\rfloor$ ordinates per surface & Shared interval from the corresponding non-rational spline fits \\
 & $\lfloor k/3\rfloor$ log-base-two weights per surface & $[-1,1]$, giving weights $[0.5,2]$ \\
PCA & $d$ surface-mode coefficients & Shared training-fit interval \\
Autoencoder & $d$ latent coordinates, rebuilt per seed & Shared interval on encoded training airfoils \\
Hull blend and variants & $d_h+d_m=d$ requested whitened feature scores & Shared interval on thickness and camber training scores \\
PARSEC\newline variant & Twelve geometric parameters & Shared bounded-training-fit interval, radius floor $10^{-6}$ and crest positions restricted to $[0.02,0.98]$ \\
Hicks--Henne & Six amplitudes per surface & Shared training least-squares interval \\
B\'ezier-GAN & Twelve latent codes & Published prior $[0,1]^{12}$ \\
 & Same codes, shared-rule comparison & Shared interval on Q network training means, per seed \\
\bottomrule
\end{tabular}}%
\usebox{\sitabbox}
\end{table}

\input{si_tables/hull_blend_design_variable_bounds_from_the_deterministic_build_records_variables_are_ordered_thickness_modes_then_camber_modes_u}

For a spline surface with $k$ free ordinates, the $k+2$ control abscissae are $[0,(1-\cos(\pi j/k))/2\ (j=0,\ldots,k-1),1]$. The first two abscissae are zero. Endpoint ordinates are fixed at zero at the leading edge and $\pm0.001$ at the trailing edge. The cubic B-spline knot vector has fourfold endpoint knots and uniformly spaced interior knots. The curve is sampled at 801 uniform parameter values, then inverted by interpolation to the common cosine chord stations.

For NURBS, substitute $k_y=k-\lfloor k/3\rfloor$ in that control layout and put $k_w=\lfloor k/3\rfloor$. Number the leading endpoint zero. The variable-weight indices are the nearest integers (ties to even) to $1+\ell(k_y-1)/(k_w+1)$ for $\ell=1,\ldots,k_w$. At $d=8,12,18$ these are respectively $\{2\}$, $\{2,3\}$ and $\{2,4,5\}$ on each surface. Other weights equal one. The variable order is upper ordinates, upper log-weights, lower ordinates, lower log-weights.

\subsection{Optimizers and decoder solution}\label{sec:optimizer-solution}

CMA-ES uses the implementation's default population $\lfloor4+3\log d\rfloor$, giving 10, 11 and 12 candidates at the three dimensions. Bound handling uses the package's default bound transformation for the supplied unit-box bounds. The initial step size is 0.15. Search stops as soon as the evaluation count reaches the budget, even within a population. At a budget of 700 candidates the three population sizes allow at most 70, 63 and 58 complete generations, respectively. Surrogate scoring takes milliseconds. Finite differences cost $d+1$ candidate evaluations per gradient, so at $d=18$ the budget allows at most 36 complete finite-difference gradients. L-BFGS-B uses the finite-difference step and perturbations specified in Section~\mainref{sec:bounds}{3.2} of the main text. When an optimization call returns, it restarts around the best incumbent, perturbed with standard deviation 0.10 and clipped to the box. This repeats until the budget is used. The 200-iteration cap applies per restart.

The entropic dual uses log-sum-exp stabilization and damped Newton steps. The stopping condition is a maximum absolute dual-gradient component below $10^{-10}$, with at most 100 Newton steps per continuation stage. Intermediate stages use tolerance $10^{-6}$. Continuation starts at the largest $10^k\varepsilon$ strictly below 30 and divides by ten until the target value. At each stage after the first, the previous solution and its tenfold scaling are compared by dual objective. Backtracking tries up to 30 step halvings with Armijo coefficient $10^{-4}$, also accepting an objective indistinguishable to rounding if the gradient decreases. A stage can terminate when backtracking fails. For 2,000 box requests per dimension, the largest absolute dual-gradient component at termination was $9.99\times10^{-11}$, and every request met the $10^{-10}$ tolerance.

Every fifth training shape is used for internal regularization selection. Features and bounds are refitted on the remaining training shapes for that selection, and the full training set is used for the final decoder. The regularization grid is $\{0.001,0.003,0.01,0.03,0.1,0.3,1\}$. The primary hull blend uses $\varepsilon=10^{-3}$ for both blocks at every dimension. The target fit starts from clipped feature scores and uses bounded least squares on ordinates, with the analytic decoder Jacobian and at most 100 function evaluations.

\input{si_sections/software_runtime}

\subsection{Language-model optimizer prompt}\label{sec:llm-prompt}

Both models ran at high effort. Table~\ref{tab:llmcalls} gives the model names and query counts. Each call receives the following template, with task text, constraint text, decoder description and the best 12 observations substituted. The history is sorted first by feasibility and then by score. Twenty initial candidate evaluations consist of the NACA fit and 19 perturbations with unit-box standard deviation 0.08. Each model call proposes 20 designs. A perturbation near the incumbent, with standard deviation 0.05, supplies a replacement if a design vector is missing or cannot be evaluated.

\begin{lstlisting}[basicstyle=\ttfamily\scriptsize\linespread{0.90}\selectfont,aboveskip=3pt,belowskip=3pt,breaklines=true,columns=fullflexible,frame=single]
You are optimising an airfoil shape.
Task: {task}. Constraints: {constraints}.
Score (higher is better): relative gain of the objective over NACA 2412, minus 5 times the fractional
constraint violation; -10 means the shape was invalid (surfaces crossed or the analysis failed).

Design variables: {d} numbers, each normalised to [0, 1] (0 = lower bound, 1 = upper bound).
Parameterization: {describe}

Evaluations used: {n} of {budget}. Best designs so far (score, feasible, variables):
{history}

Propose {k} new designs that you expect to score higher. Explore, but keep shapes valid.
Answer with one JSON array of {k} arrays, each with exactly {d} numbers in [0, 1] with 3 decimals, and nothing else.
\end{lstlisting}

\paragraph{Example prompt and answer.} The example shows the prompt format and one GPT-6.1-Sol answer with normalized CST design vectors for the $2^\circ$, $Re=6\times10^6$ lift-to-drag task.

\begin{lstlisting}[basicstyle=\ttfamily\scriptsize\linespread{0.90}\selectfont,aboveskip=3pt,belowskip=3pt,breaklines=true,columns=fullflexible,frame=single]
You are optimising an airfoil shape.
Task: maximise CL/CD at alpha = 2 deg, Re = 6e6. Constraints: maximum thickness at least 0.12 chord; local thickness at least 25 % of a NACA 0012 section everywhere; upper surface above lower surface everywhere; pitching moment CM at least -0.08.
Score (higher is better): relative gain of the objective over NACA 2412, minus 5 times the fractional
constraint violation; -10 means the shape was invalid (surfaces crossed or the analysis failed).

Design variables: 12 numbers, each normalised to [0, 1] (0 = lower bound, 1 = upper bound).
Parameterization: Kulfan CST: z[0:5] upper Bernstein weights (leading edge to trailing edge), z[5:10] lower weights, z[10] leading-edge weight, z[11] trailing-edge thickness

Evaluations used: 20 of 200. Best designs so far (score, feasible, variables):
0.1445, feasible, [0.243, 0.392, 0.708, 0.409, 0.629, 0.702, 0.351, 0.754, 0.433, 0.596, 0.678, 0.122]
-0.0050, feasible, [0.346, 0.342, 0.662, 0.305, 0.689, 0.567, 0.374, 0.628, 0.468, 0.655, 0.658, 0.04]
-0.3931, feasible, [0.418, 0.35, 0.602, 0.232, 0.652, 0.584, 0.293, 0.612, 0.455, 0.698, 0.675, 0.068]
-0.7537, feasible, [0.432, 0.338, 0.639, 0.437, 0.586, 0.52, 0.336, 0.675, 0.415, 0.605, 0.529, 0.098]
-0.9730, feasible, [0.409, 0.41, 0.668, 0.191, 0.678, 0.505, 0.26, 0.649, 0.423, 0.572, 0.574, 0.061]
-0.3701, infeasible, [0.293, 0.332, 0.724, 0.425, 0.588, 0.688, 0.481, 0.691, 0.489, 0.629, 0.775, 0.196]
-0.4668, infeasible, [0.49, 0.447, 0.69, 0.209, 0.689, 0.619, 0.27, 0.66, 0.503, 0.71, 0.563, 0.0]
-1.0849, infeasible, [0.356, 0.331, 0.713, 0.314, 0.646, 0.596, 0.478, 0.704, 0.412, 0.553, 0.608, 0.043]
-1.3429, infeasible, [0.426, 0.293, 0.807, 0.2, 0.636, 0.642, 0.377, 0.789, 0.483, 0.604, 0.628, 0.0]
-1.5929, infeasible, [0.477, 0.415, 0.747, 0.309, 0.762, 0.596, 0.423, 0.616, 0.35, 0.737, 0.503, 0.02]
-1.9629, infeasible, [0.311, 0.248, 0.801, 0.266, 0.715, 0.546, 0.5, 0.734, 0.519, 0.478, 0.662, 0.094]
-2.0874, infeasible, [0.358, 0.295, 0.554, 0.193, 0.729, 0.646, 0.36, 0.542, 0.538, 0.552, 0.601, 0.089]

Propose 20 new designs that you expect to score higher. Explore, but keep shapes valid.
Answer with one JSON array of 20 arrays, each with exactly 12 numbers in [0, 1] with 3 decimals, and nothing else.
\end{lstlisting}

The evaluator checks for positive thickness and applies the local thickness floor at the 65 of 81 sampled stations with $0.02<x<0.98$, and a local thickness shortfall contributes to the penalty.

\begin{lstlisting}[basicstyle=\ttfamily\scriptsize\linespread{0.90}\selectfont,aboveskip=3pt,belowskip=3pt,breaklines=true,columns=fullflexible,frame=single]
[
  [0.223, 0.397, 0.712, 0.419, 0.625, 0.722, 0.341, 0.762, 0.430, 0.590, 0.688, 0.112],
  [0.253, 0.402, 0.698, 0.424, 0.639, 0.712, 0.346, 0.744, 0.438, 0.606, 0.668, 0.102],
  [0.208, 0.392, 0.708, 0.409, 0.629, 0.737, 0.351, 0.754, 0.433, 0.596, 0.678, 0.122],
  [0.243, 0.417, 0.708, 0.409, 0.629, 0.702, 0.326, 0.754, 0.433, 0.596, 0.678, 0.122],
  [0.243, 0.392, 0.733, 0.409, 0.629, 0.702, 0.351, 0.779, 0.433, 0.596, 0.678, 0.122],
  [0.243, 0.392, 0.683, 0.409, 0.629, 0.702, 0.351, 0.729, 0.433, 0.596, 0.678, 0.122],
  [0.243, 0.392, 0.708, 0.439, 0.629, 0.702, 0.351, 0.754, 0.403, 0.596, 0.678, 0.122],
  [0.243, 0.392, 0.708, 0.409, 0.649, 0.702, 0.351, 0.754, 0.433, 0.576, 0.678, 0.122],
  [0.243, 0.392, 0.708, 0.409, 0.629, 0.702, 0.351, 0.754, 0.433, 0.596, 0.718, 0.122],
  [0.243, 0.392, 0.708, 0.409, 0.629, 0.702, 0.351, 0.754, 0.433, 0.596, 0.638, 0.122],
  [0.243, 0.392, 0.708, 0.409, 0.629, 0.702, 0.351, 0.754, 0.433, 0.596, 0.678, 0.062],
  [0.243, 0.392, 0.708, 0.409, 0.629, 0.702, 0.351, 0.754, 0.433, 0.596, 0.678, 0.162],
  [0.188, 0.412, 0.718, 0.434, 0.619, 0.757, 0.331, 0.764, 0.413, 0.606, 0.703, 0.092],
  [0.218, 0.437, 0.698, 0.449, 0.644, 0.727, 0.311, 0.744, 0.408, 0.581, 0.658, 0.102],
  [0.273, 0.412, 0.728, 0.429, 0.614, 0.732, 0.371, 0.774, 0.453, 0.581, 0.698, 0.082],
  [0.218, 0.372, 0.688, 0.424, 0.649, 0.677, 0.331, 0.734, 0.448, 0.616, 0.698, 0.102],
  [0.168, 0.407, 0.718, 0.459, 0.634, 0.782, 0.336, 0.764, 0.408, 0.591, 0.723, 0.112],
  [0.228, 0.422, 0.748, 0.444, 0.604, 0.737, 0.321, 0.794, 0.418, 0.621, 0.683, 0.072],
  [0.278, 0.382, 0.688, 0.389, 0.654, 0.717, 0.341, 0.734, 0.413, 0.571, 0.653, 0.092],
  [0.203, 0.427, 0.683, 0.469, 0.654, 0.752, 0.316, 0.729, 0.393, 0.571, 0.693, 0.132]
]
\end{lstlisting}

\input{si_sections/training_envelope_safeguards}

\begin{figure}[!htbp]
\centering
\includegraphics[width=\linewidth]{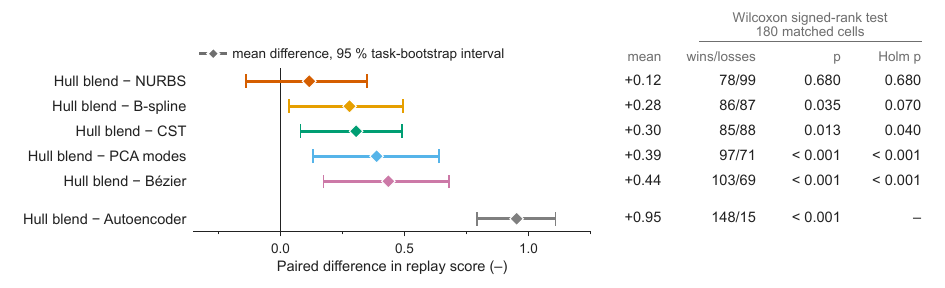}
\caption{Paired differences in replay score (hull blend minus comparator) under protocol replay on the six exploratory test tasks, with 180 matched cells per contrast. Each row gives the mean and 95\% task-bootstrap interval (10,000 draws), wins and losses, and unadjusted and Holm-adjusted Wilcoxon signed-rank $p$ values\ifdefined\citep\ \citep{wilcoxon1945}\else\ (\href{https://doi.org/10.2307/3001968}{Wilcoxon, 1945})\fi. Holm adjustment\ifdefined\citep\ \citep{holm1979}\else\ (\href{https://www.jstor.org/stable/4615733}{Holm, 1979})\fi\ covers the five controls. The autoencoder comparison is separate and unadjusted, with a dash in the Holm column. The signed-rank tests treat cells within a task as independent. Figure~\ref{fig:main}A and B show replay scores and outcome shares. Figure~\ref{fig:main}C shows the same means and intervals with task-level sign-flip tests.}\label{fig:detail27}
\end{figure}

\begin{figure}[!htbp]
\centering
\includegraphics[width=\linewidth]{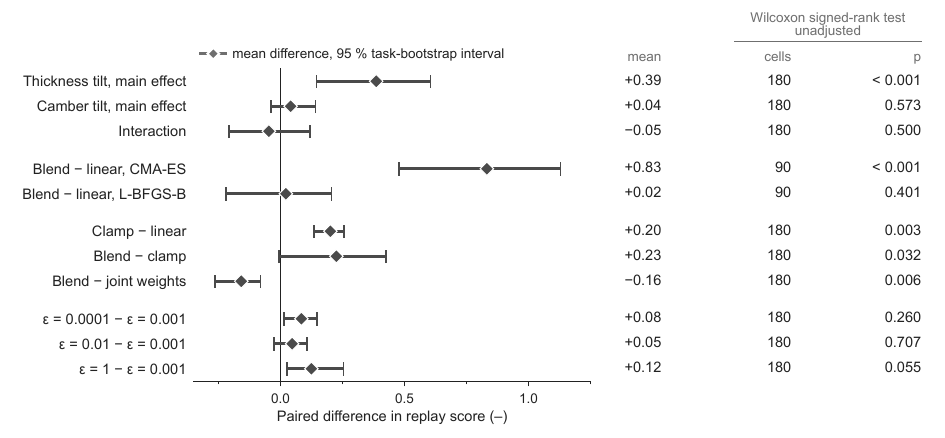}
\caption{Paired decoder-variant contrasts under protocol replay on the six exploratory test tasks. Each row gives the mean and 95\% task-bootstrap interval (10,000 draws) from Figure~\ref{fig:ablation}B, the number of matched cells and the unadjusted Wilcoxon signed-rank $p$ value\ifdefined\citep\ \citep{wilcoxon1945}\else\ (\href{https://doi.org/10.2307/3001968}{Wilcoxon, 1945})\fi. The contrasts use 180 matched cells, with 90 each for blend minus linear under CMA-ES and L-BFGS-B. The signed-rank tests treat cells within a task as independent. Figure~\ref{fig:ablation}A, C and D show scores and failed replays by variant, means by optimizer, and failures grouped by half-thickness, respectively.}\label{fig:detail28}
\end{figure}

\begin{samepage}
\section{Exploratory tests over matched runs}
\label{sec:conditionalfigures}

We retain the scores from all 180 exploratory runs per parameterization. Figures~\ref{fig:detail27} and \ref{fig:detail28} show the signed-rank tests for the seven parameterizations and the ablation, respectively. The $\varepsilon=1$ contrast has $p=0.055$ at the precision shown in Figure~\ref{fig:detail28}.
\end{samepage}

%% file: si_tables/mean_encode_decode_reconstruction_rmse_over_five_autoencoder_seeds_in_chord_units_these_are_reconstruction_errors_distinct_from.tex
\begin{table}[htbp]
\centering
\small\setlength{\tabcolsep}{2.5pt}%
\caption{Mean encode--decode reconstruction RMSE over five autoencoder seeds, in chord units. These are reconstruction errors, distinct from the best-found in-box fitting errors. PCA uses the same nominal dimension.}\label{tab:detail37}
\sbox{\sitabbox}{\begin{tabular}{lrrrr}
\toprule
Dimension & Training RMSE & Held-out RMSE & PCA training & PCA held-out \\
\midrule
$d=8$ & $0.001151$ & $0.001152$ & $0.000900$ & $0.000865$ \\
$d=12$ & $0.000629$ & $0.000640$ & $0.000409$ & $0.000395$ \\
$d=18$ & $0.001000$ & $0.001022$ & $0.000185$ & $0.000179$ \\
\bottomrule
\end{tabular}}%
\usebox{\sitabbox}
\end{table}

%% file: si_sections/software_runtime.tex
\subsection{Software, hardware and computational cost}

The computations use a Windows 11 workstation with a 24-core (32-thread) Intel Core i9-13900KF CPU and an NVIDIA RTX 4090 (24 GB). The classical benchmark uses 12 worker processes. Build timing for the hull blend is 1.9--2.9 seconds across the tested dimensions, and decode timing is 3.9--6.6 milliseconds per request. Search time excludes building, start fitting and replay. Across the 180 hull-blend runs the median search time is 4.92 seconds, with a range of 2.59--8.28 seconds. These per-run times do not determine the end-to-end parallel wall time.

The computations used numpy 2.4.6, scipy 1.17.1, scikit-learn 1.9.1, torch 2.6.0+cu124, cma 4.5.0, neuralfoil 0.3.3, and aerosandbox 4.2.10, with XFOIL 6.99.

%% file: si_sections/training_envelope_safeguards.tex
\begin{table}[htbp]
\centering
\footnotesize\setlength{\tabcolsep}{3pt}%
\renewcommand{\arraystretch}{0.92}%
\caption{Safeguarded-control comparisons over matched cells (180 per row). Holm adjustment is over five families within each safeguard mode and contrast.}\label{tab:detail43}
\sbox{\sitabbox}{\begin{tabular}{@{}l l r r r r r r r@{}}
\toprule
\sihead[l]{Family} & \sihead[l]{Safeguard} & \sihead{Replay\\score} & \sihead{Failed\\replays} & \multicolumn{2}{c}{Safeguarded $-$ plain} & \multicolumn{3}{c}{Hull blend $-$ safeguarded} \\
 & & & (of 180) & mean & Holm $p$ & mean & \sihead{95\,\% task\\interval} & Holm $p$ \\
\midrule
NURBS & none & +0.249 & 28 & -- & -- & -- & -- & -- \\
 & thickness & +0.254 & 32 & +0.005 & 1.000 & +0.111 & [-0.078, +0.257] & 0.974 \\
 & \sihead[l]{thickness and\\camber} & +0.164 & 34 & -0.085 & 0.080 & +0.201 & [-0.045, +0.475] & 0.178 \\
B-spline & none & +0.086 & 43 & -- & -- & -- & -- & -- \\
 & thickness & +0.171 & 35 & +0.085 & 0.053 & +0.193 & [-0.044, +0.412] & 0.565 \\
 & \sihead[l]{thickness and\\camber} & +0.111 & 36 & +0.025 & 1.000 & +0.253 & [+0.070, +0.454] & 0.092 \\
CST & none & +0.060 & 48 & -- & -- & -- & -- & -- \\
 & thickness & +0.056 & 50 & -0.004 & 1.000 & +0.308 & [+0.079, +0.498] & 0.077 \\
 & \sihead[l]{thickness and\\camber} & +0.050 & 31 & -0.010 & 1.000 & +0.315 & [+0.134, +0.511] & 0.008 \\
PCA modes & none & -0.023 & 69 & -- & -- & -- & -- & -- \\
 & thickness & +0.043 & 58 & +0.065 & 0.794 & +0.322 & [+0.104, +0.539] & $9.6\times10^{-4}$ \\
 & \sihead[l]{thickness and\\camber} & +0.009 & 63 & +0.031 & 0.961 & +0.356 & [+0.123, +0.579] & $2.6\times10^{-4}$ \\
B\'ezier & none & -0.071 & 61 & -- & -- & -- & -- & -- \\
 & thickness & -0.005 & 55 & +0.066 & 0.794 & +0.370 & [+0.115, +0.618] & 0.002 \\
 & \sihead[l]{thickness and\\camber} & -0.058 & 55 & +0.012 & 1.000 & +0.423 & [+0.214, +0.615] & $2.6\times10^{-4}$ \\
\bottomrule
\end{tabular}}%
\usebox{\sitabbox}
\end{table}

%% file: si_sections/lookup_replay_sensitivity.tex
\section{Lookup and replay sensitivity comparisons}

\label{sec:lookupsupp}

Tables~\ref{tab:detail44}, \ref{tab:detail45}, \ref{tab:detail46}, \ref{tab:detail47}, \ref{tab:detail48} give lookup outcomes, pooled exploratory contrasts and distances to training shapes.

These analyses use the returned designs. Protocol and restart contrasts use the task bootstrap specified in Section~\mainref{sec:uncertainty}{3.5} of the main text. The pooled ten-task analysis is post hoc and excludes $d=8$ and the autoencoder. No equivalence margin was prespecified. The cleaned-lookup comparison is also post hoc. Each of the 30 lookup outcomes is paired by task and seed with the mean of the six corresponding hull-blend cells before task aggregation.

\begin{table}[htbp]
\centering
\small\setlength{\tabcolsep}{5pt}%
\caption{Lookup outcomes (30 runs per row).}\label{tab:detail44}
\sbox{\sitabbox}{\begin{tabular}{llrrrrrr}
\toprule
Database & Replay & Score & Valid & Failed & Converged & Surrogate & Gap \\
\midrule
As loaded & Protocol & -0.119 & 0.467 & 0.433 & 0.555 & 0.558 & 0.079 \\
As loaded & Restart & -0.119 & 0.467 & 0.433 & 0.555 & 0.558 & 0.079 \\
Cleaned (post hoc) & Protocol & 0.510 & 0.900 & 0.000 & 0.510 & 0.558 & 0.066 \\
Cleaned (post hoc) & Restart & 0.510 & 0.900 & 0.000 & 0.510 & 0.558 & 0.066 \\
\bottomrule
\end{tabular}}%
\usebox{\sitabbox}
\sinote[\footnotesize]{Rates are fractions of all runs. Converged is replay score among converged replays; Gap is the fidelity gap before flooring.}
\end{table}

\begin{table}[H]
\centering
\small\setlength{\tabcolsep}{5pt}%
\caption{Post hoc pooling of ten tasks at dimensions 12 and 18 (200 cells per entrant).}\label{tab:detail45}
\sbox{\sitabbox}{\begin{tabular}{llrrrr}
\toprule
Replay & Comparator & Difference & 95\% task interval & Task $p$ & Holm $p$ \\
\midrule
Protocol & NURBS & $+0.231$ & $[-0.022,+0.482]$ & $0.104$ & $0.104$ \\
Protocol & B-spline & $+0.385$ & $[+0.176,+0.604]$ & $0.010$ & $0.023$ \\
Protocol & CST & $+0.477$ & $[+0.283,+0.663]$ & $0.004$ & $0.016$ \\
Protocol & PCA modes & $+0.469$ & $[+0.294,+0.630]$ & $0.008$ & $0.023$ \\
Protocol & B\'ezier & $+0.681$ & $[+0.469,+0.883]$ & $0.002$ & $0.010$ \\
Restart & NURBS & $+0.107$ & $[-0.023,+0.250]$ & $0.166$ & $0.166$ \\
Restart & B-spline & $+0.386$ & $[+0.240,+0.552]$ & $0.002$ & $0.010$ \\
Restart & CST & $+0.518$ & $[+0.387,+0.651]$ & $0.002$ & $0.010$ \\
Restart & PCA modes & $+0.462$ & $[+0.296,+0.652]$ & $0.002$ & $0.010$ \\
Restart & B\'ezier & $+0.657$ & $[+0.528,+0.791]$ & $0.002$ & $0.010$ \\
\bottomrule
\end{tabular}}%
\usebox{\sitabbox}
\end{table}

\begin{table}[H]
\centering
\small\setlength{\tabcolsep}{5pt}%
\caption{Replay scores by optimizer under both replay procedures.}\label{tab:detail46}
\sbox{\sitabbox}{\begin{tabular}{lrrrr}
\toprule
Entrant & CMA-ES protocol & CMA-ES restart & L-BFGS-B protocol & L-BFGS-B restart \\
\midrule
Hull blend & 0.422 & 0.628 & 0.307 & 0.406 \\
NURBS & 0.120 & 0.391 & 0.377 & 0.535 \\
B-spline & -0.296 & 0.007 & 0.469 & 0.516 \\
CST & -0.324 & -0.177 & 0.444 & 0.512 \\
PCA modes & -0.215 & -0.087 & 0.170 & 0.170 \\
B\'ezier & -0.326 & -0.132 & 0.185 & 0.310 \\
Autoencoder & -0.850 & -0.775 & -0.324 & -0.300 \\
\bottomrule
\end{tabular}}%
\usebox{\sitabbox}
\end{table}

\begin{table}[H]
\centering
\small\setlength{\tabcolsep}{5pt}%
\caption{Shares of the full-minus-linear change recovered, in percent, under both replay procedures.}\label{tab:detail47}
\sbox{\sitabbox}{\begin{tabular}{llrrrr}
\toprule
Variant & Replay & Score share & 95\% task interval & Failure share & 95\% task interval \\
\midrule
Thickness tilt only & Protocol & 96 & $[75,125]$ & 98 & $[80,121]$ \\
 & Restart & 92 & $[71,112]$ & 93 & $[78,106]$ \\
Camber tilt only & Protocol & 15 & $[-17,57]$ & 20 & $[-10,56]$ \\
 & Restart & 9 & $[-44,44]$ & 17 & $[-23,45]$ \\
Envelope clamp & Protocol & 47 & $[33,103]$ & 43 & $[29,68]$ \\
 & Restart & 38 & $[26,62]$ & 36 & $[21,48]$ \\
Joint weights & Protocol & 137 & $[115,229]$ & 139 & $[116,231]$ \\
 & Restart & 108 & $[96,127]$ & 107 & $[100,124]$ \\
\bottomrule
\end{tabular}}%
\usebox{\sitabbox}
\end{table}

\begingroup\small\setlength{\tabcolsep}{5pt}
\begingroup\silongkeep
\sinoteprep[\footnotesize]{395pt}{Each row summarizes 30 designs. Distances are RMS ordinate differences over 162 ordinates in chord units. $Q_1$ and $Q_3$ are the first and third quartiles. The nearest training airfoil is the same in both database versions for all 180 designs. The summaries use full-precision distances and agree at the printed precision.}%
\begin{longtable}{@{}lrrrrrrrrr@{}}
\caption{Distance to the nearest training airfoil for returned hull-blend designs.}\label{tab:detail48}\\
\toprule
 & & \multicolumn{4}{c}{Database as loaded} & \multicolumn{4}{c}{Cleaned database} \\
\cmidrule(lr){3-6}\cmidrule(l){7-10}
Optimizer & $d$ & $Q_1$ & Median & $Q_3$ & Max. & $Q_1$ & Median & $Q_3$ & Max. \\
\midrule\endfirsthead
\multicolumn{10}{@{}l}{\tablename~\thetable\ (continued)} \\
\toprule
 & & \multicolumn{4}{c}{Database as loaded} & \multicolumn{4}{c}{Cleaned database} \\
\cmidrule(lr){3-6}\cmidrule(l){7-10}
Optimizer & $d$ & $Q_1$ & Median & $Q_3$ & Max. & $Q_1$ & Median & $Q_3$ & Max. \\
\midrule\endhead
\bottomrule\sinotereserve\endfoot
\bottomrule\endlastfoot
CMA-ES & 8 & 0.007123 & 0.009497 & 0.011273 & 0.013087 & 0.007123 & 0.009497 & 0.011273 & 0.013087 \\*
CMA-ES & 12 & 0.007184 & 0.008158 & 0.010504 & 0.012949 & 0.007184 & 0.008158 & 0.010504 & 0.012949 \\*
CMA-ES & 18 & 0.005826 & 0.007479 & 0.008483 & 0.011106 & 0.005826 & 0.007479 & 0.008483 & 0.011106 \\*
L-BFGS-B & 8 & 0.004334 & 0.005332 & 0.008730 & 0.013333 & 0.004334 & 0.005332 & 0.008730 & 0.013333 \\*
L-BFGS-B & 12 & 0.003473 & 0.004904 & 0.006231 & 0.012589 & 0.003473 & 0.004904 & 0.006231 & 0.012589 \\*
L-BFGS-B & 18 & 0.003828 & 0.004514 & 0.006413 & 0.012851 & 0.003828 & 0.004514 & 0.006413 & 0.012851 \\
\end{longtable}
\sinotelong
\endgroup
\endgroup

%% file: si_sections/sensitivity_controls.tex
\section{Sensitivity analyses and added controls}
\label{sec:addedcontrols}

Tables~\ref{tab:searchscope}, \ref{tab:aclookup}, \ref{tab:acfloor}, \ref{tab:actint}, \ref{tab:acordinates}, \ref{tab:acrank}, \ref{tab:acpairing}, \ref{tab:acoptimiser}, \ref{tab:acthickness}, \ref{tab:acfit}, \ref{tab:acrankeff} give the search cohorts, lookup and floor sensitivity, optimizer checks, thickness, fitting and rank diagnostics.

\subsection{Scope}

These post hoc controls test whether the comparisons on the six exploratory test tasks depend on how replay failures are scored, how geometry is checked and how the optimizers are configured. The seven primary parameterizations retain the same order within each replay procedure at the three tested score floors (Table~\ref{tab:acfloor}). Under restart replay, the hull blend minus cleaned lookup changes sign from $+0.018$ at a floor of $-0.5$ to $-0.016$ at $-2$ (Table~\ref{tab:af_lookupfloor}). Changing the optimizer step can change the order. Table~\ref{tab:searchscope} gives the cohort sizes.

\begin{table}[htbp]
\centering
\small%
\caption{Search and replay cohorts for the exploratory controls and confirmation.}\label{tab:searchscope}
\sbox{\sitabbox}{\begin{tabular}{@{}p{5.3cm}p{9.8cm}@{}}
\toprule
Cohort & Parts and total \\
\midrule
Training-envelope safeguards & Five controls $\times$ two clipping rules $\times$ 180 searches $=1,800$ \\
Thickness and step controls & Three thickness controls $\times$ 180 $=540$ and four entrants $\times$ three step settings $\times$ 90 $=1,080$, totalling 1,620 \\
Including lookup-start search & $1,620+240=1,860$ searches \\
Further exploratory controls & 900 with the full-chord positivity check $+$ 100 on added tasks $=1,000$ runs \\
Shape-regularity checks & Three decoders $\times$ three dimensions $\times$ two optimizers $\times$ five seeds $\times$ six tasks $=540$ per bound set; $540+540=1,080$ searches \\
Box sampling & Seven entrants $\times$ three dimensions $\times$ 334 $=7,014$ replayed designs \\
Budget and step selection & 480 budget searches $+$ 978 development searches $+$ 270 test searches $=1,728$ new searches \\
Replays for these controls & Protocol and restart for each search, plus $61\times3=183$ tail geometries under each procedure \\
Confirmation & Seven primary entrants $\times$ 480 $+$ 480 checked-linear searches $+$ 80 lookup selections $=3,920$ runs \\
\bottomrule
\end{tabular}}%
\usebox{\sitabbox}
\sinote[\footnotesize]{The budget and step-selection cohort comprises 1,800 outcomes, with 1,728 new searches and 72 earlier development outcomes. Replays evaluate the same returned designs. The 100 added-task controls comprise 80 checked-linear searches and 20 lookup selections.}
\end{table}

The task-bootstrap intervals in Tables~\ref{tab:aclookup}--\ref{tab:acordinates} share one set of task resamples. The Spearman intervals use a separate set.

\subsection{Lookup against every parameterization}

The cleaned lookup scored 0.510 under both replay procedures, with 30 runs and no failed replay (Table~\ref{tab:aclookup}). Under the protocol replay, it scored above all seven parameterizations. All task intervals for each parameterization minus lookup lay below zero. The $t$ interval for the hull blend minus lookup included zero ($[-0.370,0.078]$). With restart, the aggregate hull-blend and NURBS comparisons with lookup were unresolved, while the other five remained below it. The optimizer split included a hull-blend gain under CMA-ES with restart of $+0.117$, with a task interval of $[0.022,0.199]$. For the L-BFGS-B runs with restart, NURBS, the B-spline and CST were within 0.03 of lookup. Their differences from lookup were $+0.025$, $+0.005$ and $+0.002$, respectively.

\input{si_tables/cleaned_database_lookup_against_each_primary_parameterisation_on_the_six_test_tasks}

\subsection{Score floor}

The score floor was varied both for failed replays and as the lower limit of converged scores (Table~\ref{tab:acfloor}). Floors of $-0.5$, $-1$ and $-2$ left the ordering of the seven means unchanged under each replay procedure. The hull blend remained first under CMA-ES and fourth under L-BFGS-B. At these floors, the differences for the hull blend minus NURBS were 0.088, 0.116 and 0.171 under the protocol replay, respectively. With restart, the corresponding differences were 0.040, 0.054 and 0.081. Every task interval for these contrasts included zero.

\input{si_tables/mean_replay_scores_under_three_values_of_the_score_floor}

\subsection{Small-sample intervals and detectable differences}

The 95\% $t$ interval used the six task differences with five degrees of freedom (Table~\ref{tab:actint}). The detectable difference was an approximation for 80\% power of a two-sided test at 0.05 on six task differences with the observed spread. The $t$ interval was wider than the percentile bootstrap interval for every headline contrast. For the hull blend minus NURBS, the detectable difference was 0.48 under the protocol replay, against an observed difference of 0.116. With restart, the detectable difference was 0.27, against 0.054 observed. A contrast was treated as unresolved when its bootstrap interval excluded zero but its $t$ interval included zero.

\input{si_tables/task_level_contrasts_with_the_percentile_bootstrap_interval_and_a_t_interval_on_the_six_task_differences}

\subsection{NURBS and B-spline at matched free ordinates}

NURBS at $d=12,18$ had four and six free ordinates per surface, respectively, matching the B-spline at $d=8,12$ (Table~\ref{tab:acordinates}). Runs were paired by task, optimizer and seed, with 30 runs per mean. Pooled over both pairs, NURBS minus the B-spline under CMA-ES was $+0.008$ with a task interval of $[-0.246,0.273]$ under the protocol replay. With restart, the difference was $-0.123$ with $[-0.266,0.002]$. Under L-BFGS-B, the corresponding differences were $-0.185$ with $[-0.330,-0.060]$ and $-0.041$ with $[-0.075,-0.006]$. For the same NURBS cells, the comparison at equal nominal dimension under CMA-ES gave $+0.563$ with $[0.405,0.705]$ under the protocol replay. This advantage did not appear at matched free ordinates and was consistent with fewer free ordinates. The results did not attribute the advantage to rational weights. The matched comparison also differed in dimension, so it did not isolate the weights.

\input{si_tables/nurbs_against_the_b_spline_with_the_same_number_of_free_control_ordinates}

\subsection{Rank agreement and better-optimizer pairing}

Spearman correlations compared the surrogate ranking and the replay ranking of the seven mean scores (Table~\ref{tab:acrank}). Under the protocol replay, the correlations were $-0.04$ over both optimizers, 0.18 for the CMA-ES runs and 0.82 for the L-BFGS-B runs. With restart, the corresponding values were $-0.18$, 0.18 and 0.82. The task intervals were wide, including $[-0.25,0.89]$ for L-BFGS-B under the protocol replay. Each parameterization was paired with the optimizer giving its higher mean replay score over 90 runs (Table~\ref{tab:acpairing}). The choice used the same test-task replays, so the pairings were descriptive. Under the protocol replay, the leading pairings were the B-spline with L-BFGS-B at 0.469, CST with L-BFGS-B at 0.444, the hull blend with CMA-ES at 0.422 and NURBS with L-BFGS-B at 0.377. With restart, the hull blend with CMA-ES led at 0.628. The protocol task intervals for the hull blend against the other three included zero. With restart, these task intervals favoured the hull blend, with lower limits of 0.006 to 0.009. All $t$ intervals for these comparisons included zero under both procedures.

\input{si_tables/spearman_rank_correlation_between_the_surrogate_and_replay_rankings_of_the_seven_primary_parameterisations}
\input{si_tables/each_parameterisation_with_its_better_optimiser_by_mean_replay_score}

\subsection{Optimizer settings}

The added settings applied to the hull blend, NURBS, the B-spline and CST (Table~\ref{tab:acoptimiser}). They were fixed before the runs and not tuned. Each entry used 90 runs from six tasks, three dimensions and five seeds. The CMA-ES initial steps were 0.05 and 0.30, compared with 0.15 in the protocol. The L-BFGS-B finite-difference step was $10^{-2}$, compared with $10^{-3}$ in the protocol. The remaining settings followed the protocol, including a start noise of 0.02, a restart noise of 0.10 and the 200-iteration limit for L-BFGS-B. The hull blend ranked first among the four entrants run at the two added CMA-ES steps and among seven at the protocol step. Under L-BFGS-B, it ranked fourth at the protocol step and third at the larger step. The scores of the spline controls and CST depended on the step size.

\input{si_tables/mean_replay_scores_under_other_optimiser_settings_90_runs_per_entry}

\subsection{Full-chord positivity check and cleaned PCA basis}\label{sec:training-thickness}

The first control kept the linear-modes decoder with both tilts off unchanged (Table~\ref{tab:acthickness}). During search, it rejected a design if its thickness $y_u-y_l$ was non-positive at any station strictly between the leading and trailing edges. This extended the protocol geometry check at $0.02<x<0.98$. The second control applied the same check to PCA modes. The third rebuilt PCA modes on training data after clipping negative half-thickness to zero, as for the hull blend. It used no positivity check. Each control used the full 180-cell grid. Failed replays fell from 75 to 28 with the check on linear modes and to 25 with thickness tilt alone. The check extends beyond the interior stations tested by the protocol. The tail-only intervention in Section~\ref{sec:budgetcontrols} recovers part of the replay failures. The hull blend guarantees non-negative thickness by construction. One of its 180 returned designs touched zero at a tail station and none crossed. The hull blend still scored above PCA modes with the check. Training-data cleaning alone gave PCA modes 78 failed replays. It left 57 returned designs with negative thickness at the tail stations.

Negative training half-thickness was a property of the released coordinates near the trailing edge. Of the 1,222 resampled training shapes, 476 had a negative value at one or more stations. This occurred only at $x=1$ in 156 shapes and at $0.98\leq x<1$ in 320 shapes. Two shapes also had negative values at interior stations $0.02<x<0.98$. For thickness, defined as upper minus lower ordinate, the median of the most negative values was $-1.1\times10^{-4}$ chord. One shape had a value below $-10^{-3}$ chord. In 475 source curves, the upper-surface end point lay below the lower-surface end point. The plain controls used the data as loaded. The hull blend and the cleaned lookup used clipped data. The post hoc PCA control with the same cleaning provided a matched check.

\input{si_tables/full_chord_positivity_check_and_cleaned_pca_basis_on_the_180_test_cells}

\subsection{Fit error on a common cohort and effective rank}

Fit errors were compared on the first 60 held-out shapes and averaged over the three dimensions (Table~\ref{tab:acfit}). PCA modes remained the closest fit, with a mean error of 0.63 in units of $10^{-3}$ chord. The other six parameterizations had mean errors of 0.98 to 1.25 in the same units. Effective rank used the same threshold of $10^{-6}$ of the largest singular value of the box-normalized decoder Jacobian (Table~\ref{tab:acrankeff}). The other six decoders had full rank $d$ at every returned design under both optimizers. The median effective ranks of the hull blend at $d=8,12,18$ were 4, 5 and 5 under CMA-ES, respectively. Under L-BFGS-B, they were 8, 12 and 16.5.

\input{si_tables/best_found_fit_errors_of_the_seven_primary_parameterisations_on_one_cohort_the_first_60_held_out_shapes}

\input{si_tables/effective_rank_of_the_box_normalised_decoder_jacobian_at_the_returned_designs}

\subsection{The largest surrogate-to-replay gap}

The single B\'ezier gap of 58.5 occurred in one L-BFGS-B run at $d=18$ on the drag task at $C_L=0.5$. The returned design had a raw surrogate score of $-76.97$ and a raw XFOIL score of $-18.47$. XFOIL gave $C_D=0.0999$. Replay converged and met the constraints. Both raw scores lay far below the floor of $-1$. The gap was therefore a difference between two strongly negative scores for a design with very high drag on both solvers. It disappeared after flooring.

%% file: si_tables/each_parameterisation_with_its_better_optimiser_by_mean_replay_score.tex
\begin{table}[htbp]
\centering
\small\setlength{\tabcolsep}{2.0pt}%
\caption{Each parameterization with its better optimizer by mean replay score.}\label{tab:acpairing}
\sbox{\sitabbox}{\begin{tabular}{llrrrlrrr}
\toprule
& \multicolumn{4}{c}{Protocol replay} & \multicolumn{4}{c}{Restart} \\
\cmidrule(lr){2-5}\cmidrule(lr){6-9}
Parameterization & Better & Mean & Other & Rank & Better & Mean & Other & Rank \\
\midrule
Hull blend & CMA-ES & 0.422 & 0.307 & 3 & CMA-ES & 0.628 & 0.406 & 1 \\
NURBS & L-BFGS-B & 0.377 & 0.120 & 4 & L-BFGS-B & 0.535 & 0.391 & 2 \\
B-spline & L-BFGS-B & 0.469 & $-$0.296 & 1 & L-BFGS-B & 0.516 & 0.007 & 3 \\
CST & L-BFGS-B & 0.444 & $-$0.324 & 2 & L-BFGS-B & 0.512 & $-$0.177 & 4 \\
PCA modes & L-BFGS-B & 0.170 & $-$0.215 & 6 & L-BFGS-B & 0.170 & $-$0.087 & 6 \\
B\'ezier & L-BFGS-B & 0.185 & $-$0.326 & 5 & L-BFGS-B & 0.310 & $-$0.132 & 5 \\
Autoencoder & L-BFGS-B & $-$0.324 & $-$0.850 & 7 & L-BFGS-B & $-$0.300 & $-$0.775 & 7 \\
\bottomrule
\end{tabular}}%
\usebox{\sitabbox}
\sinote[\footnotesize]{Means use 90 runs. Rank orders the better-optimizer means. The choice of the better optimizer uses the same test-task replays, so this ranking is descriptive. Hull blend with CMA-ES minus the better pairing of NURBS, the B-spline and CST: $+$0.045 $[-0.184,+0.324]$; $-$0.047 $[-0.199,+0.130]$; $-$0.022 $[-0.215,+0.196]$ under the protocol replay and $+$0.092 $[+0.006,+0.213]$; $+$0.112 $[+0.006,+0.226]$; $+$0.115 $[+0.009,+0.243]$ with restart (95\% task intervals; the $t$ intervals of all six include zero).}
\end{table}

%% file: si_tables/best_found_fit_errors_of_the_seven_primary_parameterisations_on_one_cohort_the_first_60_held_out_shapes.tex
\begin{table}[htbp]
\centering
\small\setlength{\tabcolsep}{4pt}%
\caption{Best-found fit errors of the seven primary parameterizations on one cohort, the first 60 held-out shapes.}\label{tab:acfit}\hyperdef{supp}{tab:acfit}{}
\sbox{\sitabbox}{\begin{tabular}{lrrrr}
\toprule
Parameterization & $d=8$ & $d=12$ & $d=18$ & Mean \\
\midrule
Hull blend & 1.35 & 0.93 & 0.84 & 1.04 \\
NURBS & 1.65 & 1.13 & 0.81 & 1.19 \\
B-spline & 1.37 & 0.93 & 0.64 & 0.98 \\
CST & 1.40 & 0.89 & 0.74 & 1.01 \\
PCA modes & 1.01 & 0.57 & 0.32 & 0.63 \\
B\'ezier & 1.36 & 0.81 & 0.85 & 1.00 \\
Autoencoder & 2.06 & 0.86 & 0.83 & 1.25 \\
\bottomrule
\end{tabular}}%
\usebox{\sitabbox}
\sinote[\footnotesize]{Values are in $10^{-3}$ chord. The autoencoder uses its first build at each dimension. All seven fit summaries use the same 60 held-out shapes.}
\end{table}

%% file: si_tables/effective_rank_of_the_box_normalised_decoder_jacobian_at_the_returned_designs.tex
\begin{table}[htbp]
\centering
\small\setlength{\tabcolsep}{4pt}%
\caption{Effective rank of the box-normalized decoder Jacobian at the returned designs.}\label{tab:acrankeff}\hyperdef{supp}{tab:acrankeff}{}
\sbox{\sitabbox}{\begin{tabular}{lrrrrrrrr}
\toprule
& \multicolumn{3}{c}{CMA-ES, median} & \multicolumn{3}{c}{L-BFGS-B, median} & \multicolumn{2}{c}{Minimum, $d=18$} \\
\cmidrule(lr){2-4}\cmidrule(lr){5-7}\cmidrule(lr){8-9}
Parameterization & $d=8$ & 12 & 18 & $d=8$ & 12 & 18 & CMA-ES & L-BFGS-B \\
\midrule
Hull blend & 4 & 5 & 5 & 8 & 12 & 16.5 & 2 & 3 \\
NURBS & 8 & 12 & 18 & 8 & 12 & 18 & 18 & 18 \\
B-spline & 8 & 12 & 18 & 8 & 12 & 18 & 18 & 18 \\
CST & 8 & 12 & 18 & 8 & 12 & 18 & 18 & 18 \\
PCA modes & 8 & 12 & 18 & 8 & 12 & 18 & 18 & 18 \\
B\'ezier & 8 & 12 & 18 & 8 & 12 & 18 & 18 & 18 \\
Autoencoder & 8 & 12 & 18 & 8 & 12 & 18 & 18 & 18 \\
\bottomrule
\end{tabular}}%
\usebox{\sitabbox}
\sinote[\footnotesize]{Effective rank counts singular values above $10^{-6}$ of the largest. Jacobians use central differences with step $10^{-4}$ in the unit box, one-sided at a bound; for the hull blend the analytic Jacobian gives the same medians over the three dimensions, five under CMA-ES and eight under L-BFGS-B. Each cell uses 30 returned designs.}
\end{table}

%% file: si_sections/lookup_start_contrasts.tex
\section{Search from the lookup airfoil and further contrasts}
\label{sec:warmstart}

Tables~\ref{tab:adwarm}, \ref{tab:adcells}, \ref{tab:adinteraction}, \ref{tab:adrankusable}, \ref{tab:adtint} give lookup-start searches, optimizer--dimension cells, interactions and rank comparisons.

\subsection{Search started from the lookup airfoil}

Under CMA-ES and restart replay, the B-spline mean difference from cleaned lookup was $-0.389$. The L-BFGS-B estimate favoured B-spline. The Holm-adjusted $p$ values were 0.032 for the $t$ test and 0.125 for the exact sign-flip test within the four L-BFGS-B restart contrasts grouped post hoc (Section~\ref{sec:additionalchecks}).

The settings of this post hoc control were fixed before it was run. It fitted the airfoil returned by the cleaned lookup for the same task and seed in place of NACA 2412 (Table~\ref{tab:adwarm}). The hull blend, NURBS, the B-spline and CST used $d=12$, six test tasks, both optimizers with unchanged settings and five seeds, adding 60 runs per parameterization and 240 classical runs. Each run used 700 additional candidates after the 700-candidate lookup, for 1,400 candidate evaluations in total. Under the protocol replay, the L-BFGS-B differences from lookup were smaller and unresolved: $+0.097$, $+0.072$ and $+0.072$ for the hull blend, NURBS and the B-spline, and $-0.069$ for CST. CMA-ES with the protocol step size moved the B-spline and CST starts to worse replays. Both unadjusted intervals were positive for the hull blend and B-spline under L-BFGS-B with restart at $d=12$. Over all sixteen optimizer-specific contrasts across both replays none passes 0.05, with a smallest adjusted $p$ of 0.128 (Section~\ref{sec:additionalchecks}).

\input{si_tables/search_started_from_the_airfoil_returned_by_the_cleaned_lookup_at_d_12_on_the_six_test_tasks}

\subsection{Cells of optimizer and dimension}

Each cell averaged 30 runs on the six test tasks (Table~\ref{tab:adcells}). Under CMA-ES with the protocol replay, the hull blend placed third at $d=8$ and first at $d=12$ and 18. With restart, it placed fifth at $d=8$ and first at the two larger dimensions. The highest protocol cells were CST with L-BFGS-B at $d=12$ with 0.61 and the B-spline with L-BFGS-B at $d=8$ with 0.59, ahead of the hull blend with CMA-ES at $d=18$ with 0.52. With restart, the best cells were the hull blend with CMA-ES at $d=18$ with 0.73, NURBS with CMA-ES at $d=8$ with 0.65, the B-spline with L-BFGS-B at $d=8$ with 0.64 and CST with L-BFGS-B at $d=12$ with 0.61. Selecting the best cell on the same test replays made this view descriptive.

\input{si_tables/mean_replay_score_in_each_cell_of_optimiser_and_dimension_and_the_best_cell_of_each_parameterisation}

\subsection{Optimizer interaction}

For each task, the interaction subtracted the contrast for the hull blend minus a control under L-BFGS-B from the same contrast under CMA-ES (Table~\ref{tab:adinteraction}). The 95\% task interval used a percentile bootstrap over six tasks, and the $t$ interval used five degrees of freedom. Against NURBS, the protocol interaction was $+0.372$ with a task interval of $[0.092,0.727]$ and a $t$ interval of $[-0.092,0.836]$. With restart, it was $+0.366$ with $[0.135,0.743]$ and $[-0.113,0.845]$, respectively. Both intervals excluded zero against the B-spline and CST under both procedures, leaving the optimizer dependence resolved against those controls and unresolved against NURBS.

\input{si_tables/optimiser_interaction_of_the_hull_blend_contrasts_on_the_six_test_tasks}

\subsection{Rank agreement on usable replays}

Spearman correlations compared the surrogate and replay rankings of the seven parameterizations using the same runs with usable replays on both sides (Table~\ref{tab:adrankusable}). Under the protocol replay, the correlations were 0.32 over both optimizers, 0.11 for CMA-ES and 0.79 for L-BFGS-B. With restart, they were 0.50 over both optimizers, 0.11 for CMA-ES and 0.71 for L-BFGS-B. The disagreement under CMA-ES therefore persisted after excluding failed replays. For L-BFGS-B, a higher mean surrogate score went with a lower failure rate, with a correlation of $-0.82$ under both procedures. No such relation appeared for CMA-ES under the protocol replay, with a correlation of 0.11.

\input{si_tables/rank_agreement_restricted_to_runs_with_a_usable_replay}

\subsection{Further contrasts with both intervals}

The bootstrap intervals use independently generated resamples and can differ from other exploratory tables in the third decimal. Both 95\% intervals used six task differences, with five degrees of freedom for the $t$ interval (Table~\ref{tab:adtint}). At equal nominal dimension across both optimizers, NURBS minus the B-spline was 0.162 under the protocol replay, with a task interval of $[0.043,0.288]$ and a $t$ interval of $[-0.015,0.340]$, leaving the contrast unresolved. This contrast was resolved within the CMA-ES runs and across both optimizers with restart. The joint-weight advantage over the hull blend was resolved under the protocol replay, with a difference of 0.158 and a $t$ interval of $[0.025,0.291]$, and unresolved with restart. The hull blend at $\varepsilon=1$ minus NURBS was resolved under the protocol replay, with a difference of 0.240 and a $t$ interval of $[0.002,0.478]$, and unresolved with restart. The hull blend minus the envelope clamp remained unresolved under the protocol replay, with a difference of 0.225 and a $t$ interval of $[-0.087,0.538]$.

\input{si_tables/further_exploratory_contrasts_with_both_intervals}

\subsection{Surrogate disagreement and fit quality}

B-splines have the highest exploratory mean surrogate score (0.935), yet a protocol replay score of 0.086. The autoencoder ranks second on the surrogate (0.641) and last on replay ($-0.587$). Figure~\mainref{fig:gap}{7} of the main text separates score disagreement from failure. PCA has a mean absolute raw-score gap of 0.065 among usable replays and a failure rate of 38\%. The B\'ezier mean gap of 0.638 is dominated by one raw-score discrepancy of 58.5 and falls to 0.100 after flooring both scores. Means conditional on usable replay describe different subsets of designs (Tables~\ref{tab:adrankusable} and \ref{tab:adtint}).

On the common 60-shape cohort, PCA fit error is 0.63 and the other six 0.98--1.25 in units of $10^{-3}$ chord (Section~\ref{sec:addedcontrols}); fit quality alone does not predict replay reliability.

%% file: si_tables/rank_agreement_restricted_to_runs_with_a_usable_replay.tex
\begin{table}[htbp]
\centering
\small\setlength{\tabcolsep}{4pt}%
\caption{Rank agreement restricted to runs with a usable replay.}\label{tab:adrankusable}
\sbox{\sitabbox}{\begin{tabular}{llrr}
\toprule
Replay & Runs & \shortstack[r]{Surrogate and replay,\\usable replays only} & \shortstack[r]{Surrogate score and\\failure rate} \\
\midrule
Protocol & Both optimizers & $+$0.32 & $+$0.18 \\
 & CMA-ES & $+$0.11 & $+$0.11 \\
 & L-BFGS-B & $+$0.79 & $-$0.82 \\
\addlinespace
Restart & Both optimizers & $+$0.50 & $+$0.14 \\
 & CMA-ES & $+$0.11 & $+$0.14 \\
 & L-BFGS-B & $+$0.71 & $-$0.82 \\
\bottomrule
\end{tabular}}%
\usebox{\sitabbox}
\sinote[\footnotesize]{Spearman correlations over the seven primary parameterizations. The first column ranks the mean surrogate score and the mean replay score over the same runs, those with a usable replay. The second ranks the mean surrogate score of all runs against the fraction of failed replays.}
\end{table}

%% file: si_sections/exploratory_controls.tex
\section{Further exploratory controls and sensitivity analyses}
\label{sec:additionalchecks}

On the exploratory tasks, the full-chord positivity check reduced autoencoder replay failures, while changing the constraint-penalty weight left the aggregate order unchanged within each replay procedure. The search settings were fixed before the controls were run.

Tables~\ref{tab:aefullchord}, \ref{tab:aeaddedtasks}, \ref{tab:aerankdiff}, \ref{tab:aewarmholm}, \ref{tab:aebox}, \ref{tab:aepenalty}, \ref{tab:aecmastep} give the geometry controls, results on the added tasks and sensitivity analyses.

Table~\ref{tab:searchscope} gives the search and replay cohorts. The confirmation set is separate.

\subsection{Full-chord positivity check on five other entrants}

The autoencoder had 34 fewer failed replays under protocol replay and 33 fewer under restart with the full-chord positivity check. Its score increased by 0.214 and 0.213, respectively, and it remained last. The check was also applied to B-spline, NURBS, CST and B\'ezier on the same six test tasks, three dimensions, two optimizers and five seeds at the protocol settings (Table~\ref{tab:aefullchord}). Across optimizers, the four conventional controls changed by less than 0.05 in mean score under either replay, with both intervals for CST's restart gain of 0.036 above zero. Rejection counts include proposals that the protocol check would also reject. The check leaves the optimizer-dependent pattern intact and does not isolate the contributions of convex-hull membership or entropy weighting.

\input{si_tables/five_controls_rerun_with_the_full_chord_thickness_check_during_search_on_the_six_test_tasks}

\subsection{Lookup and checked linear modes on four added tasks}

On the four added exploratory tasks, the comparison used 20 cleaned-lookup selections and 80 checked-linear searches at $d=12,18$, both optimizers and five seeds (Table~\ref{tab:aeaddedtasks}). Lookup scored 0.571 under both procedures without a failed replay, against hull-blend means of 0.494 under protocol replay and 0.564 under restart. Checked linear modes scored 0.412 and 0.557, with 11 and three failed replays respectively. The hull-blend minus checked-linear contrast was positive under CMA-ES and negative under L-BFGS-B under both procedures. These four-task results are descriptive and supply no equivalence assessment.

\input{si_tables/cleaned_lookup_checked_linear_added_tasks}

\subsection{Rank agreement and multiplicity of lookup-start contrasts}

We compared rank correlations across optimizers and adjusted the lookup-start contrasts for multiple testing. The difference in Spearman correlation, L-BFGS-B minus CMA-ES, was $+0.643$ over all runs under each replay, with 95\% task intervals of $[-0.429,+1.250]$ under protocol replay and $[-0.571,+1.071]$ under restart (Table~\ref{tab:aerankdiff}). Each interval used 10,000 paired task resamples, and every interval, including usable-replay subsets, included zero, leaving the optimizer difference unresolved. One resample with undefined correlation was dropped from the protocol usable-replay analysis. The four L-BFGS-B restart lookup-start contrasts were chosen as a family after the results. For B-spline, the Holm-adjusted two-sided $t$-test value over four is 0.032 and the Holm-adjusted exact sign-flip value is 0.125, while Bonferroni simultaneous intervals give the corresponding joint-coverage assessment (Table~\ref{tab:aewarmholm}). Over all sixteen contrasts, none passes 0.05, with a smallest Holm $p$ of 0.128, so the unadjusted gains do not support an unrestricted improvement claim.

\input{si_tables/rank_correlation_between_surrogate_and_replay_rankings_of_the_seven_parameterisations_by_optimiser}

\input{si_tables/search_started_from_the_cleaned_lookup_l_bfgs_b_arm_under_the_restart_replay_with_multiplicity_adjustment}

\subsection{Uniform box samples and penalty-weight sensitivity}

The box study drew 334 uniform samples for each of seven entrants at each dimension, using the same uniformly drawn unit-box points for every entrant within a dimension, and replayed all 7,014 designs under the protocol procedure on the lift-to-drag task at $2^\circ$ and $Re=6\times10^6$ (Table~\ref{tab:aebox}). Hull-blend boxes gave usable replays for 96--100\% of samples against 0--52\% for the six others, while median Jacobian ranks on the first 50 samples per cell were 4--6 for the blend and full rank for the others. The share both usable and feasible was similar at 0.11--0.26 except for the autoencoder, B\'ezier at $d=12,18$ and CST at $d=18$, showing where equal nominal dimension is least equal without measuring search success or generality beyond this task.

The post hoc penalty analysis scored the same designs at weights 2, 5, 10 and 20, retaining the floor and failed-replay rule (Table~\ref{tab:aepenalty}). The seven-entrant order was unchanged within each procedure, while hull blend minus NURBS fell from $+0.116$ to $+0.062$ under protocol replay and from $+0.054$ to $+0.002$ under restart between weights 5 and 20. The returned designs are held constant, so the effect of another penalty weight on search remains untested.

\input{si_tables/designs_drawn_uniformly_from_each_search_box_share_passing_each_check_and_median_rank_of_the_decoder_jacobian}
\input{si_tables/mean_replay_score_of_the_stored_runs_with_other_constraint_penalty_weights}

\input{si_tables/cma_es_runs_at_three_initial_step_sizes_by_dimension}
\subsection{CMA-ES steps by dimension}

This analysis used the CMA-ES runs at steps 0.05, 0.15 and 0.30 for the hull blend, NURBS, B-spline and CST (Table~\ref{tab:aecmastep}). It reports means by dimension, failed replays and the Spearman correlation between surrogate and replay rankings of the four entrant means. At step 0.05 every entrant scored higher than at the protocol step under both replay procedures, and both rank correlations were 1.00. The hull blend ranked first among four entrants at the two added steps and among seven at the protocol step. The steps were not tuned and the test tasks were used, so the values are descriptive, with a correlation over four entrants taking few distinct values. Step selection on the development tasks is reported separately in Section~\ref{sec:budgetcontrols}.

%% file: si_tables/rank_correlation_between_surrogate_and_replay_rankings_of_the_seven_parameterisations_by_optimiser.tex
\begin{table}[htbp]
\centering
\small\setlength{\tabcolsep}{4pt}%
\caption{Rank correlation between surrogate and replay rankings of the seven parameterizations, by optimizer.}\label{tab:aerankdiff}
\sbox{\sitabbox}{\begin{tabular}{llrrrr}
\toprule
Replay & Runs & CMA-ES & L-BFGS-B & Difference & 95\% task interval \\
\midrule
Protocol & All runs & $+$0.18 & $+$0.82 & $+$0.64 & $[-0.43,+1.25]$ \\
 & Runs with a usable replay & $+$0.11 & $+$0.79 & $+$0.68 & $[-0.14,+1.21]$ \\
Restart & All runs & $+$0.18 & $+$0.82 & $+$0.64 & $[-0.57,+1.07]$ \\
 & Runs with a usable replay & $+$0.11 & $+$0.71 & $+$0.61 & $[-0.07,+1.04]$ \\
\bottomrule
\end{tabular}}%
\usebox{\sitabbox}
\sinote[\footnotesize]{Spearman correlation over the seven parameterization means. The interval of the difference (L-BFGS-B minus CMA-ES) resamples the six tasks 10,000 times, the same resample for both optimizers; one resample with an undefined correlation was dropped.}
\end{table}

%% file: si_tables/search_started_from_the_cleaned_lookup_l_bfgs_b_arm_under_the_restart_replay_with_multiplicity_adjustment.tex
\begin{table}[htbp]
\centering
\small\setlength{\tabcolsep}{4pt}%
\caption{Search started from the cleaned lookup, L-BFGS-B arm under the restart replay, with multiplicity adjustment.}\label{tab:aewarmholm}
\sbox{\sitabbox}{\begin{tabular}{lrrrrr}
\toprule
Parameterization & Minus lookup & $t$-test $p$ & Holm $p$ (4) & Simultaneous interval & Holm $p$ (16) \\
\midrule
Hull blend & $+$0.170 & 0.042 & 0.127 & $[-0.069,+0.409]$ & 0.552 \\
NURBS & $+$0.118 & 0.065 & 0.131 & $[-0.073,+0.310]$ & 0.785 \\
B-spline & $+$0.176 & 0.008 & 0.032 & $[+0.019,+0.332]$ & 0.128 \\
CST & $-$0.061 & 0.095 & 0.131 & $[-0.173,+0.051]$ & 0.852 \\
\bottomrule
\end{tabular}}%
\usebox{\sitabbox}
\sinote[\footnotesize]{Six task differences, $t$ test with five degrees of freedom. The four-contrast family was chosen post hoc. For B-spline, the Holm-adjusted exact sign-flip value over four is 0.125, beside the adjusted $t$-test value 0.032. Holm (4) is over these four contrasts. Simultaneous interval: Bonferroni, $t$ quantile 3.810, joint coverage at least 95\%. Holm (16): over all optimizer-specific contrasts of the lookup-start search (four parameterizations, two optimizers, two replays).}
\end{table}

%% file: si_sections/budget_failure_handling.tex
\section{Budget, step selection and failure handling}
\label{sec:budgetcontrols}

The post hoc comparisons on the six exploratory test tasks vary the candidate budget, optimizer steps and treatment of failed replays. The hull blend's advantage over lookup at the largest budget depends on the replay procedure, and selecting steps on the development tasks leaves the leading comparison unresolved.

Tables~\ref{tab:af_budget_protocol}, \ref{tab:af_budget_restart}, \ref{tab:af_stepselect}, \ref{tab:af_steptest}, \ref{tab:af_steplookup}, \ref{tab:af_lookuppairs}, \ref{tab:af_lookupfloor}, \ref{tab:af_rank}, \ref{tab:af_tailrepair} give the paired results and the decoder-rank and tail-repair diagnostics.

Settings and analysis rules were fixed before the controls were run. All intervals in this section are descriptive, with no multiplicity adjustment.

\subsection{Budget sweep}

The budget sweep fixed $d=12$, the hull blend, NURBS, B-spline and CST, both protocol optimizers and five seeds per task before the searches. On the six exploratory tasks, it added 480 searches at budgets of 5,000 and 20,000 candidate evaluations alongside the searches with 700 candidate evaluations. Tables~\ref{tab:af_budget_protocol} and \ref{tab:af_budget_restart} compare these runs with the cleaned 700-airfoil lookup and full-database lookup, which score 0.510 and 0.484. Hull blend minus cleaned lookup under restart was $-0.001$, $+0.102$ and $+0.189$ across the three budgets, with a 95\% task-bootstrap interval at 20,000 candidate evaluations of $[+0.070,+0.318]$ and a 95\% $t$ interval of $[+0.011,+0.367]$. Against the same 700-candidate lookup, its protocol difference at 20,000 candidate evaluations was $-0.046$ ($[-0.321,+0.209]$), and at 20,000 candidate evaluations the conventional controls' averaged replay means fell below lookup under both procedures despite rising surrogate scores. The 95\% $t$ interval for the protocol difference at 20,000 candidate evaluations is $[-0.429,+0.336]$. The restart difference is one of 12 optimizer-averaged summaries beside 24 optimizer-specific comparisons per replay, post hoc and unadjusted, at one dimension and unequal search budgets.

\input{si_tables/search_budget_of_700_5_000_and_20_000_surrogate_evaluations_at_d_12_on_the_six_test_tasks_protocol_replay}
\input{si_tables/search_budget_of_700_5_000_and_20_000_surrogate_evaluations_at_d_12_on_the_six_test_tasks_restart_replay}

\subsection{Step selection on development tasks}

The selection rule was fixed in advance. For each parameterization, the highest protocol-replay mean on two development tasks determined the CMA-ES step from 0.05, 0.15 and 0.30 and the finite-difference step from $10^{-3}$ and $10^{-2}$. Exact ties went to the protocol setting. Table~\ref{tab:af_stepselect} gives those means, using three dimensions and five seeds, and Table~\ref{tab:af_steptest} compares selected and protocol settings on the six test tasks. The selected CMA-ES step was 0.05 for hull blend, NURBS, B-spline, CST and autoencoder, 0.30 for PCA modes and 0.15 for B\'ezier, while the larger finite-difference step was selected for CST and B\'ezier. Under restart, the selected settings gave NURBS the highest descriptive mean, with hull blend minus NURBS $-0.013$ ($[-0.089,+0.066]$), and hull blend minus lookup $+0.058$ ($[-0.063,+0.181]$), as detailed in Table~\ref{tab:af_steplookup}. The PCA development selection transferred poorly, reducing its test-task means under both procedures. Only one setting per optimizer was varied on two development tasks; another development set could select different settings.

\input{si_tables/optimiser_step_on_the_two_development_tasks_mean_replay_score_of_every_setting}
\input{si_tables/six_test_tasks_at_the_optimiser_steps_selected_on_the_development_tasks_beside_the_protocol_steps}
\input{si_tables/differences_on_the_six_test_tasks_at_the_selected_optimiser_steps}

\subsection{Lookup against entrants without the failure floor}

\looseness=-1 This analysis paired each entrant run with cleaned lookup on the same task and seed, retaining pairs with usable replays under the same procedure. Table~\ref{tab:af_lookuppairs} gives usable-only means and paired task differences for every entrant, and Table~\ref{tab:af_lookupfloor} retains all designs at floors $-0.5$, $-1$ and $-2$. Hull-blend usable-only means were 0.575 under protocol replay and 0.551 under restart, against lookup's 0.510, with paired task differences $+0.045$ ($[-0.039,+0.132]$) and $+0.036$ ($[-0.056,+0.129]$). PCA modes had usable-only means 0.585 and 0.575, retaining 111 and 119 of 180 runs. At the alternative floors all protocol entrant-minus-lookup means were negative, while the restart hull-blend difference ranged from $+0.018$ to $-0.016$. Usable-only comparisons condition on an outcome. The calculations use the same returned designs at each floor, leaving the effect of changing the floor during search untested.

\input{si_tables/cleaned_lookup_against_each_parameterisation_on_the_six_test_tasks_runs_with_a_usable_replay_only}
\input{si_tables/parameterisation_minus_cleaned_lookup_on_six_task_means_under_three_failure_floors}

\subsection{Rank and blended-airfoil count across decoder variants}

\looseness=-1 This analysis covered four regularization settings, joint weights and checked linear modes, with effective rank, effective blended-airfoil count and scores at the returned designs (Table~\ref{tab:af_rank}). The analysis covers 1,080 returned designs. Under CMA-ES, median ranks were 5, 5, 5, 12, 3 and 12, with restart means 0.628, 0.664, 0.569, 0.684, 0.690 and 0.546 in table order. Under the evolution strategy, effective counts were about two airfoils per field at regularization at most $10^{-2}$, rising to 12.4 for thickness and 3.7 for camber at unit regularization, while joint weights gave 2.8. Descriptive Spearman correlations across six decoders were $-0.46$ under both CMA-ES replays and $+0.56$ and $-0.03$ under protocol and restart L-BFGS-B replay. Tied ranks and variants that change more than rank leave a causal rank effect unresolved, while Section~\ref{sec:decoderjacobian} gives the analytic check.

\input{si_tables/effective_rank_of_the_decoder_jacobian_and_effective_number_of_blended_airfoils_at_the_returned_designs_with_mean_scores}

\subsection{Tail-only repair}

A replay-only intervention selected 61 of 180 returned linear-mode designs with half-thickness below $-10^{-9}$ at a station $x\geq0.98$, keeping all other geometry fixed. Every selected design had failed under both replay procedures. Zero-thickness repair recovered 15/61 protocol and 20/61 restart replays, while a $10^{-4}$ chord tail thickness recovered 40/61 and 54/61 (Table~\ref{tab:af_tailrepair}). Negative tail thickness was present in 61 of the 75 plain linear-mode protocol failures and 61 of the 63 restart failures; the repair counts describe usable replays after intervention, leaving the other failures unexplained. The repairs were replayed without search and supply no replacement search comparison.

\input{si_tables/linear_mode_designs_with_negative_trailing_edge_half_thickness_replayed_with_the_tail_repaired}

%% file: si_tables/effective_rank_of_the_decoder_jacobian_and_effective_number_of_blended_airfoils_at_the_returned_designs_with_mean_scores.tex
\begin{table}[htbp]
\centering
\footnotesize\setlength{\tabcolsep}{2.5pt}%
\caption{Effective rank of the decoder Jacobian and effective number of blended airfoils at the returned designs, with mean scores.}\label{tab:af_rank}
\sbox{\sitabbox}{\begin{tabular}{llrrrrrrrr}
\toprule
& & \multicolumn{2}{c}{Median rank} & \multicolumn{2}{c}{Blended airfoils} & \multicolumn{2}{c}{Protocol replay} & \multicolumn{2}{c}{Restart replay} \\
\cmidrule(lr){3-4}\cmidrule(lr){5-6}\cmidrule(lr){7-8}\cmidrule(lr){9-10}
Decoder & Optimizer & $10^{-6}$ & $10^{-3}$ & Thickness & Camber & Mean & Failed & Mean & Failed \\
\midrule
Hull blend, $\varepsilon=10^{-3}$ & CMA-ES & 5 & 5 & 2.1 & 2.3 & 0.422 & 14 & 0.628 & 2 \\
 & L-BFGS-B & 8 & 8 & 23.3 & 19.1 & 0.307 & 10 & 0.406 & 2 \\
Hull blend, $\varepsilon=10^{-4}$ & CMA-ES & 5 & 5 & 2.2 & 2.2 & 0.549 & 7 & 0.664 & 0 \\
 & L-BFGS-B & 8 & 8 & 33.5 & 28.1 & 0.348 & 5 & 0.390 & 1 \\
Hull blend, $\varepsilon=10^{-2}$ & CMA-ES & 5 & 5 & 2.2 & 2.4 & 0.487 & 7 & 0.569 & 1 \\
 & L-BFGS-B & 8 & 8 & 7.8 & 19.1 & 0.336 & 8 & 0.407 & 1 \\
Hull blend, $\varepsilon=1$ & CMA-ES & 12 & 10 & 12.4 & 3.7 & 0.574 & 7 & 0.684 & 1 \\
 & L-BFGS-B & 12 & 12 & 251.5 & 28.9 & 0.404 & 1 & 0.404 & 1 \\
Joint weights & CMA-ES & 3 & 3 & \multicolumn{2}{c}{2.8} & 0.652 & 2 & 0.690 & 0 \\
 & L-BFGS-B & 6 & 6 & \multicolumn{2}{c}{4.0} & 0.393 & 2 & 0.417 & 0 \\
Linear modes, checked & CMA-ES & 12 & 12 & -- & -- & 0.151 & 25 & 0.546 & 4 \\
 & L-BFGS-B & 12 & 12 & -- & -- & 0.459 & 3 & 0.471 & 2 \\
\bottomrule
\end{tabular}}%
\usebox{\sitabbox}
\sinote[\footnotesize]{Each row covers 90 returned designs (six test tasks, $d=8,12,18$, five seeds). Rank counts singular values of the box-normalized decoder Jacobian (central differences, step $10^{-4}$ in the unit box) above $10^{-6}$ or $10^{-3}$ of the largest. Blended airfoils: median of $1/\sum w_i^2$ over the decoder weights; the joint-weight decoder has one weight set; linear modes have none. $\varepsilon$ is the regularization of the hull blend's weight solve; the primary hull blend uses $10^{-3}$. Linear modes, checked: linear modes with the full-chord positivity check. Means of six task means; failed replays of 90 score $-1$. Spearman correlation of median rank and mean score across the six decoders: CMA-ES $-$0.46 (protocol), $-$0.46 (restart); L-BFGS-B $+$0.56 (protocol), $-$0.03 (restart). Analytic thickness Jacobian of the hull blend against central differences at 20 returned designs: largest relative error $1.8\times10^{-6}$ (Frobenius norm $2.4\times10^{-6}$) at the 19 designs with a non-vanishing block; at the remaining design the thickness weights sit on a single airfoil and both the analytic and finite-difference thickness blocks are below $1.3\times10^{-142}$ in magnitude. The summed ranks of the weighted thickness and camber covariances equal the measured rank at 18 of 20 designs.}
\end{table}

%% file: si_tables/linear_mode_designs_with_negative_trailing_edge_half_thickness_replayed_with_the_tail_repaired.tex
\begin{table}[htbp]
\centering
\footnotesize\setlength{\tabcolsep}{4pt}%
\caption{Linear-mode designs with negative trailing-edge half-thickness, replayed with the tail repaired.}\label{tab:af_tailrepair}
\sbox{\sitabbox}{\begin{tabular}{llrrrr}
\toprule
Replay & Geometry & Usable & Mean & Mean usable & Failures recovered \\
\midrule
Protocol & Unmodified tail & 0/61 & $-$1.000 & -- & 0/61 \\
 & Zero tail thickness & 15/61 & $-$0.597 & 0.639 & 15/61 \\
 & Tail thickness $10^{-4}$ & 40/61 & 0.006 & 0.534 & 40/61 \\
\addlinespace
Restart & Unmodified tail & 0/61 & $-$1.000 & -- & 0/61 \\
 & Zero tail thickness & 20/61 & $-$0.473 & 0.608 & 20/61 \\
 & Tail thickness $10^{-4}$ & 54/61 & 0.323 & 0.495 & 54/61 \\
\bottomrule
\end{tabular}}%
\usebox{\sitabbox}
\sinote[\footnotesize]{61 of the 180 returned designs of linear modes without the check have half-thickness below $-10^{-9}$ at some station with $x\geq0.98$ (60 of them before the trailing-edge point). Repairs change only the stations with $x\geq0.98$ where the upper ordinate lies below the lower one: zero tail thickness sets both to their mean; tail thickness $10^{-4}$ places them $10^{-4}$ chord apart about the mean. Mean: over all selected designs, failed replays at $-1$. Failures recovered: failed replays that become usable.}
\end{table}

%% file: si_sections/shape_constraints.tex
\section{Shape constraints and returned-design geometry}
\label{sec:shapegeometry}

We test whether restricting conventional decoders to shapes within the training bounds on geometric descriptors improves their comparison with lookup. Under restart replay, the NURBS--lookup difference moved toward zero with the tighter bounds compared with unchecked NURBS, and the interval for this change spans zero (Table~\ref{tab:ag_regcheck99_restart}). B-spline and CST remained below lookup on the exploratory tasks.

Tables~\ref{tab:ag_bounds}, \ref{tab:ag_bounds99}, \ref{tab:ag_regcheck_protocol}, \ref{tab:ag_regcheck_restart}, \ref{tab:ag_regcheck99_protocol}, \ref{tab:ag_regcheck99_restart}, \ref{tab:ag_regrank}, \ref{tab:ag_failbounds}, \ref{tab:ag_faildesc_protocol}, \ref{tab:ag_faildesc_restart}, \ref{tab:ag_saturation} give the bounds, replay outcomes and returned-design diagnostics.

\subsection{Shape-regularity check on conventional decoders}
\label{sec:regularity}

\begin{table}[!htbp]
\input{si_tables/bounds_of_the_shape_regularity_check_taken_from_the_cleaned_training_airfoils}
\par\medskip
\input{si_tables/bounds_of_the_tighter_shape_regularity_check_1st_and_99th_percentiles_of_the_cleaned_training_airfoils_beside_the_bounds_of_tabl}
\end{table}

The post hoc exploratory check used full-chord positivity, leading-edge radius, trailing-edge wedge angle, inflection count and peak second derivative, with its descriptor recipe fixed before computing bounds from the cleaned training airfoils (Tables~\ref{tab:ag_bounds} and \ref{tab:ag_bounds99}). Each bound set used B-spline, CST and NURBS at $d=8,12,18$, both unchanged optimizers, five seeds and 700 candidate evaluations on six test tasks, giving 540 searches with both replays; all nine NACA start fits passed. Under training-extreme bounds, extra rejection was 1.2\% of evaluations, checked-minus-unchecked scores averaged $+0.024$ under protocol replay and $+0.034$ under restart, checked-minus-lookup scores were $-0.355$ and $-0.179$, and failures were 121/540 and 49/540 against 119/540 and 49/540 unchecked (Tables~\ref{tab:ag_regcheck_protocol}, \ref{tab:ag_regcheck_restart} and \ref{tab:ag_regrank}). The post hoc comparison used the 1st--99th percentile bounds, with no bound tuned on test tasks. Under these bounds, 839/1,222 training airfoils (68.7\%) passed, extra rejection was 8.6\%, and 540 further searches gave differences from unchecked of $+0.068$ and $+0.063$, from lookup of $-0.311$ and $-0.150$, and failures of 104 and 40 (Tables~\ref{tab:ag_regcheck99_protocol} and \ref{tab:ag_regcheck99_restart}). Under restart replay with tighter bounds, the NURBS--lookup difference was unresolved, with an interval spanning zero ($+0.032$, task interval $[-0.067,+0.120]$, $t$ interval $[-0.103,+0.166]$); equivalence within the 0.10 score-unit margin was not shown. B-spline and CST remained below lookup. The tables give both intervals and every optimizer split; these two bound sets on six tasks do not show how other constraints or the confirmation tasks would behave.

\begin{table}[!htbp]
\input{si_tables/b_spline_cst_and_nurbs_with_the_shape_regularity_check_during_search_protocol_replay}
\par\medskip
\input{si_tables/b_spline_cst_and_nurbs_with_the_shape_regularity_check_during_search_restart_replay}
\end{table}
\begin{table}[!htbp]
\input{si_tables/b_spline_cst_and_nurbs_with_the_tighter_shape_regularity_check_percentile_bounds_during_search_protocol_replay}
\par\medskip
\input{si_tables/b_spline_cst_and_nurbs_with_the_tighter_shape_regularity_check_percentile_bounds_during_search_restart_replay}
\end{table}
\input{si_tables/mean_verified_score_and_rank_of_the_hull_blend_the_cleaned_lookup_and_the_checked_decoders}

\subsection{Geometry of failed and usable designs}
\label{sec:failuregeometry}

The descriptor recipe was fixed before this post hoc exploratory analysis of the seven entrants' 1,260 returned designs on six tasks. Tables~\ref{tab:ag_failbounds}, \ref{tab:ag_faildesc_protocol} and \ref{tab:ag_faildesc_restart} give descriptor medians and shares outside training-extreme bounds for failed and usable designs under each procedure. Failed B-spline, CST and B\'ezier designs had larger peak second derivatives and slopes, with larger wedge angles for CST and restart B-splines, while negative tail thickness separated PCA failures.

\input{si_tables/returned_designs_outside_the_bounds_of_the_shape_regularity_check_failed_against_usable_replays_percent_of_designs}
Failed designs outside any bound were 19\%/46\% for B-spline, 19\%/27\% for CST, 48\%/66\% for B\'ezier and 81\%/92\% for PCA under protocol/restart replay; the autoencoder's inflection counts exceeded the bound in both failed and usable groups, and almost no hull-blend or NURBS failure lay outside any bound. These are descriptive groups, unbalanced across tasks and small for some entrants; they do not show a cause, and many failures remain inside every bound.

\begin{table}[!htbp]
\input{si_tables/median_shape_descriptors_of_failed_and_usable_returned_designs_protocol_replay}
\par\medskip
\input{si_tables/median_shape_descriptors_of_failed_and_usable_returned_designs_restart_replay}
\end{table}

\subsection{Hull-blend designs by request saturation}
\label{sec:saturation}

This post hoc exploratory split fixed the mismatch threshold of 0.05 training standard deviations before analysing 180 returned hull-blend designs on the six tasks, adding no searches (Table~\ref{tab:ag_saturation}). Saturation affected 76.7\% overall, 98.9\% under CMA-ES and 54.4\% under L-BFGS-B; saturated/unsaturated groups scored 0.378/0.322 with 23/1 failures under protocol replay and 0.565/0.360 with 4/0 failures under restart. Median ranks were 5/12, effective blended-airfoil counts 2.3/202.0 for thickness and 2.5/80.1 for camber, and the mismatch--rank Spearman correlation was $-0.71$. These measurements are consistent with out-of-hull requests concentrating weights on few airfoils, making the blend behave like lookup with local interpolation under the evolution strategy. The groups have unequal task and dimension composition and only one unsaturated CMA-ES design, so the split does not establish a causal effect of saturation.

\FloatBarrier
\input{si_tables/hull_blend_returned_designs_grouped_by_request_saturation}

%% file: si_tables/bounds_of_the_shape_regularity_check_taken_from_the_cleaned_training_airfoils.tex
\centering
\footnotesize\setlength{\tabcolsep}{4pt}%
\caption{Bounds of the shape-regularity check, taken from the cleaned training airfoils.}\label{tab:ag_bounds}
\sbox{\sitabbox}{\begin{tabular}{p{3.4cm}p{6.6cm}r}
\toprule
Bound & Rule & Value \\
\midrule
Full-chord positivity & upper minus lower ordinate $>0$ at every interior station & -- \\ \\
Leading-edge radius & $r_\mathrm{LE}\ge$ training minimum & 0.000486 \\ \\
Trailing-edge wedge angle & within training range (degrees) & $[-7.2,+102.5]$ \\ \\
Inflections per surface & $\le$ training maximum (upper; lower) & 19; 24 \\ \\
Curvature per surface & $\max|y''|$ on $0.05\le x\le0.95$ $\le$ training maximum (upper; lower) & 52.8; 35.6 \\
\bottomrule
\end{tabular}}%
\usebox{\sitabbox}
\sinote[\footnotesize]{Each bound is the extreme of the descriptor over the 1,222 cleaned training airfoils (negative half-thickness clipped to zero); no bound was set by hand. Descriptors are computed on the 81 cosine-spaced stations: leading-edge radius from the limit of half the squared half-thickness over $x$, averaged over the first three stations; wedge angle from the last two interior stations of each surface; second derivatives by non-uniform central differences, a sign change counted only where $|y''|>10^{-3}$ on both sides. A design must also pass the protocol geometry check. The fitted NACA 2412 start passes the check for 9 of the 9 combinations of B-spline, CST and NURBS with $d=8$, 12 and 18.}

%% file: si_tables/bounds_of_the_tighter_shape_regularity_check_1st_and_99th_percentiles_of_the_cleaned_training_airfoils_beside_the_bounds_of_tabl.tex
\centering
\footnotesize\setlength{\tabcolsep}{4pt}%
\caption{Bounds of the tighter shape-regularity check (1st and 99th percentiles of the cleaned training airfoils) beside the bounds of Table~\ref{tab:ag_bounds} (training extremes).}\label{tab:ag_bounds99}
\sbox{\sitabbox}{\begin{tabular}{p{3.0cm}p{5.6cm}rr}
\toprule
Bound & Rule & Percentile & Extreme \\
\midrule
Full-chord positivity & upper minus lower ordinate $>0$ at every interior station & -- & -- \\
Leading-edge radius & $r_\mathrm{LE}\ge$ lower bound & 0.00203 & 0.000486 \\
Trailing-edge wedge angle & within the range (degrees) & $[-0.4,+52.7]$ & $[-7.2,+102.5]$ \\
Inflections per surface & $\le$ upper bound (upper; lower surface) & 7; 8 & 19; 24 \\
Curvature per surface & $\max|y''|$ on $0.05\le x\le0.95$ $\le$ upper bound (upper; lower surface) & 13.2; 10.2 & 52.8; 35.6 \\
\bottomrule
\end{tabular}}%
\usebox{\sitabbox}
\sinote[\footnotesize]{Percentile: the 1st percentile (lower bounds) or 99th percentile (upper bounds) of the descriptor over the 1,222 cleaned training airfoils, linear interpolation; the inflection bound is rounded down to an integer. Extreme: the bound of Table~\ref{tab:ag_bounds}. Descriptors as in Table~\ref{tab:ag_bounds}. This tighter rule was fixed after the results with the extreme bounds had been seen, and was not tuned. 839 of the 1,222 cleaned training airfoils (68.7\,\%) pass all five bounds; outside each bound: positivity 320, radius 13, wedge 26, inflections 16, curvature 24 (the positivity failures are airfoils whose clipped thickness is zero at some station). The fitted NACA 2412 start passes the tighter check for 9 of the 9 combinations of B-spline, CST and NURBS with $d=8$, 12 and 18.}

%% file: si_tables/mean_verified_score_and_rank_of_the_hull_blend_the_cleaned_lookup_and_the_checked_decoders.tex
\begin{table}[htbp]
\centering
\footnotesize\setlength{\tabcolsep}{4pt}%
\caption{Mean replay score and rank of the hull blend, the cleaned lookup and the checked decoders.}\label{tab:ag_regrank}
\sbox{\sitabbox}{\begin{tabular}{lrrrrrr}
\toprule
& \multicolumn{3}{c}{Protocol replay} & \multicolumn{3}{c}{Restart replay} \\
\cmidrule(lr){2-4}\cmidrule(lr){5-7}
Entrant & Both & CMA-ES & L-BFGS-B & Both & CMA-ES & L-BFGS-B \\
\midrule
Hull blend & 0.365 (2) & 0.422 (2) & 0.307 (5) & 0.517 (1) & 0.628 (1) & 0.406 (5) \\
Cleaned lookup & 0.510 (1) & 0.510 (1) & 0.510 (1) & 0.510 (2) & 0.510 (2) & 0.510 (4) \\
B-spline with check & 0.091 (5) & $-$0.264 (5) & 0.446 (2) & 0.261 (4) & 0.007 (4) & 0.515 (3) \\
CST with check & 0.161 (4) & $-$0.116 (4) & 0.438 (3) & 0.249 (5) & $-$0.024 (5) & 0.522 (2) \\
NURBS with check & 0.214 (3) & 0.036 (3) & 0.393 (4) & 0.484 (3) & 0.431 (3) & 0.538 (1) \\
\bottomrule
\end{tabular}}%
\usebox{\sitabbox}
\sinote[\footnotesize]{Means of six task means with the rank among the five entrants in parentheses (1 = highest); failed replays score $-1$. The cleaned lookup has no optimizer, so its single value appears in every column. The hull-blend values are from the runs of the six-task exploratory grid. The checked decoders use the training-extreme bounds, not the percentile bounds. Exploratory; no test.}
\end{table}

%% file: si_tables/hull_blend_returned_designs_grouped_by_request_saturation.tex
\begin{table}[H]
\centering
\footnotesize\setlength{\tabcolsep}{4pt}%
\caption{Hull-blend returned designs grouped by request saturation.}\label{tab:ag_saturation}
\sbox{\sitabbox}{\begin{tabular}{lllrrrrrr}
\toprule
Replay & Optimizer & Request & $n$ & Mean & Failed & Rank & \multicolumn{2}{c}{$1/\sum w^2$} \\
\cmidrule(lr){8-9}
& & & & & & & Thickness & Camber \\
\midrule
Protocol & CMA-ES & Saturated & 89 & 0.438 & 13 & 5.0 & 2.1 & 2.3 \\
 &  & Unsaturated & 1 & $-$1.000 & 1 & 8.0 & 21.5 & 12.2 \\
 & L-BFGS-B & Saturated & 49 & 0.268 & 10 & 8.0 & 3.1 & 3.5 \\
 &  & Unsaturated & 41 & 0.354 & 0 & 12.0 & 204.1 & 80.6 \\
 & Both & Saturated & 138 & 0.378 & 23 & 5.0 & 2.3 & 2.5 \\
 &  & Unsaturated & 42 & 0.322 & 1 & 12.0 & 202.0 & 80.1 \\
\addlinespace
Restart & CMA-ES & Saturated & 89 & 0.628 & 2 & 5.0 & 2.1 & 2.3 \\
 &  & Unsaturated & 1 & 0.599 & 0 & 8.0 & 21.5 & 12.2 \\
 & L-BFGS-B & Saturated & 49 & 0.450 & 2 & 8.0 & 3.1 & 3.5 \\
 &  & Unsaturated & 41 & 0.354 & 0 & 12.0 & 204.1 & 80.6 \\
 & Both & Saturated & 138 & 0.565 & 4 & 5.0 & 2.3 & 2.5 \\
 &  & Unsaturated & 42 & 0.360 & 0 & 12.0 & 202.0 & 80.1 \\
\bottomrule
\end{tabular}}%
\usebox{\sitabbox}
\sinote[\footnotesize]{The 180 hull-blend runs on the six test tasks. Saturated: the requested and achieved whitened scores differ by more than 0.05 training standard deviations in either field (the definition behind the shares 77\,\% overall, 99\,\% under CMA-ES and 54\,\% under L-BFGS-B). Mean is the plain mean replay score of the group, failed replays scored $-1$. Rank: median effective rank of the decoder Jacobian; $1/\sum w^2$: median effective number of blended airfoils per field. Spearman correlation of the mismatch size with the effective rank over the 180 designs: $-$0.71. Descriptive; no test.}
\end{table}

%% file: si_sections/confirmation.tex
\section{Prespecified confirmation set}
\label{sec:confsupp}

Tables~\ref{tab:conftasks}, \ref{tab:conftaskdiffs}, \ref{tab:confsecondary}, \ref{tab:confsplit} give the fixed tasks, task differences, secondary contrasts and descriptive splits.

\subsection{Prespecification and conduct}

The written plan fixed 16 confirmation tasks, four per objective family (Table~\ref{tab:conftasks}). Their definitions differ from those of the development and exploratory tasks. The three-angle task at $Re=10^6$ includes the development angle of $4^\circ$. The plan fixed nine entrants and the nine contrasts K1--K9. The seven primary parameterizations and linear modes with the full-chord positivity check use $d=8,12,18$, CMA-ES and L-BFGS-B, five seeds and 700 candidate evaluations from the NACA 2412 fit, giving 30 runs per entrant and task. Cleaned lookup uses five samples of 700 airfoils per task. The confirmation set comprises 3,920 runs. Each searched entrant accounts for 480 runs and cleaned lookup for 80.

The plan made restart replay primary because protocol-replay failure counts depended on the replay procedure (Section~\ref{sec:replaysettings}). Protocol replay is secondary. Both procedures use the returned designs. Search selects its incumbent by the surrogate score. The plan also fixed Holm adjustment over the nine contrasts at 0.05, a 10,000-draw task bootstrap and a margin of $\pm0.10$ score units for equivalence of the hull blend with NURBS and with checked linear modes. The plan is released with the code (Data availability).

\input{si_tables/the_16_confirmation_tasks_four_per_objective_family_fixed_before_any_evaluation}

\subsection{Primary contrasts and equivalence criterion}

K1 compares hull blend with NURBS. K2--K8 compare hull blend, NURBS, B-spline, CST, B\'ezier, PCA modes and autoencoder with cleaned lookup, respectively. K9 compares hull blend with linear modes on separate thickness and camber bases with the full-chord positivity check. The check was post hoc on the six exploratory tasks and prespecified here. Each task value is the difference between the entrants' mean scores on that task, retaining the failure floor.

The exact two-sided sign-flip test enumerates all sign assignments to the 16 task values. Holm adjustment covers the nine contrasts at 0.05. Percentile task-bootstrap intervals use 10,000 draws. K1 and K9 also receive 90\% intervals against the margin $\pm0.10$, prespecified as the smallest score difference the authors would act on. The two equivalence assessments are separate from the Holm family of nine zero-difference tests and unadjusted, as prespecified. Only K9 meets equivalence of the grid-averaged score within the prespecified margin under the restart replay. K9's 95\% interval $[-0.056,+0.064]$ also lies inside the margin, which was not a prespecified criterion. K1, K2 and K3 remain unresolved. Table~\ref{tab:conftaskdiffs} gives the sixteen task differences for every contrast. Tables~\mainref{tab:confcontrasts}{3} and \mainref{tab:confentrants}{4} of the main text give the primary contrast and entrant-outcome summaries.

\input{si_tables/task_level_differences_in_xfoil_replay_score_under_the_restart_replay_for_the_nine_prespecified_contrasts_on_the_16_confirmation}

\subsection{Secondary descriptive results}

Table~\ref{tab:confsecondary} reports the nine contrasts under protocol replay, and Table~\ref{tab:confsplit} reports the splits by optimizer and dimension. These are descriptive, with no significance claims or additional equivalence assessments. Among the seven primary parameterizations the aggregate order is the same under both procedures, while cleaned lookup is first among all nine entrants under protocol replay. The restart hull-blend minus NURBS contrast is $+0.223$ under CMA-ES and $-0.097$ under L-BFGS-B, and is $-0.011$, $-0.112$ and $+0.313$ at $d=8,12,18$, respectively. For B-spline and CST, the respective differences from cleaned lookup are $-0.445$ and $-0.552$ under CMA-ES and $-0.018$ and $-0.018$ under L-BFGS-B. At $d=8,12,18$ the B-spline differences are $+0.143,-0.112,-0.726$, and the CST differences are $+0.126,-0.124,-0.858$ (Table~\ref{tab:confsplit}).

\input{si_tables/the_nine_contrasts_on_the_16_confirmation_tasks_under_the_protocol_replay_reported_descriptively_without_adjustment_for_multiple}
\input{si_tables/mean_task_difference_of_the_nine_contrasts_on_the_16_confirmation_tasks_split_by_optimiser_and_by_the_number_of_design_variables}

\subsection{Deviation}

The planned descriptive pooling with the six test tasks and four added tasks was omitted because the four added tasks lack $d=8$ searches and autoencoder runs.

\subsection*{Margin interpretation}

The margin of 0.10 is in score units and was fixed before the runs. A score difference of 0.10 can also arise from a difference in failed-replay share, since failures score $-1$. Restart was prespecified as primary because protocol-replay failure counts depended on the replay procedure. For K9 under protocol replay the estimate $+0.134$ is above 0.10, while its 95\% interval $[+0.053,+0.210]$ does not lie wholly above it. Descriptive restart splits are $-0.101$, $-0.103$ and $+0.218$ at $d=8,12,18$, and $+0.080$ and $-0.070$ under CMA-ES and L-BFGS-B (Table~\ref{tab:confsplit}).

%% file: si_sections/decoder_details.tex
\sinobarrier
\section{Database provenance and diagnostic decoder details}
\label{sec:decoderdetails}

Table~\ref{tab:safeguard} gives the training-envelope controls; Figure~\ref{fig:shapes} shows returned coordinates.

\subsection{Released geometry}

The database is the triple-parametric autoencoder release of Yang and Wang\ifdefined\citep\ \citep{yang2025}\else\ (\href{https://doi.org/10.1016/j.cad.2025.103936}{2025})\fi. The benchmark documentation records the dataset licence as MIT. Its 1,222 training and 306 held-out curves each have 192 points, and the arrays and released split are used without addition, removal, reordering or de-duplication. There are 1,218 distinct training curves and 306 distinct held-out curves, exactly and at four decimal places. Ten training curves have another training curve within $10^{-6}$ root-mean-square distance. Two held-out curves equal training curves, and four lie within $10^{-4}$ of training curves. These held-out curves remain in the fit diagnostics. There are 475 training and 132 held-out curves with crossed trailing-edge end points, of size at most 0.00093 chord. After normalization and resampling, 476 of the 1,222 training shapes have negative half-thickness, including 156 only at the trailing-edge point and 320 at $0.98\leq x<1$ (Section~\ref{sec:training-thickness}). The upstream collection, selection rule, coordinate-production procedure and cause of crossing are not recorded in the release.

\subsection{Convex weights and decoder solution}\label{sec:convex-weights}

The maximum-entropy hull blend uses database-derived convex weights. For each training shape we compute the half-thickness $h=(y_u-y_l)/2$ and camber $m=(y_u+y_l)/2$. We clip negative half-thickness to zero before building the basis and leave camber as recorded. See Section~\ref{sec:training-thickness} for the affected profiles. We compute separate principal modes for $h$ and $m$, rank their modes by pooled variance, and retain $d$ modes with at least two from each field. The resulting counts are $4+4$, $6+6$ and $9+9$. We fix the signs of the loadings and divide each score by its training standard deviation. The design vector $z=(z_h,z_m)$ requests these whitened scores.

For one field, let $F_i$ denote the training field at all stations, $T_i$ its whitened score vector and $z_b$ the requested score vector for the block. We decode by choosing weights $w$ on the simplex $\Delta_n=\{w_i\geq0,\ \sum_i w_i=1\}$, where $n=1{,}222$,
\begin{equation}
 w^\star=\arg\min_{w\in\Delta_n}
 \left\{\frac{\left\|\sum_i w_iT_i-z_b\right\|^2}{2\varepsilon}
 +\sum_i w_i\log(nw_i)\right\},
 \qquad F(z_b)=\sum_i w_i^\star F_i.
 \label{eq:decoderfull}
\end{equation}
The first term penalizes mismatch with the requested scores. The second is the relative entropy with respect to uniform weights. We call the resulting exponential reweighting a tilt, which favours a higher-entropy blend at a given mismatch. A positive $\varepsilon$ allows residual mismatch even for an in-hull request. In the dual, the weights are proportional to $\exp(\theta^{\mathsf T}T_i)$. We minimize the log-sum-exp objective
\begin{equation}
 \log\!\left(\frac{1}{n}\sum_i \exp(\theta^{\mathsf T}T_i)\right)
 -\theta^{\mathsf T}z_b+\frac{\varepsilon}{2}\|\theta\|^2
\end{equation}
by damped Newton iterations with continuation from larger values of $\varepsilon$. We select $\varepsilon$ separately per block from seven values between $10^{-3}$ and 1 by reconstruction error on every fifth training shape, with features and candidates built on the remaining training shapes for that selection. Both blocks selected $10^{-3}$ at all three dimensions, the smallest grid value, so the optimum was not bracketed. The deployed basis and blend library use the full training split.

We combine the decoded fields as $y_u=m+h$ and $y_l=m-h$. Non-negative weights on non-negative training half-thickness fields guarantee $y_u\geq y_l$ at the grid stations for any request. The construction allows a thickness field and camber field from different convex mixtures. It guarantees neither the task thickness floor nor a usable aerodynamic solution. For geometric fits we start from the target's clipped scores and refine the ordinates with bounded least squares. When a request is far outside the score hull, several directions of the decoder can have very small local derivatives. We call a request saturated when its largest coordinate-wise mismatch with the decoded score exceeds 0.05 training standard deviations.

\subsection{Decoder Jacobian and numerical rank}
\label{sec:decoderjacobian}

Differentiating the exponential weights in Equation~\ref{eq:decoderfull} gives
\begin{equation}
 \frac{\partial F}{\partial z_b}
 =\operatorname{Cov}_{w^\star}(F,T)
 \left(\operatorname{Cov}_{w^\star}(T)+\varepsilon I\right)^{-1}.
\end{equation}
Here $\operatorname{Cov}_{w^\star}$ is covariance under the optimal weights. On a support of $s$ contributing training airfoils, each field block has rank at most $s-1$, because centring leaves at most $s-1$ independent weighted directions. For numerical rank, this bound applies to a truncated support that treats negligible weights as zero. The effective count $1/\sum_iw_i^2$ describes concentration and is distinct from that support size.

At 20 returned designs the analytic thickness Jacobian agreed exactly with the implemented formula, with maximum absolute difference zero. Against central differences, the largest relative error was 1.0 because one single-airfoil thickness block had analytic magnitude $6.6\times10^{-143}$ and finite-difference value zero. Across the other 19 designs the largest relative error was $1.8\times10^{-6}$ and the Frobenius relative error was $2.4\times10^{-6}$, with a median relative error of $8.3\times10^{-8}$ over all 20. Analytic full-Jacobian rank agreed with measured effective rank at 20 of 20 designs. Summed thickness and camber cross-covariance ranks agreed at 18 of 20, with two threshold-sensitive exceptions (Table~\ref{tab:af_rank}). Across six decoder variants, rank does not order scores: Spearman correlations are $-0.46$, $-0.46$, $+0.56$ and $-0.03$ under protocol/restart CMA-ES and protocol/restart L-BFGS-B, respectively, with tied ranks (Table~\ref{tab:af_rank}).

\subsection{Decoder ablations and safeguarded controls}
\begin{figure}[tbp]
\centering\captionsetup{font=footnotesize}
\includegraphics[width=\linewidth]{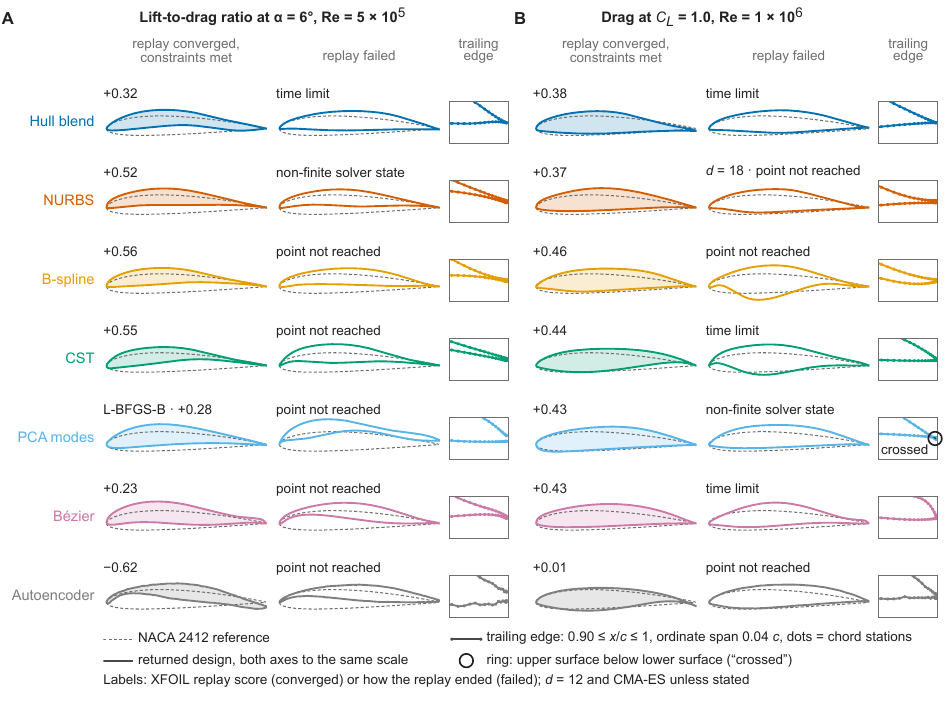}
\caption{Returned shapes on the lift-to-drag task at $\alpha=6^\circ$, $Re=5\times10^5$ in (A), and drag at $C_L=1.0$, $Re=10^6$ in (B). Each row shows the first feasible converged design and the first failed replay in a fixed order of dimension, optimizer and run ($d=12,18,8$, with CMA-ES before L-BFGS-B at each dimension). Converged, failed and the printed scores refer to protocol replay. Each block includes a tail close-up of the failed example. The dashed curve is the unfitted NACA 2412 reference geometry. Outlines use equal axis scales and the decoded coordinates sent to XFOIL. The close-ups cover $0.90\leq x/c\leq1$. Replays use XFOIL 6.99, Mach zero, 240 panels and free transition at $N_{\rm crit}=9$. Failed examples are labelled by session outcome: non-finite solver state, time limit, or point not reached (termination without reaching the requested operating point).}
\label{fig:shapes}
\end{figure}

The factorial ablation switches the entropic tilt on or off for each field. A field with tilt off is reconstructed linearly using its requested PCA scores. Other variants clip the two linearly decoded fields to their respective training minima and maxima at each station, or use a single joint-weight vector for both fields. We also vary $\varepsilon$ in the hull blend. The ablations use the same feature coordinates and box, with the same fitting procedure applied to each decoder to obtain its NACA 2412 start.

To test the same stationwise safeguard outside the hull-blend basis, we run the five conventional controls with two stationwise clipping rules. The first clips half-thickness at each station to the range of the training half-thickness fields after zero clipping. The second also clips the camber field to its stationwise training range. The protocol and both clipping rules were fixed before these diagnostic runs on the exploratory tasks. They keep the search boxes, start fits and evaluation budget, and clipping leaves the starting geometry unchanged. Each safeguarded variant uses 180 cells, for 1,800 additional runs. We pair safeguarded results with the same parameterizations without clipping and separately with the primary hull blend. Holm adjustment is over the five families within each safeguard mode and contrast family.

Each thickness control used 180 cells. The first kept linear modes unchanged but rejected designs during search if thickness $y_u-y_l$ was non-positive at any station strictly between the leading and trailing edges, extending the protocol check at $0.02<x<0.98$. PCA modes used the same check. The third built PCA modes after clipping negative training half-thickness to zero, without the check. The CMA-ES initial step changed from 0.15 to 0.05 or 0.30. The L-BFGS-B finite-difference step changed from $10^{-3}$ to $10^{-2}$. The hull blend, NURBS, the B-spline and CST each used 90 runs per setting. All settings were fixed before the runs and not tuned. A further control started search from the cleaned lookup airfoil for each task and seed, fitted in the hull blend, NURBS, the B-spline and CST at $d=12$. Both unchanged optimizers used six tasks and five seeds, adding 240 runs with 700 additional candidates after the 700-candidate lookup, for 1,400 candidate evaluations in total.

The safeguarded NURBS with thickness clipping had the highest mean among the modified controls (0.254 versus 0.249 for plain NURBS). The hull blend's paired difference from it was 0.111 (95\% task interval $[-0.078,0.257]$), with 76 wins and 99 losses (Table~\ref{tab:safeguard}). Across families, safeguard-minus-plain mean changes ranged from $-0.085$ to $+0.085$. For CST, clipping both fields reduced failed replays from 48 to 31. Its mean score changed from 0.060 to 0.050, with lower scores among the converged replays.

\begin{table}[H]
\centering
\scriptsize\captionsetup{font=scriptsize}\setlength{\tabcolsep}{3pt}\renewcommand{\arraystretch}{0.9}%
\caption{Classical controls with stationwise clipping to the training envelope.}\label{tab:safeguard}
\sbox{\sitabbox}{\begin{tabular}{llrr}
\toprule Family & Safeguard & Replay score & Failed replays \\
\midrule
NURBS & none & +0.249 & 28 \\
 & thickness & +0.254 & 32 \\
 & thickness and camber & +0.164 & 34 \\
B-spline & none & +0.086 & 43 \\
 & thickness & +0.171 & 35 \\
 & thickness and camber & +0.111 & 36 \\
CST & none & +0.060 & 48 \\
 & thickness & +0.056 & 50 \\
 & thickness and camber & +0.050 & 31 \\
PCA modes & none & -0.023 & 69 \\
 & thickness & +0.043 & 58 \\
 & thickness and camber & +0.009 & 63 \\
B\'ezier & none & -0.071 & 61 \\
 & thickness & -0.005 & 55 \\
 & thickness and camber & -0.058 & 55 \\
\bottomrule
\end{tabular}}%
\usebox{\sitabbox}
\sinote[\scriptsize]{There are 180 matched cells per row. The thickness-and-camber safeguard clips each field to its own training range at each station. Tests over matched cells appear in Section~\ref{sec:implementation}.}
\end{table}

Thickness clipping was active in only three of the 180 returned NURBS designs. It was active in 19 B-spline, 38 CST, 44 B\'ezier and 58 PCA designs. The optimizer split persisted against the modified controls. Under CMA-ES the blend scored 0.40 to 0.82 higher than each safeguarded control. Under L-BFGS-B it trailed safeguarded NURBS, B-spline and CST by 0.09 to 0.19. The envelope bounds each station independently and can admit combinations of thickness values that lie outside the convex hull of whole fields. The experiment measures the effect of stationwise clipping. It leaves the contributions of hull membership and entropy weighting unresolved.

\subsection{Returned coordinates}

Figure~\ref{fig:shapes} shows examples of returned shapes with feasible and failed protocol replays. Most failed examples retain non-negative thickness. A session without a usable requested operating point gives no aerodynamic score for the design.

%% file: si_sections/surrogate_confidence.tex
\section{Post hoc surrogate-confidence sensitivity analyses}
\label{sec:confidence}

\subsection{Confidence of returned designs}

The main search does not use NeuralFoil's confidence output. This post hoc check obtained NeuralFoil confidence for the 3,920 returned confirmation designs, without changing the searches or XFOIL outcomes. Confidence is taken at the task's operating point. For three-angle tasks we use the lowest of the three confidence values. For fixed-lift tasks we interpolate confidence at the first upward crossing of the requested lift. Thirteen crossed designs (eight B\'ezier and five CST) have no confidence value because the geometry check rejects them before NeuralFoil is called. They count as failed replays and as failing any confidence threshold.

\input{si_tables/confidence_check}

Low confidence marks most failed B-spline, CST and B\'ezier replays, while separation is weaker for PCA modes and the autoencoder (Table~\ref{tab:confidence}). The areas under the receiver-operating-characteristic curve are 0.95, 0.97 and 0.93 for B-spline, CST and B\'ezier, and 0.60 and 0.68 for PCA modes and the autoencoder. These are descriptive associations on designs selected by the unguarded searches. Filtering those returned designs supplies no estimate of the outcome of a guarded search.

\subsection{Confidence-guarded search}

The separate post hoc arm used the same 16 tasks, nine entrants, dimensions, seeds, starts, 700-candidate budget and two replay procedures. Candidates below 0.90 by the operating-point rule above could not become the incumbent and still counted as evaluations. Lookup exclusions also counted. The threshold follows the low-speed example in AeroSandbox's \emph{NeuralFoil Optimization} tutorial\ifdefined\citep\ \citep{sharpe_nftutorial}\else\ (\href{https://github.com/peterdsharpe/AeroSandbox/blob/v4.2.10/tutorial/06\%20-\%20Aerodynamics/02\%20-\%20AeroSandbox\%202D\%20Aerodynamics\%20Tools/02\%20-\%20NeuralFoil\%20Optimization.ipynb}{Sharpe, 2025})\fi. We fixed the threshold before the guarded searches. The arm comprises 3,920 runs, and every NACA 2412 start passed the confidence guard.

Table~\ref{tab:guarded} reports the guarded search. B-spline, CST, B\'ezier, PCA modes and the autoencoder remained below lookup in the guarded arm. The hull-blend and NURBS differences from lookup remained unresolved (Table~\ref{tab:guardedcontrasts}). The guard lowered the B-spline, CST and B\'ezier scores and slightly raised the autoencoder score. The changes for the hull blend, NURBS, PCA modes and checked linear modes have intervals spanning zero (Table~\ref{tab:guarded}). Rejecting low-confidence candidates did not yield better replay outcomes for B-spline, CST or B\'ezier within this budget. At $d=18$ under CMA-ES, no returned design passed the guard in 80 of 80 B-spline searches, 77 of 80 CST searches and 80 of 80 B\'ezier searches. These outcomes describe the configured box and search step as well as surrogate use.

\begin{samepage}
The arm tests one threshold with hard rejection and a flat penalty. Graded constraints or constrained optimizers could behave differently. The guard comparison uses the shared CMA-ES step. This arm was designed after the confirmation results were known and is outside their Holm family. The prespecified K1--K9 results remain the confirmatory analysis.
\end{samepage}

\begin{table}[!htbp]
\input{si_tables/guarded_search}
\par\vspace{18pt}
\input{si_tables/guarded_contrasts}
\end{table}

%% file: si_tables/confidence_check.tex
\begin{table}[htbp]
\centering
\footnotesize\setlength{\tabcolsep}{3pt}%
\caption{Post hoc confidence check of returned confirmation designs. AUC denotes the area under the receiver-operating-characteristic curve.}\label{tab:confidence}
\sbox{\sitabbox}{\begin{tabular}{lrrrrrrr}
\toprule
Entrant & Median & Below 0.7 & CMA-ES & L-BFGS-B & Failed & AUC, restart & AUC, protocol \\
\midrule
Hull blend & 0.953 & 0.002 & 0.946 & 0.962 & 8 & 0.58 & 0.70 \\
NURBS & 0.945 & 0.133 & 0.924 & 0.958 & 20 & 0.86 & 0.86 \\
B-spline & 0.921 & 0.306 & 0.591 & 0.949 & 51 & 0.95 & 0.91 \\
CST & 0.930 & 0.248 & 0.790 & 0.954 & 82 & 0.97 & 0.90 \\
B\'ezier & 0.931 & 0.263 & 0.863 & 0.955 & 106 & 0.93 & 0.90 \\
PCA modes & 0.952 & 0.087 & 0.931 & 0.963 & 120 & 0.60 & 0.71 \\
Autoencoder & 0.950 & 0.058 & 0.930 & 0.962 & 289 & 0.68 & 0.72 \\
Linear modes + check & 0.947 & 0.083 & 0.913 & 0.960 & 20 & 0.65 & 0.75 \\
Cleaned lookup & 0.965 & 0.000 & -- & -- & 0 & -- & -- \\
\bottomrule
\end{tabular}}%
\usebox{\sitabbox}
\sinote[\footnotesize]{Medians and the share below 0.7 use designs with a confidence value. The area under the receiver-operating-characteristic curve (AUC) is the probability that a converged design has higher confidence than a failed design. Failed counts include designs without confidence. Each searched entrant has 480 runs and lookup has 80. Optimizer columns give median confidence. Lookup has no failed replay, so its AUC is undefined.}
\end{table}